\documentclass[aps,prl,twocolumn,amssymb,amsmath,amsfonts,showkeys,floatfix,superscriptaddress,longbibliography]{revtex4-2}

\usepackage[english]{babel}
\usepackage{amsthm}
\usepackage[toc,page]{appendix}
\usepackage[colorlinks=true,citecolor=blue,linkcolor=magenta]{hyperref}
\usepackage{bbm}
\usepackage{graphicx}
\usepackage{stackengine,xcolor}
\usepackage{tcolorbox}
\usepackage{array}
\usepackage{cleveref}
\usepackage{mathtools}
\usepackage{quantikz}
\usepackage{tikz}
\usepackage{adjustbox}
\usepackage{mathrsfs}  
\usepackage{booktabs}
\usepackage{ytableau}
\ytableausetup{smalltableaux}
\usepackage{titletoc}
\usepackage{graphicx}
\usepackage{subcaption}
\usepackage{lipsum}

\usepackage{caption}
\makeatletter
\DeclareCaptionJustification{flush}{\leftskip\z@skip \rightskip\z@skip \parfillskip\@flushglue}
\makeatother
\newcommand{\Tr}{{\rm Tr}}
\newcommand{\Span}{{\rm span}}

\newcommand{\End}{\mathrm{End}}

\newcommand{\su}{\mathfrak{su}}
\newcommand{\so}{\mathfrak{so}}

\newcommand{\s}{\vec{\sigma}}

\renewcommand{\vec}[1]{\boldsymbol{#1}}

\newcommand{\id}{\openone}

\newcommand{\ingrp}[2]{\begin{matrix}\includegraphics[height=#1 cm]{Figures/#2}\end{matrix}}

\newcommand{\tc}{\widetilde c}

\usepackage{xcolor}
\usepackage{listings}
\definecolor{codegray}{rgb}{0.45,0.45,0.45}
\definecolor{codeblue}{rgb}{0.13,0.29,0.53}
\definecolor{codegreen}{rgb}{0.15,0.45,0.20}
\definecolor{codebg}{rgb}{0.97,0.97,0.97}
\lstdefinestyle{pystyle}{
  language=Python,
  basicstyle=\ttfamily\footnotesize,
  keywordstyle=\color{codeblue}\bfseries,
  commentstyle=\color{codegray}\itshape,
  stringstyle=\color{codegreen},
  backgroundcolor=\color{codebg},
  numbers=left, numberstyle=\tiny\color{codegray}, numbersep=6pt,
  frame=single, rulecolor=\color{codegray!40},
  breaklines=true, showstringspaces=false,
  columns=fullflexible, keepspaces=true, tabsize=4,
  xleftmargin=1.5em, framexleftmargin=1.5em,
  literate={⊗}{{$\otimes$}}1,   
}
\newtheorem{theorem}{Theorem}

\newtheorem{lemma}{Lemma}

\newtheorem{definition}{Definition}

\begin{document}

\title{Commutants and a Canonical Organization of Quantum Resources}

\author{Teodor Parella-Dilmé}
\email{teo.parella.d@gmail.com}
\affiliation{Theoretical Division, Los Alamos National Laboratory, Los Alamos, New Mexico 87545, USA}
\affiliation{ICFO -- Institut de Ciències Fotòniques,The Barcelona Institute of Science and Technology,
Avinguda Carl Friedrich Gauss 3,08860 Castelldefels (Barcelona), Spain}

\author{Paolo Braccia} 
\affiliation{IBM Research} 

\author{M. Cerezo} 
\affiliation{Information Sciences, Los Alamos National Laboratory, Los Alamos, New Mexico 87545, USA}

\author{Pablo Bermejo} 
\affiliation{Donostia International Physics Center, Paseo Manuel de Lardizabal 4, E-20018 San Sebasti\'an, Spain}
\affiliation{Department of Applied Physics, University of the Basque
Country (UPV/EHU), 20018 San Sebastián, Spain}

\author{N. L. Diaz}
\email{nldiaz.unlp@gmail.com}
\affiliation{Information Sciences, Los Alamos National Laboratory, Los Alamos, New Mexico 87545, USA}
\affiliation{Center for Non-Linear Studies, Los Alamos National Laboratory, Los Alamos, NM 87545, USA}

\date{December 28, 2026}

\begin{abstract}
    In quantum resource theories (QRTs), resource quantifiers must remain invariant under reversible free operations. When these operations form a group, this requirement naturally leads to the commutant of their tensor-product representations, an insight long exploited to construct particular resource invariants. We show, however, that individual invariants are only part of a more fundamental structure. For any fixed number of copies, the center of the commutant identifies a canonical set of invariant sectors, uniquely determined by the group representation. The weights of a given pure state on these sectors then define a probability distribution that characterizes its resourcefulness. Crucially, for Lie groups free states concentrate in a single sector, while population of other sectors and the ensuing structure witness resourcefulness. We showcase the construction in the QRTs of entanglement, fermionic non-Gaussianity, and Clifford magic, explicitly illustrating how known invariants are pieces of a larger canonical structure. Beyond reversible operations, we show that singlet sectors define generalized concurrences that constrain state interconvertibility under complexified free operations. This extends the theory of stochastic convertibility beyond the setting of local operations and classical communication.
\end{abstract}

\maketitle
\addtocontents{toc}{\protect\setcounter{tocdepth}{-5}}

\emph{Introduction}. Quantum resource theories (QRTs) aim to characterize and quantify properties of quantum states that cannot be generated by a prescribed set of free operations \cite{chitambar2019quantum,brandao2015reversible}. A fundamental requirement of any resource quantifier is that it remains invariant under reversible free operations. Indeed, if a transformation and its inverse are both free, neither can change the resourcefulness of a state. When these operations form a unitary representation $R$ of a group $G$ acting on a Hilbert space $\mathcal H$, this requirement naturally leads to the $t$-copy commutant $\mathcal C_t$, with $O\in\mathcal C_t$ iff $[O,R(g)^{\otimes t}]=0$ for all $g\in G$. In fact, any polynomial invariant of order $t$ in the entries of $\rho$ can be expressed as $\operatorname{Tr}[\rho^{\otimes t}O]$, for $O\in\mathcal C_t(G)$. This connection has long been exploited in the study of quantum correlations 
\cite{grassl1998computing,
barnum2003generalizations,barnum2004subsystem,
viola2007generalized, gour2013classification, walter2013entanglement, bittel2026complete,sierant2026theory,braccia2026commutant,rains2000polynomial,barnum2001monotones,sudbery2001local,leifer2004measuring,larocca2022group,wang2014local,matsumoto2007universal,oszmaniec2012detection,oszmaniec2013universal,beckey2021computable,schatzki2022hierarchy,beckey2023multipartite}.

However, rather than extracting particular scalar quantities, one may ask whether the structure of the commutant can provide a more comprehensive organization of resourcefulness. A step in this direction was recently taken in Ref.~\cite{bermejo2025characterizing}, which considered commutant elements associated with irreducible representations (irreps) of operator space. The resulting profiles of invariants  suggested a connection between resourcefulness and profile complexity, with larger operator irreps populated by more resourceful states. 

\begin{figure}[t!]
    \centering
    \includegraphics[width=1\linewidth]{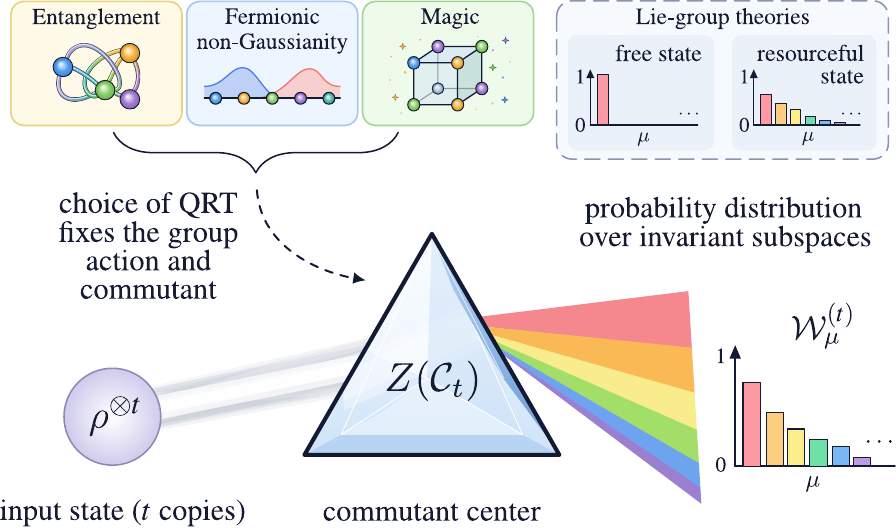}
    \caption{The center of the commutant $Z(\mathcal C_t)$ of a group $G$ acts as a prism, splitting $\rho^{\otimes t}$ into irrep sectors $\mu$ with weights $\mathcal{W}^{(t)}_{\mu}$.} 
    \label{fig:prism}
\end{figure}

In this Letter, we show that the commutant provides a natural and canonical organization of resourcefulness. Rather than selecting particular invariant operators, we exploit the center of the $t$-copy commutant, whose primitive projectors are uniquely determined by the isotypic decomposition of $\mathcal H^{\otimes t}$. Their expectation values define a canonical probability distribution over invariant subspaces, as illustrated in Fig.~\ref{fig:prism}. For Lie-group QRTs, this distribution concentrates entirely on a single sector for pure free states, while resourceful states populate additional sectors, providing a precise connection between resourcefulness and profile complexity. 
After presenting the formalism we illustrate the generality of this construction through progressively broader settings. We begin with entanglement, where familiar resource measures emerge naturally from the local-unitary group. Fermionic non-Gaussianity then shows that a local tensor-product structure is not essential, while Clifford magic demonstrates that even a Lie-group structure is not a requirement of our framework. Finally, we move beyond reversible free operations themselves 
identifying sectors that define generalized concurrences that constrain stochastic state interconvertibility. 
\par\vspace{0.25\baselineskip}

\emph{Formalism}. Let $G$ be a compact group and let $R$ be a  unitary representation which we identify with the free unitary operations. For a fixed number of copies $t$, the representation $R(g)^{\otimes t}$ on $\mathcal H^{\otimes t}$ is reducible and admits the isotypic decomposition
\begin{equation}
\begin{aligned}
    \mathcal H^{\otimes t}
    &\simeq
    \bigoplus_{\mu} V_\mu\otimes\mathbb C^{m_\mu}\,.
\end{aligned}
\label{eq:isotypic-decomposition}
\end{equation}
Here, $\mu$ labels inequivalent irreps $V_\mu$ while $m_\mu$ denotes their multiplicity. In a basis $\{|s,a,\mu\rangle\}$ adapted to this decomposition, with $s=1,\ldots,\dim(V_\mu)$ and $a=1,\ldots,m_\mu$, the projector onto the full $\mu$-isotypic component is $\Pi_\mu=\sum_{s,a}|s,a,\mu\rangle\langle s,a,\mu|$. These projectors form a projective resolution of the identity and hence a projection valued measure (PVM): $\Pi_\mu^\dagger=\Pi_\mu$, $\Pi_\mu\Pi_\nu=\delta_{\mu\nu}\Pi_\mu$, and $\sum_\mu\Pi_\mu=\mathbbm 1$. Moreover, the block structure in Eq.~\eqref{eq:isotypic-decomposition} immediately implies that $[R(g)^{\otimes t},\Pi_\mu]=0$ for every $g\in G$.

This construction gives a natural basis of the  order-$t$
commutant,
$
   \mathcal C_t
\simeq
\bigoplus_\mu
\mathbbm 1_{V_\mu}\otimes
\End(\mathbb C^{m_\mu})$ \cite{goodman2009symmetry, fulton1991representation}.
Moreover, a useful subset of the commutant is its center $Z(\mathcal C_t)$, the set of all elements of the commutant commuting with everything else therein. That is,
\begin{equation}
\label{eq:center}
    Z(\mathcal C_t)=
    \bigoplus_\mu
    \mathbb C\bigl(
        \mathbbm 1_{V_\mu}\otimes\mathbbm 1_{m_\mu}
    \bigr)
    =
     \bigoplus_\mu\operatorname{span}\{\Pi_\mu\}\,.
\end{equation}
Thus, although the full commutant also resolves operators acting on the multiplicity spaces, its center distinguishes precisely the isotypic sectors. In particular, $\Pi_\mu$ is the identity on the $\mu$ block and vanishes on every other block. The central projectors define a positive characterization of a state
on $t$ copies. 

\begin{definition}
For a density operator $\rho\in\mathcal L(\mathcal H)$, where $\mathcal L(\mathcal H)$ denotes the space of linear operators acting on $\mathcal H$, we define its order-$t$ central weights as
\begin{equation}
    \mathcal W_\mu^{(t)}(\rho)=
    \operatorname{Tr}\!\left[
        \rho^{\otimes t}\Pi_\mu
    \right]\,.
\label{eq:central-weights}
\end{equation}
These satisfy $\mathcal W_\mu^{(t)}(\rho)\geq 0$, $\sum_\mu\mathcal W_\mu^{(t)}(\rho)=1$. 
\end{definition}

We see that the weights $\mathcal W_\mu^{(t)}(\rho)$ define a probability distribution, where positivity follows from $\rho^{\otimes t}\geq0$, while normalization follows from the completeness of the projectors and $\operatorname{Tr}(\rho^{\otimes t})=1$  \footnote{One could further resolve each isotypic sector through projectors $\Pi_{\mu,a}=\sum_s |s,a,\mu\rangle\langle s,a,\mu|$, or more generally consider intertwiners
$E^{(\mu)}_{ab}=\sum_s |s,a,\mu\rangle\langle s,b,\mu|$.
Their expectation values provide additional invariant
information, which can be organized into positive matrices on the multiplicity spaces.
Obtaining the spectra of these matrices requires state-dependent diagonalization.
Here we focus on the central projectors, which define a
canonical, state-independent PVM.}. 
Moreover, recall that, in harmonic analysis, the decomposition into irreps of a group generalizes the standard Fourier decomposition into frequency modes, the weights  $\mathcal W_\mu^{(t)}(|\psi\rangle)
=\|\Pi_\mu|\psi\rangle^{\otimes t}\|^2$ quantify the contribution of each Fourier mode to the state $|\psi\rangle^{\otimes t}$, thus recovering their interpretation as group Fourier 
decompositions (GFD) of Ref.~\cite{bermejo2025characterizing}. Finally, $\Pi_\mu \in \mathcal{C}_t$ gives
$\mathcal W_\mu^{(t)}(R(g)\rho R(g)^\dagger) =\mathcal W_\mu^{(t)}(\rho)$.

Let us now discuss the profile of  free  states when the group is a Lie group. We focus on pure states since in general the weights can mix classical uncertainty with resources (e.g., $\mathcal{W}_\mu^{(t)}(\id/d)={\rm Tr}[\Pi_\mu]/d^t$; see also Appendix).
Assume that
$G$ is a compact connected Lie group and that
$\mathcal H\simeq V_\Lambda$ is an irreducible highest-weight module.
Let $\mathfrak g$ denote the Lie algebra and
choose a Cartan-Weyl basis
$\{H_i,E_\alpha,F_\alpha\}$, where $E_\alpha$ and $F_\alpha$ are the
raising and lowering operators. A normalized highest-weight vector
$|\mathrm{HW}\rangle$ satisfies
$H_i|\mathrm{HW}\rangle=\Lambda_i|\mathrm{HW}\rangle$ and
$E_\alpha|\mathrm{HW}\rangle=0$ for every positive root $\alpha$.
Following Refs.~\cite{bermejo2025characterizing, diaz2025unified}, the \emph{free pure states} of most QRTs 
are the generalized coherent states
$|\psi_g\rangle=R(g)|\mathrm{HW}\rangle$ \cite{perelomov1972coherent, zhang1990coherent}. We can use this insight to state the following theorem. 

\begin{theorem}
\label{thm:free-weight-profile}
For every $t$ the span of
$\{R(g)^{\otimes t}|\mathrm{HW}\rangle^{\otimes t}:g\in G\}$ is the
multiplicity-one irrep $V_{t\Lambda}\subseteq\mathcal H^{\otimes t}$.
Consequently, every free pure state
$\rho_g=|\psi_g\rangle\langle\psi_g|$ satisfies
\begin{equation}
    \mathcal W_\mu^{(t)}(\rho_g)
    =
    \delta_{\mu,t\Lambda}.
\label{eq:free-central-profile}
\end{equation}
\end{theorem}

The mechanism behind the theorem follows directly from weight
addition. Indeed, under the copied generators
$\Delta_t(X)=\sum_{\ell=1}^t X^{(\ell)}$, the vector
$|\mathrm{HW}\rangle^{\otimes t}$ has weight $t\Lambda$ and is
annihilated by every $\Delta_t(E_\alpha)$. It is therefore the
highest-weight vector of the Cartan-product irrep $V_{t\Lambda}$. We refer to this subspace as the highest-weight sector of $\mathcal{H}^{\otimes t}$.
The group orbit remains entirely within this component, which gives
Eq.~\eqref{eq:free-central-profile}.

\begin{figure*}[t]
    \includegraphics[width=\linewidth]{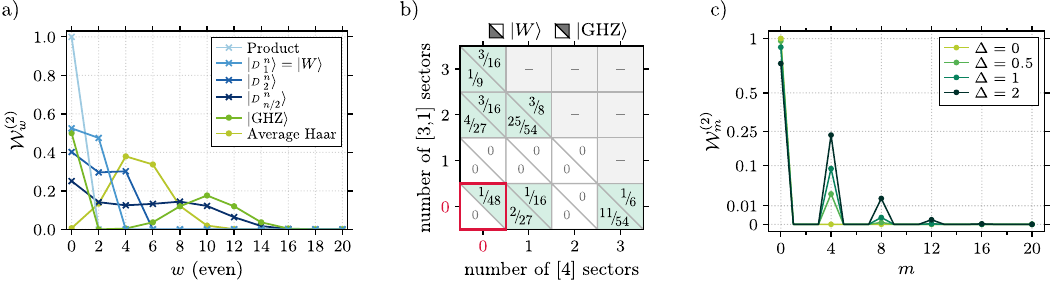}
       \caption{Weight spectrum for representative states and QRTs. Panel a) Entanglement QRT at $t=2$ for known states and for $n=20$ qubits and $w$ even ($\mathcal{W}_w=0$ for $w$ odd). Panel b) Entanglement QRT at $t=4$ for $|W\rangle, |GHZ\rangle$ states ($n=3$), labeled by number of sectors [3,1] and [4] 
       (e.g., $(0,0)$ in red corresponds to the  sector $[2,2]^{\times 3}$). Panel c) Fermionic non-gaussianity spectrum of the ground state of $H = \sum_i (X_iX_{i+1} + Y_iY_{i+1} + \Delta Z_iZ_{i+1})$ (open chain) for $t=2$ and $n=20$ fermionic modes. Nontrivial weights  at $m\, \text{mod}(4)$ are shown. Non-gaussianity increases with $\Delta$. } 
    \label{fig:profiles}
\end{figure*}

The theorem shows that \emph{every free pure state has the simplest
possible central profile}. All its weight is concentrated on a single
sector, independently of the number of copies. Hence, a departure from Eq.~\eqref{eq:free-central-profile} witnesses
resourcefulness (see also Eq.\ \eqref{apeq:width} in the Appendix). \par\vspace{0.25\baselineskip}

We now apply the general construction to different QRTs, deriving the corresponding PVMs and illustrating different aspects of the general framework.

\textit{Entanglement QRT}.  
Grounded in the tensor product structure of the $n$-partite Hilbert space $\mathcal{H} = (\mathbb{C}^d)^{\otimes n}$ of local dimension $d$, this framework is operationally defined by local operations and classical communication (LOCC) \cite{horodecki2009quantum,chitambar2014everything}. Restricting the free operations to reversible transformations yields the group of local unitaries (LUs), $G = SU(d)^{\times n}$, acting through the representation $R(g) = U_1 \otimes \dots \otimes U_n$ for $g \in G$. The set of free pure states is the orbit of $\rho_{0} = (|0\rangle\langle 0|)^{\otimes n}$, namely separable states. Because $R(g)^{\otimes t}$ acts independently on the $t$ copies of each subsystem, its commutant factorizes site by site. Schur-Weyl duality then resolves the center, and decomposes $\mathcal{H}^{\otimes t}$ into sectors, naturally labeled by $n$-tuples $\boldsymbol{\lambda} = (\lambda^{(1)}, \dots, \lambda^{(n)})$ of Young diagrams with $t$ boxes and up to $d$ rows, for local dimension $d$. We will exemplify our framework with qubits ($d=2$) (see Supplemental Material (SM) for considerations on qudits), where the Young diagrams are restricted to two rows. In this case, the highest weight sector of Theorem \ref{thm:free-weight-profile} is given by $\boldsymbol{\lambda} = [t]^{\times n}$, where every qubit is fully symmetrized across copies.

Let us focus in the $t=2$ case. The local commutant for each qubit is spanned by the symmetric (triplet) projector $\Pi_{[2]}$ and the antisymmetric (singlet) projector $\Pi_{[1,1]}$. The $n$-qubit commutant for two copies is then generated by tensor products of the form $\otimes_q \Pi_{\lambda^{(q)}}=\Pi_{\boldsymbol{\lambda}}$, where $\boldsymbol{\lambda} \in \{[2], [1,1]\}^n$. Organizing the sectors by the number of singlet factors $w(\boldsymbol{\lambda}) = |\{q : \lambda^{(q)} = [1,1]\}|$ induces a natural grading, with aggregate weights $\mathcal{W}^{(2)}_w = \sum_{w(\boldsymbol{\lambda}) = w} \mathcal{W}^{(2)}_{\boldsymbol{\lambda}}$. In Figure \ref{fig:profiles}, we showcase the corresponding distributions of Dicke states $|D^{n}_k\rangle$ \cite{dicke1954coherence}, where $\mathcal{W}_w=0$ for $w>2k$, capturing product states at $w=0$ and the $|W\rangle$ state at $w=0,2$. This is shown along with the broader characteristic profiles of the GHZ state \cite{dur2000three} and Haar-random states. The spread of these weights serves as a quantitative measure of complexity: more complex states occupy more sectors, realizing the intuition introduced in Ref.~\cite{bermejo2025characterizing}. 
We also notice that the concentratable entanglement~\cite{beckey2021computable} of any subset $s\subseteq[n]$ is the total weight of sectors containing at least one local singlet in $s$ (see SM). In the Appendix we also relate the profiles to the purities of \cite{bermejo2025characterizing} which are in turn directly connected with standard purities of reduced states.

Exploring a higher number of copies reveals further structure. At $t=4$, the allowed Young diagrams become $\lambda^{(q)}\in\{[4],[3,1],[2,2]\}$. For three qubits ($n=3$), Figure \ref{fig:profiles} illustrates the resulting weight spectrum $\mathcal{W}^{(4)}_{(\lambda^{(1)},\lambda^{(2)},\lambda^{(3)})}(\rho)$. We notice that the all-singlet sector $[2,2]^3$ distinguishes the states $|W\rangle$, $|GHZ\rangle$ suggesting a connection with the SLOCC theory. This is explored below when we discuss non-reversible free operations.

\emph{Fermionic non-Gaussianity QRT}. Fermions provide an interesting and physically relevant setting where the tensor product structure of the entanglement QRT doesn't apply. 
Here the free operations are fermionic Gaussian unitaries and the free states corresponds precisely to the fermionic Gaussian states~\cite{bravyi2002fermionic, terhal2002classical, knill2001fermionic, bravyi2004lagrangian, jozsa2008matchgates}. Introducing Majorana operators $c_\mu$ ($\mu=1,\ldots,2n$) satisfying $\{c_\mu,c_\nu\}=2\delta_{\mu\nu}$, these free unitaries are generated by quadratic Majorana operators. They induce the vector representation of $SO(2n)$ on the Majorana operators, $U^\dagger c_\mu U=\sum_\nu Q_{\mu\nu}c_\nu$ with $Q\in SO(2n)$, and the spinor representation of $\operatorname{Spin}(2n)$ on the physical states. 

To construct the central weights, we build on recent characterizations of the commutant across t copies ~\cite{helsen2022matchgate, zhao2021fermionic, wan2022matchgate, braccia2026commutant, sierant2026theory}. We introduce dressed Majoranas $\widetilde c_\mu^{(j)}=\Gamma^{(j)}c_\mu^{(j)}$, where $\Gamma^{(j)}=\prod_{i=1}^{j-1} \Gamma_i$ and $\Gamma_i$ is the parity operator on copy $i$. These operators satisfy the standard anti-commutation relations $\{\widetilde c_\mu^{(j)},\widetilde c_\nu^{(j')}\} = 2\delta_{\mu\nu}\delta_{jj'}$ across copies. In the dressed basis, the physical $\mathfrak{so}(2n)$ action applies identical rotations across all copies, generated by $g_{\mu\nu} = -\frac{i}{2}\sum_{j=1}^{t} \widetilde c_\mu^{(j)}\widetilde c_\nu^{(j)}$. 
Notably, this physical action commutes entirely with an algebra acting on the copy space $\mathfrak{so}(t)$, generated by $L_{rs} = -\frac{i}{2} \sum_{\alpha=1}^{2n} \widetilde c_\alpha^{(r)} \widetilde c_\alpha^{(s)}$, which  correlates modes between different copies. Because these two algebras act as mutual commutants, Howe duality \cite{howe1989remarks, howe1995perspectives} organizes the joint Hilbert space into a  direct sum 
$
    \mathcal H^{\otimes t} \simeq \bigoplus_\mu V_\mu^{\mathfrak{so}(2n)} \otimes W_\mu^{\mathfrak{so}(t)}$. 
As a result, the projectors separating the physical $\mathfrak{so}(2n)$ sectors are completely determined by the Casimirs of the dual copy algebra $\mathfrak{so}(t)$. 

For $t=2$, the copy algebra $\mathfrak{so}(2)$ has only one generator, $L_{12}$, whose spectrum spans the integers $m \in \{-n,\ldots,n\}$. 
As explained in the SM, the central projectors are directly given by the spectral projectors $\Pi_{|m|}$ of the Casimir operator $L_{12}^2$.
In this setting, the central weights connect to the known Majorana-degree purities via an invertible Krawtchouk transform~\cite{braccia2026commutant}, while their width recovers the non-Gaussianity quantifier of~\cite{bravyi2004lagrangian, barnum2003generalizations,
diaz2023showcasing} (see Appendix). Numerically, this enables us to compute the purities using matrix product operators (MPOs)~\cite{schollwock2011density} as explained in the SM. We leverage this approach for the ground-state characterization in Figure ~\ref{fig:profiles}.

For t=3, the dual algebra reduces to $\mathfrak{so}(3)\simeq\mathfrak{su}(2)$. Mapping the generators $(J_x,J_y,J_z)$ to $(L_{23},L_{31},L_{12})$, one can write central projectors using the spectrum of the quadratic Casimir $J^2=J_x^2+J_y^2+J_z^2$.
Moving to t=4, the Lie algebra isomorphism $\mathfrak{so}(4)\simeq\mathfrak{su}(2)_+\oplus\mathfrak{su}(2)_-$ allows one to construct factorized spectral projectors in direct analogy with the $t=3$ case. See  Appendix and SM. 
\par\vspace{0.25\baselineskip}

\textit{Magic/Non-stabilizerness QRT}. 
Examples so far have concerned Lie groups. The framework applies likewise to the QRT of magic, with the underlying finite Clifford group $G=\mathrm{Cl}_n$ and stabilizer states as free states \cite{gottesman1998heisenbergrepresentation,
veitch2014resource,howard2017application}. In the SM we leverage the well-characterized Clifford commutant \cite{gross2021schur,bittel2026complete}
to show that pure states at $t=4$  ($\mathrm{Cl}_n$ is a unitary 3-design \cite{zhu2017multiqubit, webb2016clifford, kueng2015qubit, zhu2016clifford}) occupy only the sectors denoted as $[4]^+$ and $[4]^-$, and are uniquely characterized by $\mathcal{W}_{[4]^+}=\zeta_2/d$, with $\zeta_k=2^{-(k-1)M_k}$ the stabilizer $k$-purity and $M_k$ the stabilizer $k$-Rényi entropy \cite{leone2022stabilizer}. Stabilizer states saturate $\mathcal{W}_{[4]^+}\le 1/d$, showcasing that Theorem \ref{thm:free-weight-profile} does not necessarily apply outside Lie-groups.

We also characterize the case $t=6$, for which pure states get weights on four invariant subspaces. These are nontrivial functions of the stabilizer $k$-purities  \(\zeta_{k}=2^{-(k-1)M_{k}}\) and of the genuine six-copy Bell-magic invariant
 $\nu$ \cite{bittel2026complete}. The framework reinterprets these raw invariants in the form of weights, as explicitly shown and illustrated in the Appendix.
\par\vspace{0.25\baselineskip}

\emph{Complexified free operations and convertibility}. So far, the central weights have characterized resourcefulness under reversible free operations. We now show that the same structure also provides information when considering invertible operations, which characterize stochastic state convertibility in nonunitary free operation protocols. The passage from local unitaries to SLOCC \cite{bennett2000exact,dur2000three} provides the guiding example: at the Lie-algebra level, it amounts to complexifying the algebra generating local unitaries, thereby introducing quantum operations. Motivated by this observation, let the free unitary operations of a QRT be generated by a real Lie algebra $\mathfrak g$ \footnote{While we focus on Lie groups, more general groups may admit nonunitary free operations arising from other constructions. See comments in Ref.~\cite{diaz2025unified}.}.  We define the complexified free operations (CFOs) as
\begin{equation}\label{eq:ACFO}
    A=\exp(X),
    \qquad
    X\in\mathfrak g_{\mathbb C}
    =\mathfrak g\oplus i\mathfrak g\,.
\end{equation}
As shown in Ref.~\cite{diaz2025unified}, these are genuine free operations: although generally non-unitary, they map free states to free states, up to normalization. We now ask which of the above invariants survive under this larger set of operations. 
The criterion for invariance is rather simple: while a weight after the action of $A$ \footnote{Notice that if $A$ represents a branch of a quantum channel, the postselected state must be
renormalized, which generally rescales homogeneous invariants but
does not change whether they vanish. } is $\mathcal{W}_\mu(A \rho A^\dag)={\rm tr}[\rho^{\otimes t} \Pi_\mu A^{\dag \otimes t}A^{\otimes t}]$ with $[A^{\otimes t},\Pi_\mu]=0$, it no longer holds that $A^\dag A=\id$. We need instead to find the trivial irreps $S_t\subset  \mathcal H^{\otimes t}$ and project therein. In fact, for those we necessarily have $g_i|\varphi\rangle=0$ for $g_i\in \mathfrak{g}$, $|\varphi\rangle \in S_t$ implying $A^{\otimes t}|\varphi\rangle=|\varphi\rangle$ for any $A$ of the form of Eq.\ \eqref{eq:ACFO}. 
Thus singlet sectors of
\(\mathcal H^{\otimes t}\) give genuine invariants under the
complexified action. These singlet sectors can also be identified through the necessary and sufficient condition $C|\psi\rangle=0$ for $C$ a quadratic Casimir.

Let us use the previous insights to provide an explicit generalization of the concept of concurrence \cite{uhlmann2000fidelity, rungta2001universal, wong2001potential, osterloh2005constructing}. Consider a singlet space $S_t$ of order $t$  with a basis $|w_a\rangle$ with $a=1,\dots, r_t$. We have 
$
   \mathcal{W}_{S_t}={\rm Tr}\left[\rho^{\otimes t}\sum_a |\omega_a\rangle \langle \omega_a|\right]$. 
Now, for $t=2k$ even, we can think of each $|\omega_a\rangle$ as a vectorization in $\mathcal{H}^{\otimes k}\otimes \mathcal{H}^{\otimes k}$ which we write as $|\omega_a\rangle\equiv |\Omega_a\rangle \rangle$. Hence, by writing $\rho^{\otimes t}=\rho^{\otimes k}\otimes \rho^{\otimes k}$ we obtain 
\begin{equation}\label{eq:vecCFO}
    {\rm Tr}\Big[\rho^{\otimes t}\sum_a |\omega_a\rangle \langle \omega_a|\Big]=\sum_a \langle \langle \Omega_a|\rho^{\otimes k}\Omega_a (\rho^{T})^{\otimes k}\rangle \rangle\,,
\end{equation}
leading us to the following result. 
\begin{theorem}
    The singlet sectors for $t=2k$ define generalized concurrences 
    \begin{equation}
     \mathcal{W}_{S_t}=   {\rm tr}_{\mathcal{H}^{\otimes k}}[\rho^{\otimes k} \widetilde{\rho^{\otimes k}}]\,,
    \end{equation}
    where
$
        \widetilde{\rho^{\otimes k}}=\sum_a \Omega_a (\rho^\ast)^{\otimes k}\Omega_a^\dag\,,
$
and where $|\Omega_a\rangle \rangle$ is a basis of the singlet space. The concurrences are CFO invariants for $\det(A)=1$. 
\end{theorem}
The invariance property follows directly from the unvectorization of Eq.\ \eqref{eq:vecCFO}.

For the standard theory of multipartite entanglement the identification of trivial sectors is direct:
one just needs to consider $\lambda^{(q)}=[l,l]$ for all $q$ with $t=2l$. In particular, $t=2$ identifies $\tilde{\rho}$ with the spin flipped state so that for two qubits we recover Wootter's concurrence \cite{wootters2001entanglement}. A similar result holds for fermions at $t=2$ with $\tilde{\rho}$ given by $\Omega=XYXY...$ or $\Omega'=\Gamma\Omega$, namely ${\rm tr}[\rho \Omega \rho^\ast \Omega^\dag]$ is a \emph{fermionic concurrence} (identified in \cite{gigena2015entanglement, schliemann2001quantum} for $n=4$ modes). 
At $t=4$ the standard theory of entanglement yields an invariant which for $n=3$ is proportional to the squared $3$-tangle. This corresponds to the entry $(0,0)$ in the Table of Fig. \ref{fig:profiles}. 
For fermions at $t=4$, the construction also reveals inequivalent classes under CFO transformations. For six fermionic modes, the corresponding four-copy concurrence vanishes for some states while remaining nonzero for others, proving that they cannot be connected by a CFO, even probabilistically. This connects directly with the inequivalent fermionic families identified in Refs.~\cite{levay2008three,sarosi2014entanglement}. See the Appendix.
\par\vspace{0.25\baselineskip}

Let us now  discuss briefly how the picture changes when we go from qubits to qudits. 
For the fundamental local action of $SU(d)$, Schur-Weyl
duality implies that no singlet exists below $t=d$; the first appears
in the fully antisymmetric sector and yields an invariant under
$SL(d,\mathbb C)\times SL(d,\mathbb C)$. Thus, for two qutrits a
concurrence-like invariant first arises at three copies with no ``spin-flip'' interpretation. By contrast,
when the same three-dimensional system is regarded as a spin-$1$
representation of $SU(2)$, namely we consider the QRT of \emph{spin coherence} \cite{radcliffe1971some, arecchi1972atomic, kitagawa1993squeezed}, angular-momentum addition produces a two-copy singlet. 
This comparison emphasizes that the invariant structure is determined by the chosen QRT and its group representation, rather than by the Hilbert-space dimension alone (see also SM). \par\vspace{0.25\baselineskip}

\emph{Perspectives}. 
We have seen that under a holistic viewpoint of the commutant, reversible free operations naturally organize resourcefulness into the probability distributions $\mathcal W_\mu^{(t)}$. Moreover, the corresponding singlet sectors provide invariants that constrain stochastic convertibility under CFOs.
Notably, these distributions also suggest a connection to resource monotonicity on average, a familiar property of entanglement measures \cite{gheorghiu2008separable}. 
In fact, as shown in Eq.\ \eqref{apeq:width} in the Appendix, the width of the distribution at $t=2$ is directly related to the $\mathfrak g$-purity, an established resource quantifier \cite{barnum2003generalizations,ragone2023unified}. A conjecture of Ref.~\cite{diaz2025unified} then implies that this width cannot increase on average under quantum channels with CFO Kraus operators. Thus, the central-weight distribution appears to also capture monotonic behavior under full CFO quantum channels. An insight left for future investigations.

Beyond resource characterization, the concentration of free states in a single invariant sector suggests that profile complexity may provide a useful perspective on state compressibility. In fact, Wick's theorem, whereby correlators of free states are entirely determined by expectation values on $\mathfrak{g}$, illustrates an extreme form of such simplification. This motivates investigating whether truncations in copy number or in the number of retained sectors could yield useful reduced descriptions of general states,  with potential computational applications.

The central weights also have a direct interpretation as the outcome probabilities of a weak Fourier sampling \cite{childs2007weak, montanaro2013survey} of $\rho^{\otimes t}$ over $G$, a standard primitive in quantum algorithms and property testing. Many known protocols rely on it, such as the parallelized SWAP test \cite{beckey2021computable}, three-tangle detection \cite{perez2026optimal}, stabilizer testing \cite{gross2021schur} and magic-state concentration \cite{rizzo2026universal}. This motivates developing quantum measurement protocols to access resource profiles without full state tomography, and investigating their sample complexity and implementation efficiency.

Let us finally comment on the generality of our starting assumption that reversible free operations form a group. The algebraic perspective on QRTs developed in Ref.~\cite{diaz2025unified} strongly suggests that this assumption always holds. In this approach, reversible free operations are identified with automorphisms of a preferred algebraic structure. Even when this structure is not itself a group, its automorphisms \emph{necessarily} form one.

\section{Acknowledgements}
We thank Antonio A. Mele for discussions on the Magic QRT. T.P.D. has been supported by grant PREP2022-000452, funded by MCIN/AEI/10.13039/501100011033 and the European Social Fund Plus; as well as by the U.S. Department of Energy (DOE) through a quantum computing program sponsored by the Los Alamos National Laboratory (LANL) Information Science \& Technology Institute. M.C. and N. L. D. acknowledge support by the Laboratory Directed Research and Development (LDRD) program of LANL under project number 20260043DR. N.L.D. was  also supported by the Center for Nonlinear Studies at LANL. This work was also supported by the Quantum Science Center (QSC), a National Quantum Information Science Research Center of the DOE.

\vspace{0.4cm}
\emph{Use of AI tools}.
The conceptual framework and central ideas of this work were developed by the authors, while LLMs substantially assisted with technical instantiations. This illustrates how the framework turns otherwise case-dependent questions into well-defined mathematical problems that can be efficiently explored.

\bibliography{references}

\clearpage

\newpage

\begingroup

\appendix

\section{Appendix}

\textbf{Relation with group Fourier decompositions}. 
Here we reinterpret the formalism of Ref.~\cite{bermejo2025characterizing}, which characterizes the resources present in a quantum state via group Fourier decompositions, from the perspective of the second-order commutant of the group. This allows one to import previous analytical and numerical calculations to the current framework.

Let us then begin by briefly summarizing the framework in \cite{bermejo2025characterizing}. Consider a Hilbert space $\mathcal{H}$ and a compact group $G$ represented in $\mathcal{H}$. In other words, we consider unitaries $R:G\to \mathcal{L}(\mathcal{H})$. One of the main insights in \cite{bermejo2025characterizing} is that for each choice of the group we can define a resource theory as follows \footnote{To be more precise, the framework proposed in \cite{bermejo2025characterizing} applies to any representation space and is not restricted to  $\mathcal{L}(\mathcal{H})$, which was the main example therein.}. Take a density matrix $\rho\in \mathcal{L}(\mathcal{H})$. Since the space of operators can be decomposed in irreps as $\mathcal{L}(\mathcal{H})=\oplus_\lambda \mathcal{L}_\lambda$ we can write $\rho=\sum_\lambda \rho_\lambda$ for $\rho_\lambda\in \mathcal{L}_\lambda$. 
We can then characterize the state by its weight on the different irreps. A natural choice is given by what we denote as $\lambda$-purities
$
    \mathcal{P}_\lambda(\rho)=||\rho_\lambda||^2$, 
namely the square of the Hilbert-Schmidt norm of the different components. 
If we take an orthonormal hermitian basis of each $\mathcal{L}_\lambda$ that we denote as $B_\lambda^{(i)}$
we can also write
$
      \mathcal{P}_\lambda(\rho)=\sum_i {\rm Tr}[\rho B_\lambda^{(i)}]^2$. 
In \cite{bermejo2025characterizing} these are the purities employed to characterize different families of states. In particular, a general qualitative result is that more complex states live in higher dimensional irreps.

The difference between the previous scheme and the one presented in the main text is that the latter uses  an irrep decomposition of $\mathcal{H}\otimes \mathcal{H}$ at $t=2$ instead of $\mathcal{H}\otimes \mathcal{H}^\ast$.
Let us now give an alternative point of view to the previous construction. Since we focused on quadratic invariance, we may also write
$
    \mathcal{P}_\lambda(\rho)=\sum_i {\rm Tr}[\rho^{\otimes 2} B_\lambda^{(i)}\otimes B_\lambda^{(i)}]
$
so that $\mathcal{P}_\lambda(\rho)={\rm Tr}[\rho^{\otimes 2} Q_\lambda]$ for
$
Q_\lambda=\sum_i B_\lambda^{(i)}\otimes B_\lambda^{(i)}$. 
One can easily verify that $[Q_\lambda,R(g)^{\otimes 2}]=0$. This means that $Q_\lambda \in \mathcal{C}_2$ for $\mathcal{C}_2=\text{comm}[R(g)^{\otimes 2}]$ the commutant of second order namely the set of all operators commuting with $R(g)^{\otimes 2}$.
We have thus mapped the characterization through $\mathcal{L}(\mathcal{H})$ to a characterization induced by a particular subset of the commutant that we denote as $\mathcal{A}=\text{span}[Q_\lambda]$.
In this sense  the use of the commutant at $t=2$ already encompass the main GFD of \cite{bermejo2025characterizing}.

Among the different purities, the component corresponding to the algebra
$\mathcal{P}_{\mathfrak{g}}(\rho)$ has a special role: For pure states 
$W(\rho)=1-\mathcal{P}_{\mathfrak{g}}(\rho)$ is a natural resource quantifier, equal to zero iff $\rho$ is free \cite{barnum2003generalizations, bermejo2025characterizing}.
Notably, 
\begin{equation}\label{apeq:width}
    W(\rho)=1-\mathcal{P}_{\mathfrak{g}}(\rho)
    =\sum_\mu d_\mu^2 \mathcal{W}_{\mu}^{(2)}(\rho)\,,
\end{equation}
where $d_\mu^2=\frac{k_{2\Lambda}-k_\mu}{k_{2\Lambda}-2k_\Lambda}$ for
$C^{(2)}|s,a,\mu\rangle=k_\mu |s,a,\mu\rangle$ so that
$C^{(2)}=\sum_i (g_i\otimes \mathbbm{1}+\mathbbm{1}\otimes g_i)^2
=\sum_\mu k_\mu \Pi_\mu$ (see SM).
We see that $W(\rho)$ is a direct measure of the width of $\{\mathcal{W}^{(2)}_\mu\}$.

Let us now notice that the main text construction mainly made use of the center of the commutant instead of the full space. In the  theories of entanglement and fermionic gaussianity the commutant at $t=2$ is essentially abelian so all these notions coincide.  When this happens we can always find an invertible linear transform between $\mathcal{W}^{(2)}_\mu(\rho)$ and $\mathcal{P}_\lambda(\rho)$. 
Notice that in general the transform combines different irreps of $\mathcal{L}(\mathcal{H})$ nontrivially. Thus the map from a nontrivial profile to a peaked one occurs because the $\mu$-profile can be understood as a transformation of the operator space profile that is non-local in $\lambda$. Below show explicit cases of these transforms.  \par\vspace{0.25\baselineskip}

\emph{Purity transform for entanglement QRT}. 
The irreps of
$\mathcal{L}(\mathcal{H})$ are given by the Pauli strings with fixed support:
$\mathcal{L}_{\boldsymbol{\alpha}}=\mathrm{span}\{\sigma_1\otimes\cdots\otimes\sigma_n\}$ with
$\sigma_i=\openone$ if $\alpha_i=0$ and $\sigma_i\in\{X,Y,Z\}$ if $\alpha_i=1$, for
$\boldsymbol{\alpha}\in\{0,1\}^n$. In the SM we derive the
relation between this basis (used to compute the purities in Ref.~\cite{bermejo2025characterizing})
and our PVM basis for the weights. Grouping the purities by Pauli weight,
$\mathcal{P}_k=\sum_{|\boldsymbol{\alpha}|=k}\mathcal{P}_{\boldsymbol{\alpha}}$, and the weights
by the number $w$ of singlets, the relation becomes the Krawtchouk transform
\begin{equation}
     \mathcal{W}^{(2)}_w(\rho)=\frac{1}{2^n}\sum_{k=0}^{n}(-1)^k\,K_{n-w}(k;n,4)\,\mathcal{P}_k(\rho),
  \label{eq:krawtchouk_ent}
\end{equation}
where $K_a(x;n,q)=\sum_{j=0}^a (-1)^j (q-1)^{a-j}\binom{x}{j}\binom{n-x}{a-j}$ 
are the $q$-ary Krawtchouk polynomials on $n$ qubits.
\par\vspace{0.3\baselineskip}

\emph{Purity transform for fermionic QRT}. 
The irreps of $\mathcal{L}(\mathcal{H})$ are given by Majorana monomials of order $k$, namely $\mathcal{L}_k=\text{span}\{c_{\mu_1}c_{\mu_2}\dots c_{\mu_k}\}$ for $\mu_1<\mu_2<...<\mu_k$. The corresponding transform of weights can be found by relating the basis of the commutant provided in the main text with the corresponding $Q_k$  operators. One finds
\small
\begin{equation}
\mathcal W_m^{(2)}(\rho)
=N_{mn}
\sum_{k=0}^{2n}(-1)^{\lfloor k/2\rfloor}\binom{2n}{k}^{-1}\!
 K_k(n-m;2n,2)
\mathcal P_k(\rho).
\end{equation}
    \normalsize
    for $N_{mn}\equiv \frac{2-\delta_{m0}}{2^n}\binom{2n}{n-m}$. 
For numerical implementations one may compute the purities $\mathcal{P}_k(\rho)$ directly from Majorana expectation values and then transforme accordingly. 
\par\vspace{0.3\baselineskip}

\textbf{Fermions at four copies and inequivalent states}\label{app:fermionsfourcopies}. 
Let us first write  
the spectral projectors for $t=3$. They take the polynomial form
\small
\begin{equation}
    P_\ell = \prod_{\substack{r=0 \\ r\neq\ell}}^n \frac{J^2-r(r+1)\id}{\ell(\ell+1)-r(r+1)}\,.
    \label{eq:t3-central-projector}
\end{equation}
\normalsize
For $t=4$, we can use the isomorphism
$\so(4)\simeq\su(2)_+\oplus\su(2)_-$ corresponding to 
$J_{\pm,x}=(L_{23}\pm L_{14})/2$,
$J_{\pm,y}=(L_{31}\pm L_{24})/2$, and
$J_{\pm,z}=(L_{12}\pm L_{34})/2$.
This defines two commuting $\su(2)$ algebras
with Casimirs
$C_\pm=\sum_aJ_{\pm,a}^2$. We can then introduce projectors $
    P_{\ell_+,\ell_-}=P^+_{\ell_+}P^-_{\ell_-}$ where each $P^\pm_{\ell_\pm}$ is defined as in Eq.\ \eqref{eq:t3-central-projector} of the $t=3$ case. However, now parity exchanges the two chiral factors,
$\Gamma_1P_{\ell_+,\ell_-}\Gamma_1=P_{\ell_-,\ell_+}$. Hence, for
$\ell_+\neq\ell_-$, the primitive central projector is 
\begin{equation}
    \Pi_{\ell_+,\ell_-}
=P_{\ell_+,\ell_-}+P_{\ell_-,\ell_+}\,.
\end{equation}
The fixed sectors
$P_{\ell,\ell}$ instead split into two parity extensions, as detailed
in the SM.

Let us now notice that at four copies, the quadratic Casimir $C^{(4)}=\sum_{\mu<\nu}g_{\mu\nu}^2$ of the physical $\so(2n)$ action is related to the two dual Casimirs $C_\pm=J_\pm^2$ through
$
    C^{(4)}=2\left[n(n+1)\id-C_+-C_-\right]$. 
Since $C^{(4)}$ vanishes precisely on the trivial physical representation, the singlet sectors are given by $(\ell_+,\ell_-)=(n,0)$ and $(0,n)$. 
\par\vspace{0.25\baselineskip}

We now focus on the case $n=6$ so that the singlet weights are 
$\mathcal{W}_{6,0}^{(4)}=\mathcal{W}_{0,6}^{(4)}$ for fixed parity states. We consider the following states \footnotesize\begin{equation}
\begin{split}
    \!\!\!\!\!|\text{W}_f\rangle&=\tfrac{1}{\sqrt{3}}\big[d^\dag_{A,0} d^\dag_{B,0} d^\dag_{C,1}+d^\dag_{A,0} d^\dag_{B,1} d^\dag_{C,0}+d^\dag_{A,1} d^\dag_{B,0} d^\dag_{C,0}\,\big]|0\rangle \\
    |\text{GHZ}_f\rangle&=\tfrac{1}{\sqrt{2}}\big[d^\dag_{A,0} d^\dag_{B,0} d^\dag_{C,0}+d^\dag_{A,1} d^\dag_{B,1} d^\dag_{C,1}\, \big]|0\rangle 
\end{split}
\end{equation}
\normalsize
for ladder fermionic operators satisfying the anticommutator algebra $[d_{x,i},d^\dag_{y,j}]_+=\delta_{xy}\delta_{ij}$, $i,j=0,1$, $x,y=A,B,C$. After a direct but cumbersome computation one obtains (see SM)
\begin{equation}
\begin{split}
      \mathcal{W}_{6,0}^{(4)}(|\text{W}_f\rangle)=0\,,\qquad  \mathcal{W}_{6,0}^{(4)}(|\text{GHZ}_f\rangle)=3/4928\,,
\end{split}
\end{equation}
thus proving that no $A\in e^{\mathfrak g_{\mathbb C}}$ can satisfy the conversion condition $|\text{GHZ}_f\rangle=A|\text{W}_f\rangle$. \par\vspace{0.3\baselineskip}

\textbf{QRT of Clifford magic at $t=6$}. As shown in the SM, the six-copy Clifford commutant
restricted to the subspace relevant for pure states gives rise to
four central projectors.
The corresponding weights are naturally related to three invariant
quantities: the stabilizer purities
$\zeta_k=d^{-1}\sum_{P\in\mathbb{P}_n}\langle P\rangle^{2k}$
for $k=2,3$, and
$\nu=d^{-2}\sum_{P,Q\in\mathbb{P}_n}
\langle P\rangle^2\langle PQ\rangle^2\langle Q\rangle^2$,
where $\langle P\rangle\equiv\langle\psi|P|\psi\rangle$.
Explicitly, for $n$ qubits and $d=2^n$, we obtain
\small
\begin{equation}
\begin{aligned}
    \mathcal W_B
    &=
    \frac{15\,\nu}{(d+2)(d+4)},\;
    \mathcal W_C
    =
    \frac{15}{d+8}
    \left(\zeta_2-\frac{3\nu}{d+2}\right),
    \\
    \mathcal W_{[6]^-}
    &=
    \frac{1-\zeta_3}{2},\:
    \mathcal W_{[6]^+}
    =
    \frac{1+\zeta_3}{2}
    -\frac{15\,\zeta_2}{d+8}
    +\frac{30\,\nu}{(d+4)(d+8)}.
\end{aligned}
\end{equation}
\normalsize
We remark how the weights reorganize the the raw invariants non trivial combination.

In Figure \ref{fig:clifford} we showcase these weights for a parameterized family states interpolating between a stabilizer and the magic state $\operatorname{CCZ}|+\rangle^{\otimes3}$. We also compare the spectrum with the one of the product state $|\varphi\rangle^{\otimes 3}$ for $|\varphi\rangle
 =
 \cos\left(\alpha/2\right)|0\rangle
 +
 e^{i\pi/4}\sin\left(\alpha/2\right)|1\rangle$ with 
 $
 \alpha \simeq 0.74$  chosen so that $M_2(|\varphi\rangle^{\otimes 3})=M_2(\operatorname{CCZ}|+\rangle^{\otimes3})$. We recall that $M_2$ is the only nontrivial contribution to weights at $t=4$.  This shows that the $t=6$ profile can resolve the structure of magic beyond that of $t=4$. 
\par\vspace{0.3\baselineskip}

\begin{figure}[t!]
    \centering
\includegraphics[width=\linewidth]{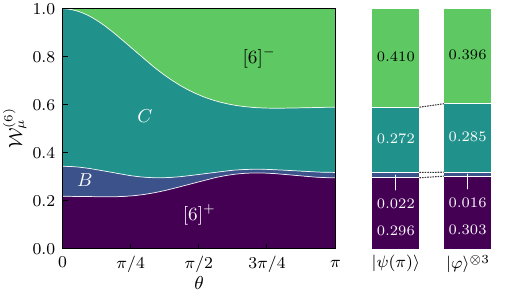}
    \caption{Clifford weights along $|\psi(\theta)\rangle=\operatorname{CCZ}(\theta)|+\rangle^{\otimes3}$ at $t=6$, interpolating from the stabilizer state \(|+\rangle^{\otimes3}\) at \(\theta=0\) to \(\operatorname{CCZ}|+\rangle^{\otimes3}\) at \(\theta=\pi\). $\mathcal{W}_{[6]^-}^{(6)}=0$ for stabilizer states. The last columns compare $|\psi(\pi)\rangle$ with the product state $|\varphi\rangle^{\otimes 3}$ chosen to have the same stabilizer entropy $M_2$.}
    \label{fig:clifford}
\end{figure}

\textbf{Considerations for mixed states}. 
Let us illustrate the main text point with the simple example of the  concurrence at $t=2$ copies and for two qubits.
Let $|\epsilon\rangle=(|01\rangle-|10\rangle)/\sqrt{2}$ and let
$\Pi_{S_2}=|\epsilon\rangle\langle\epsilon|\otimes
|\epsilon\rangle\langle\epsilon|$, yielding
$\operatorname{Tr}\left(\rho^{\otimes2}\Pi_{S_2}\right)
=\frac{1}{4}\operatorname{Tr}(\rho\widetilde{\rho})
=\frac{1}{4}|\langle\widetilde{\psi}|\psi\rangle|^2
=|\det(\Psi)|^2$ for pure states
$|\psi\rangle=\sum_{i,j}\Psi_{ij}|ij\rangle$. Thus
$4\operatorname{Tr}(\rho^{\otimes2}\Pi_{S_2})=C(\psi)^2$,
where $C$ is Wootters concurrence~\cite{wootters2001entanglement}.
However, a maximally mixed state has
$\operatorname{Tr}(\rho\widetilde{\rho})=1/4$ even though no entanglement
is present and $C(\rho)=0$.
This shows that the usual minimization over ensambles representing $\rho=\sum_i p_i|\psi_i\rangle\langle\psi_i|$, i.e., 
$C(\rho)=\min_{{p_i,|\psi_i\rangle}}
\sum_i p_i|\langle\widetilde{\psi}_i|\psi_i\rangle|$
differs from simply computing the corresponding weight for mixed states.
This difference follows from
$\rho^{\otimes2}=\sum_{i,j}p_ip_j
|\psi_i\psi_j\rangle\langle\psi_i\psi_j|$: terms with $i\neq j$ enter
$\operatorname{Tr}\left(\rho^{\otimes2}\Pi_{S_2}\right)$,
whereas the convex roof \cite{bennett1996mixed} averages the pure-state invariant of one ensemble
element at a time.
This phenomenon is even clearer at higher copy number. For example, at
$t=4$ the three-qubit all-singlet sector decomposes under simultaneous
permutations of the four copies as
$[2,2]^{\otimes 3}=[4]\oplus[1^4]\oplus3[2,2]$. 
Every pure fourth power $|\psi\rangle^{\otimes4}$ is globally symmetric, so
only the $[4]$ subspace is populated. A convex-roof extension therefore
involves only this sector, whereas a direct computation with
$\rho^{\otimes4}$ can populate the remaining subspaces.
We thus remark that the role of the commutant in identifying the pure state invariants from which the general mixed case is built.

On the other hand, the commutant contains useful mixed-state witnesses (see also \cite{tang2026witness}). For example, let $V_t$ be the cycle on $t$ copies, fixed by
$\operatorname{Tr}[V_t(X_1\otimes\cdots\otimes X_t)]
=\operatorname{Tr}(X_1\cdots X_t)$. Reversing the contractions on $B$
 gives $\Omega_t=V_{A,t}\otimes V_{B,t}^{-1}$ yielding 
\begin{equation}
p_t=\operatorname{Tr}\left[\rho^{\otimes t}\Omega_t\right]=\operatorname{Tr}\left[(\rho^{T_B})^t\right]\,,
\label{eq:pt-moments}
\end{equation}
where one may employ the partial transpose purities to define entanglement witnesses, such as 
$W_{\mathrm{PT}}(\rho)=p_3-p_2^2$ since $\rho^{T_B}\geq0$ \cite{peres1996separability} implies $p_3\geq p_2^2$. The operator $\Omega_t$ belongs to the commutant since it only involves permutations, however it is generally
not central.

\endgroup

\clearpage
\newpage

\onecolumngrid

\begin{center}
  \textbf{\large Supplemental Material for\\[2pt]
  ``Commutants and a Canonical Organization of Quantum Resources''}\\[10pt]
\end{center}
\vspace{0.5cm}

\addtocontents{toc}{\protect\setcounter{tocdepth}{2}}

\makeatletter
\renewcommand*\l@section{\@dottedtocline{1}{0pt}{3.4em}}
\renewcommand*\l@subsection{\@dottedtocline{2}{3.4em}{4.4em}}
\renewcommand*\l@subsubsection{\@dottedtocline{3}{7.8em}{5.2em}}
\makeatother

\begingroup
\hypersetup{linkcolor=black}
\small
\tableofcontents
\endgroup

\setcounter{equation}{0}
\setcounter{figure}{0}
\counterwithout*{equation}{section}
\setcounter{table}{0}
\setcounter{section}{0}
\renewcommand{\theequation}{S\arabic{equation}}
\renewcommand{\thefigure}{S\arabic{figure}}
\renewcommand{\thetable}{S\arabic{table}}
\renewcommand{\thesection}{S\Roman{section}}
\renewcommand{\thesubsection}{\thesection.\Alph{subsection}}
\renewcommand{\thesubsubsection}{\thesubsection.\arabic{subsubsection}}
\setcounter{secnumdepth}{3}   
 
\providecommand{\porting}[1]{{\color{blue}\small [#1]}}

\makeatletter
  \def\p@subsection{}
  \def\p@subsubsection{}
  \makeatother

 \newpage
%

\section*{Introduction}

This Supplemental Material (SM) accompanies our Letter, ``Commutants and a Canonical Organization of Quantum Resources''. Here we provide detailed derivations of results presented in the main text, descriptions of numerical methods, and additional analyses that complement the main discussion. Although largely self-contained, the SM follows the order in which the different topics are introduced in the Letter.

\section{Entanglement (Local unitaries group)}
\label{sm:ent}

This section characterizes the QRT of entanglement through the weight spectrum of its associated PVMs. First, we derive explicit expressions for the central weights. Then, we establish the connection between the two-copy central weights  and the operator-space purities introduced in Ref.~\cite{bermejo2025characterizing}, and compute the two-copy weight spectra for relevant quantum states. We further illustrate the formalism by providing a full four-copy characterization of the GHZ and W states. Next, we connect these central weights to standard measures in entanglement theory, demonstrating their role as a unified diagnostic tool for quantum resources. 

\subsection{The $t$-copy commutant and its central PVM}
\label{sm:ent:tcopies}

In order to derive the central weights for the QRT of entanglement we first need to find the irreducible representations induced by the group action. In particular, the theory of entanglement is grounded in the tensor product structure of the $n$-partite Hilbert space $\mathcal{H} = (\mathbb{C}^d)^{\otimes n}$ with local dimenson $d$. For now, we will restrict ourselves to the set of free operations given by reversible transformations. These free operations yield the group of local unitaries, $G = SU(d)^{\times n}$. This group acts through the representation $R(g) = U_1 \otimes \dots \otimes U_n$ for $g \in G$. Considering the action on $t$ copies of the Hilbert space, the group action becomes
\[
R(g)^{\otimes t}
=
\bigotimes_{q=1}^{n}U_q(g)^{\otimes t}.
\]
Here, $U_q(g)$ is an independent local unitary acting on qubit $q$. As a consequence, an operator $X\in \mathcal{L}(\mathcal{H}^{\otimes t})$ commutes with $R(g)^{\otimes t}$ if and only if it commutes with each single qubit action $U_q(g)^{\otimes t}$ separately. Hence, the full \(t\)-copy commutant $\mathcal C_{t,n}$ factorizes as

\begin{equation}
	\mathcal C_{t,n}
	=
	\bigotimes_{q=1}^{n}\mathcal C_{t,1},
	\qquad
	\mathcal C_{t,1}
	=
	\operatorname{Comm}\!\left(U^{\otimes t}\right).
\end{equation}
We recall that central weights are computed from the PVM spanning the center of the commutant. Given the previous factorization, finding a PVM in $Z(\mathcal C_{t,n})$ simplifies into finding a PVM in $Z(\mathcal C_{t,1})$ for the case of a single qubit. We know that in the case of $t$ copies, Schur-Weyl duality labels the central sectors $Z(\mathcal C_{t,1})$ by the irreducible representations of $S_t$, which are represented by Young diagrams of $t$ boxes. In the case of qubits, only diagrams with at most two rows appear~\cite{goodman2009symmetry}. This implies that the two-row valid sectors for the $t$-copies of qubit $q$ are
\begin{equation}
	\lambda^{(q)}=[\,t-m,\,m\,],\qquad 0\le m\le\Bigl\lfloor\frac t2\Bigr\rfloor ,
	\label{eq:two_row_diagrams}
\end{equation}
where $\lambda^{(q)}$ labels a given partition $\lambda \vdash t$ of qubit $q$, with $m$ the number of singlet pairs formed among the $t$ copies. Tensoring over $n$ qubits, the invariant sectors are labeled by the $n$-tuples
$\boldsymbol{\lambda}=(\lambda^{(1)},\dots,\lambda^{(n)})$ of such diagrams. Hence, the associated central projectors in $\mathcal C_{t,n}$ are
\begin{equation}
	\label{eq:Pi_lambda_general_t}
	\Pi_{\boldsymbol{\lambda}}=\bigotimes_{q=1}^{n}\Pi_{\lambda^{(q)}},
	\qquad
	\bigl|\{\boldsymbol{\lambda}\}\bigr|=\Bigl(\Bigl\lfloor\frac t2\Bigr\rfloor+1\Bigr)^{n},
\end{equation}
and the associated weights are
\[
\mathcal{W}^{(t)}_{\boldsymbol{\lambda}}(\rho)
=
\operatorname{Tr}(\Pi_{\boldsymbol{\lambda}}\rho^{\otimes t}).
\]

Following the main text, we group the sectors $\boldsymbol\lambda$ according to the number of qubits carrying singlet factors. Letting $m_{\text{max}} = \lfloor t/2 \rfloor$ denote the maximum singlet-pair label (e.g. $m=1$ for the $[1,1]$ singlet sector when $t=2$), we define
\begin{equation}
    w(\boldsymbol\lambda)
    = \bigl|\{q \in \{1,\dots,n\}:\ \lambda^{(q)} = [t - m_{\text{max}}, m_{\text{max}}]\}\bigr|
\end{equation}
as the number of qubits in the maximal singlet sector. The grouped projectors and their corresponding $t$-copy aggregate weights are then given by
\begin{equation}
    \Pi_w
    = \sum_{\boldsymbol\lambda:\, w(\boldsymbol\lambda)=w} \Pi_{\boldsymbol\lambda},
    \qquad
    \mathcal W^{(t)}_w(\rho)
    = \operatorname{Tr}\!\left[\rho^{\otimes t}\Pi_w\right]
    = \sum_{\boldsymbol\lambda:\,w(\boldsymbol\lambda)=w} \mathcal W^{(t)}_{\boldsymbol\lambda}(\rho).
    \label{eq:grouped_weights_t}
\end{equation}
Being sums of orthogonal central projectors, the set $\{\Pi_w\}_{w=0}^n$ forms a PVM in $Z(\mathcal C_t)$ that is invariant under permutations of the qubits.\\

After introducing the general commutant on $t$ copies, we can detail the construction of the central weights for two copies ($t = 2$). As we presented before, the full commutant is simply the tensor product of the single-pair commutants. In the case of two copies, this commutant is spanned by the basis $\{\mathbbm{1},S_q\}$:
\begin{equation}
\mathcal C_{2,n}=\bigotimes_{q=1}^n \mathcal C_{2,1}
=\bigotimes_{q=1}^n\mathrm{span}\{\mathbbm{1},S_q\}.
\end{equation}

Here, one notices that $S_q$ is Hermitian with $S_q^2=\mathbbm{1}$ and eigenvalues $\pm 1$. 
Therefore, to find a PVM basis for $\mathcal C_{2,1}$, we only need to construct the commuting projectors for $\{\mathbbm{1},S_q\}$:
\begin{equation}
    \Pi_{[2]} ^{(q)}=\frac{\mathbbm{1} +S_q}{2}, \qquad
    \Pi_{[1,1]} ^{(q)}=\frac{\mathbbm{1} -S_q}{2},
\end{equation}
with $\Pi_{[2]} ^{(q)}$ the projector on the symmetric subspace of the $q$'th qubit copy, having dimension 3 ($\operatorname{span}\{|00\rangle,|11\rangle,\frac{|01\rangle+|10\rangle}{\sqrt{2}}\}$), and $\Pi_{[1,1]} ^{(q)}$ the projector on the antisymmetric subspace of the $q$'th qubit copy, having dimension 1 ($\operatorname{span}\{\frac{|01\rangle -|10\rangle }{\sqrt 2}\}$). Therefore, the basis for $\mathcal C_{2,n}$ made out of projectors is:
\begin{equation}
\label{eq:Pi_in_swap_basis_a}
\Pi_{\boldsymbol{\lambda}}
=
\bigotimes_{q=1}^n \Pi_{\lambda^{(q)}}^{(q)}
=
\frac{1}{2^n}
\sum_{A\subseteq[n]}
(-1)^{\lvert A\cap\operatorname{supp}_{-}(\boldsymbol{\lambda})\rvert}\,S_A.
\end{equation}
Here,
\[
\boldsymbol{\lambda}\in\{[2],[1,1]\}^{\times n},
\]
where $\lambda^{(q)}=[2]$ corresponds to the symmetric representation and $\lambda^{(q)}=[1,1]$ corresponds to the antisymmetric representation. The sum runs over all possible subsets $A \subseteq [n]$, corresponding to the indices where the SWAP operator $S_q$ is chosen over the identity. As it is done in the main text, one can conveniently group the sectors $\boldsymbol{\lambda}$ by the number
\begin{equation}
w(\boldsymbol{\lambda})
=
\left|\operatorname{supp}_{-}(\boldsymbol{\lambda})\right|
\end{equation}
of antisymmetric sectors, yielding the weight sector projectors:
\begin{equation}
\label{eq:pi_w}
    \Pi_w
    =
    \sum_{\boldsymbol{\lambda} : w(\boldsymbol{\lambda})=w}
    \Pi_{\boldsymbol{\lambda}}.
\end{equation}

For $t=2$,
we use this projector to obtain $\mathcal{W}^{(2)}_w$, providing the results shown in Figure 2.

\subsection{Purity--Krawtchouk transform}

Once we have introduced the central weights, we establish the connection between the two-copy central weights used in the QRT of entanglement proposed in this work and the operator-space purities introduced in Ref.~\cite{bermejo2025characterizing}. Consider an \(n\)-qubit Hilbert space
\(\mathcal{H}=(\mathbb{C}^{2})^{\otimes n}\) and the local-unitary group
\(\mathrm{SU}(2)^{\times n}\), which acts independently on each qubit. Under the corresponding conjugation action, the single-qubit operator space decomposes into the one-dimensional scalar module
\(\mathcal{L}_{0}^{(i)}=\operatorname{span}\{\openone_i\}\) and the three-dimensional adjoint module
\(\mathcal{L}_{1}^{(i)}=\operatorname{span}\{X_i,Y_i,Z_i\}\). This implies that the full operator space decomposes as
\begin{equation}
\label{eq:n-qubit-operator-space-decomposition}
    \mathcal{L}(\mathcal{H})
    =
    \bigotimes_{i=1}^{n}
    \left(
        \mathcal{L}_{0}^{(i)}
        \oplus
        \mathcal{L}_{1}^{(i)}
    \right)
    =
    \bigoplus_{\boldsymbol{\alpha}\in\{0,1\}^{n}}
    \mathcal{L}_{\boldsymbol{\alpha}},
    \qquad
    \mathcal{L}_{\boldsymbol{\alpha}}
    =
    \bigotimes_{i=1}^{n}
    \mathcal{L}_{\alpha_i}^{(i)}.
\end{equation}

Each irreducible  module is therefore labeled by a bit string
\(\boldsymbol{\alpha}=(\alpha_1,\ldots,\alpha_n)\in\{0,1\}^{n}\). The value \(\alpha_i=0\) selects the scalar representation on qubit \(i\), whereas \(\alpha_i=1\) selects the adjoint representation. From here, it follows that
$\dim\mathcal{L}_{\boldsymbol{\alpha}} = 3^{w(\boldsymbol{\alpha})}$ where $w(\boldsymbol{\alpha})=
    \sum_{i=1}^{n}\alpha_i.$

In order to project into the modules $\mathcal{L}_{\boldsymbol{\alpha}}$, one needs to find an orthonormal Hermitian basis of $\mathcal{L}_{\boldsymbol{\alpha}}$. Here, one notices that with respect to the Hilbert--Schmidt inner product, this basis can be provided by the normalized Pauli strings
\begin{equation}
    \mathcal{B}_{\boldsymbol{\alpha}}
    =
    \left\{
        \frac{1}{\sqrt{2^{n}}}
        P_1\otimes\cdots\otimes P_n
        \;:\;
        \begin{array}{ll}
            P_i=\openone, & \alpha_i=0,\\[2pt]
            P_i\in\{X,Y,Z\}, & \alpha_i=1
        \end{array}
    \right\}.
    \label{eq:operator-module-Pauli-basis}
\end{equation}
So, following Ref.~\cite{bermejo2025characterizing}, the GFD purity associated with this module is
\begin{equation}
    \mathcal P_{\boldsymbol{\alpha}}(\rho)
    =
    \sum_{M\in\mathcal{B}_{\boldsymbol{\alpha}}}
    \left(
        \operatorname{Tr}[\rho M]
    \right)^{2}.
    \label{eq:GFD-purity-definition}
\end{equation}

Given that the elements of \(\mathcal{B}_{\boldsymbol{\alpha}}\) are Hermitian, each squared expectation value in Eq.~\eqref{eq:GFD-purity-definition} can be expressed on two copies. In particular, one finds:
\begin{equation}
    \mathcal P_{\boldsymbol{\alpha}}(\rho)
    = \sum_{M\in\mathcal{B}_{\boldsymbol{\alpha}}}
    \left(
        \operatorname{Tr}[\rho M]
    \right)^{2}
    = \sum_{M\in\mathcal{B}_{\boldsymbol{\alpha}}}
    \operatorname{Tr} 
    \left[
        \rho^{\otimes 2}Q_{\boldsymbol{\alpha}}
    \right],
    \qquad
    Q_{\boldsymbol{\alpha}}
    =
    \sum_{M\in\mathcal{B}_{\boldsymbol{\alpha}}}
    M\otimes M
    =
    \bigotimes_{i=1}^{n}Q_{\alpha_i}^{(i)},
    \label{eq:GFD-purity-two-copy-form}
\end{equation}

where \begin{equation}
    \begin{aligned}
        Q_{0}^{(i)}
        &=
        \frac{1}{2}
        \openone_i\otimes\openone_i,
        \\
        Q_{1}^{(i)}
        &=
        \frac{1}{2}
        \left(
            X_i\otimes X_i
            +Y_i\otimes Y_i
            +Z_i\otimes Z_i
        \right).
    \end{aligned}
    \label{eq:single-qubit-Q-operators}
\end{equation}

One can notice that these two operators form a basis of the single-site two-copy commutant. Indeed, the SWAP between the two copies of qubit \(i\) can be written as
\begin{equation}
    S_i
    =
    \frac{1}{2}
    \left(
        \openone_i\otimes\openone_i
        +X_i\otimes X_i
        +Y_i\otimes Y_i
        +Z_i\otimes Z_i
    \right)
    =
    Q_0^{(i)}+Q_1^{(i)}.
    \label{eq:swap-in-Q-basis}
\end{equation}
Considering this and given that \(\openone_i\otimes\openone_i=2Q_0^{(i)}\), it follows that
\begin{equation}
    \operatorname{span}\{Q_0^{(i)},Q_1^{(i)}\}
    =
    \operatorname{span}\{\mathbbm{1},S_i\}
    =
    \mathcal C_{2,1}.
    \label{eq:Q-basis-single-site-commutant}
\end{equation}

Since each factor \(Q_{\alpha_i}^{(i)}\) belongs to
\(\mathcal C_{2,1}\), the operator \(Q_{\boldsymbol{\alpha}}\) belongs to the full two-copy commutant
\(\mathcal C_{2,n}=\bigotimes_{i=1}^{n}\mathcal C_{2,1}\). The GFD purities are therefore expectation values of a basis of the two-copy commutant. 

We now relate this basis of $Q^{(i)}_{\alpha_i}$ operators to the central PVM basis presented in the main text. Following the previous section,  the symmetric and antisymmetric projectors on each qubit satisfies
\begin{equation}
    Q_0
    =
    \frac{1}{2}
    \left(
        \Pi_{[2]}+\Pi_{[1,1]}
    \right),
    \qquad
    Q_1
    =
    \frac{1}{2}
    \left(
        \Pi_{[2]}-3\Pi_{[1,1]}
    \right).
    \label{eq:Q-in-projector-basis}
\end{equation}

Tensoring these identities over all \(n\) qubits produces an invertible change of basis in \(\mathcal C_{2,n}\). Denoting now $b_i=0$ as the symmetric sector \([2]\) and $b_i=1$ as the antisymmetric sector \([1,1]\), one can define
\begin{equation}
    \Pi_{\boldsymbol b}
    =
    \bigotimes_{i=1}^{n}\Pi_{b_i}^{(i)},
    \qquad
    \mathcal W_{\boldsymbol b}^{(2)}(\rho)
    =
    \operatorname{Tr}
    \left[
        \rho^{\otimes 2}\Pi_{\boldsymbol b}
    \right],
    \label{eq:central-weight-definition}
\end{equation}
where \(\Pi_0^{(i)}=\Pi_{[2]}^{(i)}\) and
\(\Pi_1^{(i)}=\Pi_{[1,1]}^{(i)}\). The quantity
\(\mathcal W_{\boldsymbol b}^{(2)}(\rho)\) is the central weight of the sector specified by \(\boldsymbol b\).
The relationship between the basis elements of the two different theories allows one to find the change of basis between the GFD purities and the central-sector weights. To make this connection explicit, let's introduce the supports
\begin{equation}
    A
    =
    \operatorname{supp}(\boldsymbol{\alpha}),
    \qquad
    B
    =
    \operatorname{supp}(\boldsymbol{b}).
    \label{eq:purity-weight-supports}
\end{equation}
Recall that
\[
Q_{\boldsymbol{\alpha}}
=
\bigotimes_{i=1}^{n}Q_{\alpha_i}^{(i)},
\qquad
\Pi_{\boldsymbol b}
=
\bigotimes_{i=1}^{n}\Pi_{b_i}^{(i)},
\]
and that
\[
\mathcal P_{\boldsymbol{\alpha}}(\rho)
=
\operatorname{Tr}
\left[
\rho^{\otimes 2}Q_{\boldsymbol{\alpha}}
\right],
\qquad
\mathcal W_{\boldsymbol b}^{(2)}(\rho)
=
\operatorname{Tr}
\left[
\rho^{\otimes 2}\Pi_{\boldsymbol b}
\right].
\]

Then, computing the inverse of Eq.~\eqref{eq:Q-in-projector-basis} and applying it at every site gives
\begin{equation}
\Pi_{b_i}^{(i)}
=
\frac{1}{2}
\sum_{\alpha_i=0}^{1}
3^{(1-b_i)(1-\alpha_i)}
(-1)^{\alpha_i b_i}
Q_{\alpha_i}^{(i)}.
\end{equation}
The factor \(3\) appears when \(b_i=\alpha_i=0\), while the sign \((-1)\) appears when \(b_i=\alpha_i=1\). Tensoring over all sites gives
\begin{equation}
\Pi_{\boldsymbol b}
=
\frac{1}{2^{n}}
\sum_{\boldsymbol{\alpha}\in\{0,1\}^{n}}
3^{\sum_{i=1}^{n}(1-b_i)(1-\alpha_i)}
(-1)^{\sum_{i=1}^{n}\alpha_i b_i}
Q_{\boldsymbol{\alpha}}.
\end{equation}
The two exponents are
\[
\sum_{i=1}^{n}\alpha_i b_i
=
|A\cap B|,
\qquad
\sum_{i=1}^{n}(1-b_i)(1-\alpha_i)
=
n-|A\cup B|,
\]
because the second sum counts the sites belonging to neither \(A\) nor \(B\). Hence,
\begin{equation}
\Pi_{\boldsymbol b}
=
\frac{1}{2^{n}}
\sum_{\boldsymbol{\alpha}\in\{0,1\}^{n}}
3^{\,n-|A\cup B|}
(-1)^{|A\cap B|}
Q_{\boldsymbol{\alpha}}.
\end{equation}
Therefore, taking the expectation value in \(\rho^{\otimes 2}\) gives
\begin{equation}
    \mathcal W_{\boldsymbol{b}}^{(2)}(\rho)
    =
    \frac{1}{2^{n}}
    \sum_{\boldsymbol{\alpha}\in\{0,1\}^{n}}
    3^{\,n-|A\cup B|}
    (-1)^{|A\cap B|}
    \mathcal P_{\boldsymbol{\alpha}}(\rho).
    \label{eq:central-weights-from-GFD-purities}
\end{equation}
For later convenience, we can aggregate central weights as 
\begin{equation}
    \mathcal W_w^{(2)}(\rho)
    =
    \sum_{\substack{\boldsymbol b\in\{0,1\}^{n}\\
                    w(\boldsymbol b)=w}}
    \mathcal W_{\boldsymbol b}^{(2)}(\rho),
    \qquad
    w=0,\ldots,n.
    \label{eq:aggregated-central-weights}
\end{equation}

After this aggregation, the change of basis becomes a Krawtchouk transform. In particular, using the \(q\)-ary Krawtchouk polynomials:
\begin{equation}
     K_a(x;n,q)=\sum_{j=0}^a (-1)^j (q-1)^{a-j}\binom{x}{j}\binom{n-x}{a-j},
     \label{eq:Krawtchowk}
\end{equation}
for fixed \(w=|B|\) and \(k=|A|\), the coefficient obtained by summing over all sectors \(B\) of weight \(w\) is
\begin{equation}
    \begin{aligned}
        \sum_{\substack{B\subseteq[n]\\|B|=w}}
        3^{\,n-|A\cup B|}
        (-1)^{|A\cap B|}
        &=
        \sum_{j=0}^{w}
        (-1)^j3^{\,n-k-w+j}
        \binom{k}{j}
        \binom{n-k}{w-j} = 
        (-1)^kK_{n-w}(k;n,4).
    \end{aligned}
    \label{eq:Krawtchouk-coefficient}
\end{equation}
Here, binomial coefficients outside their natural will vanish. Therefore, Eq.~\eqref{eq:central-weights-from-GFD-purities} reduces to
\begin{equation}
    \mathcal W_w^{(2)}(\rho)
    =
    \frac{1}{2^{n}}
    \sum_{k=0}^{n}
    (-1)^k
    K_{n-w}(k;n,4)
    \mathcal P_k(\rho),
    \quad \text{where} \quad
    \mathcal P_k(\rho) = \sum_{\substack{\boldsymbol{\alpha}\in\{0,1\}^{n} \\ |\boldsymbol{\alpha}|=k}} \mathcal P_{\boldsymbol{\alpha}}(\rho),
    \label{eq:purity-Krawtchouk-transform}
\end{equation}

The inverse transformation follows either from Krawtchouk orthogonality or computing  $\mathcal P_{\boldsymbol{\alpha}}(\rho)$
as a function of  $\mathcal W_{\boldsymbol{b}}^{(2)}(\rho)$. Thus, the two-copy central weights and the operator-space GFD purities contain the same information while they are expressed in a different operator basis. The GFD purities use the basis obtained by contracting the scalar and adjoint operator modules, whereas the central weights use the PVM basis associated with the symmetric and antisymmetric two-copy sectors.

\subsection{Weight profiles of families of known states}
\label{sm:ent:profiles}
\label{sec:known_states}

\subsubsection{Second order commutant ($t=2)$}

From the previous subsection, we see that two-copy central weights are determined entirely by the subsystem purities through
\begin{equation}
\mathcal W_w^{(2)}(\rho)
=
\frac{1}{2^n}
\sum_{A\subseteq[n]}
K_w(|A|;n,2)\,
\operatorname{Tr}(\rho_A^2)
\label{two copy central weights}
\end{equation}
We now apply this relation to several standard families of states.

\medskip
\noindent\textbf{Product states.}\quad
For a pure product state, $\operatorname{Tr}(\rho_A^2)=1$ for every subsystem $A$.
The transform therefore gives
\begin{equation}
\mathcal W_w^{(2)}(\rho_{\mathrm{prod}})=\delta_{w,0},
\end{equation}
so the profile is entirely concentrated in the fully symmetric sector.

\medskip
\noindent\textbf{GHZ states.}\quad
For
\[
|\mathrm{GHZ}\rangle
=
\frac{1}{\sqrt2}
\left(
|0\rangle^{\otimes n}+|1\rangle^{\otimes n}
\right),
\]
all subsystems containing at least one but fewer than $n$ qubits have purity \(1/2\), while the empty subsystem and the full system have purity \(1\). Hence
\[
\operatorname{Tr}(\rho_A^2)
=
\frac12+\frac12\left(\delta_{A,\varnothing}+\delta_{A,[n]}\right).
\]
Using now that 
$K_w(0)=\binom nw$ and $K_w(n)=(-1)^w\binom nw$
gives
\begin{equation}
\mathcal W_w^{(2)}(\rho_{\mathrm{GHZ}})
=
\begin{cases}
\binom nw 2^{-n}+\frac12\delta_{w,0},
& w \text{ even},\\[4pt]
0,& w \text{ odd}.
\end{cases}
\end{equation}
For even $n$, this is related to the profile of
Ref.~\cite{bermejo2025characterizing} by the reversal
$\mathcal W_w^{(2)}=\mathcal P_{n-w}$.
\medskip

\noindent\textbf{W states.}\quad
For the W state,
\[
|W\rangle=\frac{1}{\sqrt n}\sum_{i=1}^n |e_i\rangle,
\]
the subsystem purity depends only on $s=|A|$,
\[
\operatorname{Tr}\rho_A^2
=
\frac{s^2+(n-s)^2}{n^2}.
\]
Its weight profile is therefore
\begin{equation}
\mathcal W_w^{(2)}(\rho_W)
=
\begin{cases}
\dfrac{n+1}{2n},&w=0,\\[4pt]
\dfrac{n-1}{2n},&w=2,\\[4pt]
0,&\text{otherwise}.
\end{cases}
\end{equation}

\medskip
\noindent\textbf{Dicke states.}\quad
For
\[
|D_k^n\rangle
=
\binom nk^{-1/2}\sum_{|x|=k}|x\rangle,
\]
permutation symmetry implies that the subsystem purity depends only on
$s=|A|$. Using the Schmidt decomposition across an $s|(n-s)$ bipartition,
\begin{equation}
\operatorname{Tr}(\rho_A^2)
=
\binom nk^{-2}
\sum_j
\binom sj^2
\binom{n-s}{k-j}^2.
\end{equation}
Substitution into Eq.~\eqref{two copy central weights} gives
\begin{equation}
\mathcal W_w^{(2)}(\rho_{{D_k}})
=
\frac{1}{2^n\binom nk^2}
\sum_{s=0}^n
\binom ns
K_w(s;n,2)
\sum_j
\binom sj^2
\binom{n-s}{k-j}^2.
\end{equation}

\medskip
\noindent\textbf{Haar-random pure states.}\quad
For a Haar-random pure state, the average subsystem purity is
\begin{equation}
\mathbb E_{\mathrm{Haar}}
\!\left[\operatorname{Tr}\rho_A^2\right]
=
\frac{2^s+2^{n-s}}{2^n+1},
\qquad s=|A|.
\end{equation}
Using linearity of the transform gives
\begin{equation}
\mathbb E_{\mathrm{Haar}}
\!\left[\mathcal W_w^{(2)}\right]
=
\begin{cases}
\dfrac{2\binom nw3^{n-w}}{2^n(2^n+1)},
& w \text{ even},\\[6pt]
0,&w\text{ odd}.
\end{cases}
\end{equation}
Thus the average profile is approximately binomial, with its weight
concentrated around $w\simeq n/4$.

\subsubsection{Fourth order commutant ($t=4)$}

Here we discuss how we obtained the results for the GHZ and W states at three qubits depicted in Figure 2 of the main text. We remark that for this system size and number of copies one may perform the calculation directly using exact arithmetic. In our case we employed \texttt{Mathematica} and some basic representation theory considerations described below.\\

Let us first recall that at $t=4$, Schur-Weyl duality
restricts the local sectors of a qubit to the three
Young diagrams $\lambda\in\{[4],[3,1],[2,2]\}$.
For three qubits, the sectors are therefore labeled by
$\boldsymbol{\lambda}\in\{[4],[3,1],[2,2]\}^{\times 3}$. From the $SU(2)$ side these correspond to spin $j=2,1,0$ respectively (the general rule is $j=\frac{\lambda_1-\lambda_2}{2}$ for a Young diagram $[\lambda_1,\lambda_2]$). These considerations allow us to write the corresponding central projectors directly from the spectrum of the Casimir $C$:
\begin{equation}
    \Pi_{[4]}=\frac{C(C-2)}{24}\,,\quad   \Pi_{[3,1]}=\frac{C(6-C)}{8}\,,\quad  \Pi_{[2,2]}=\frac{(C-2)(C-6)}{12}\,.
\end{equation}
We recall that $C\equiv J^2$, with $J_a=\frac12\sum_{r=1}^4 P_a^{(r)}$ ($a=1,2,3$). 
Using the identity $\operatorname{SWAP}_{rs}=\frac12(I+\sum_P P^{(r)}\otimes P^{(s)})$, where $\operatorname{SWAP}_{rs}$ swaps copies $r$ and $s$, the Casimir can be written as
\begin{equation}
C
=\sum_{r<s}\operatorname{SWAP}_{rs}\,.
\end{equation}
Thus, the local projectors can be constructed directly from the six SWAP operators acting on four qubits. All the previous steps require only $16\times16$ matrices.

Having constructed the local projectors, we can directly
evaluate the central weights
\begin{equation}
\mathcal W_{\boldsymbol{\lambda}}^{(4)}(|\psi\rangle)
=\langle\psi|^{\otimes 4}
\Pi_{\boldsymbol{\lambda}}
|\psi\rangle^{\otimes 4},
\qquad
\Pi_{\boldsymbol{\lambda}}
=\Pi_{\lambda^{(1)}}\otimes\Pi_{\lambda^{(2)}}
\otimes\Pi_{\lambda^{(3)}}.
\end{equation}
To evaluate these weights, we first reorder the
twelve qubits by grouping the four copies of each
physical qubit. In this ordering, the state can be
represented as a $16\times16\times16$ tensor, and each
local projector acts independently on one of its indices.
 In practice, we apply the local projectors
directly to the state vector and compute the
squared norm of the projected state. Finally, summing
over sectors related by permutations of the three qubits
yields the entries of Fig.~2, also reported in Table \ref{tab:fourcopy_ghz_w}. All computations are
performed exactly.

\begin{table}[t]
\centering
\begin{tabular}{lccc}
\hline\hline
$\boldsymbol{\lambda}$
& $N_{\boldsymbol{\lambda}}$
& $|W\rangle$
& $|\mathrm{GHZ}\rangle$ \\
\hline
$[4]^3$                   & 1 & $11/54$ & $1/6$ \\
$[4]^2[3,1]$              & 3 & $0$     & $0$ \\
$[4]^2[2,2]$              & 3 & $0$     & $0$ \\
$[4][3,1]^2$              & 3 & $25/54$ & $3/8$ \\
$[4][3,1][2,2]$           & 6 & $0$     & $0$ \\
$[4][2,2]^2$              & 3 & $2/27$  & $1/16$ \\
$[3,1]^3$                 & 1 & $1/9$   & $3/16$ \\
$[3,1]^2[2,2]$            & 3 & $4/27$  & $3/16$ \\
$[3,1][2,2]^2$            & 3 & $0$     & $0$ \\
$[2,2]^3$                 & 1 & $0$     & $1/48$ \\
\hline\hline
\end{tabular}
\caption{Four-copy central weights for the three-qubit
$|W\rangle$ and $|\mathrm{GHZ}\rangle$ states.
Sectors are grouped up to permutations of the three
physical qubits, with $N_{\boldsymbol{\lambda}}$
denoting the number of distinct permutations.
Each entry is the sum of the corresponding ordered
sector weights.}
\label{tab:fourcopy_ghz_w}
\end{table}

\subsection{Entanglement measures and polynomial invariants from central weights}
\label{sec:known_entanglement_invariants}

The central weight formalism provides a common representation for several quantities that have appeared independently in the literature on multipartite entanglement. In particular, the central weights organize many familiar entanglement measures into a hierarchy. In particular, these quantities can appear as a marginal of the central weight distribution, a combination over several sectors, or the population of a distinguished singlet sector.

We recall that in the case of a pure state $\rho=\ket{\psi}\!\bra{\psi}$, the central weights
$\mathcal W_{\boldsymbol\lambda}^{(t)}
    =
    \Tr\!\left[
       \rho^{\otimes t}\Pi_{\boldsymbol\lambda}\right]$ are a bi-degree $(t,t)$ polynomial in the amplitudes of $\ket{\psi}$. Hence, the number of copies defines a resolution scale. The invariants that cannot be constructed at low polynomial degree only become visible when sufficiently many copies are considered. In this section, we want to make the connection between some of those invariants and the central weights. Doing so, we want to stress the need to study more than two copies to resolve genuine multipartite entanglement information that is not visible to $t=2$.

\subsubsection{t=2: one-tangle, concentratable entanglement and concurrence}

We recall that for $t=2$ each qubit only defines two sectors. These are the symmetric sector $[2]$ and the antisymmetric sector $[1,1]$. For convenience, we label a joint sector by the subset
$A\subseteq[n]$ of qubits occupying the antisymmetric representation, and write its central weight as $\mathcal W_A^{(2)}$. As one can derive from \eqref{eq:Pi_in_swap_basis_a}, the central weights are related to the subsystem purities so that the complete two-copy central-weight profile is equivalent to the collection of all second-order subsystem purities. Computing the marginal probability of the simplest example, a given qubit $q$ that lies in the antisymmetric sector, one gets:
\begin{align}\label{eq:quadraticentropy}
    \sum_{A:\,q\in A}\mathcal W_A^{(2)}
    =
    \Tr\!\left[
       \rho_q^{\otimes2}\Pi_{[1,1]}
    \right]
    =\frac{1-\Tr\rho_q^2}{2}=\frac{1}{4}S(\rho_q)\,,
\end{align}
where we used that $\Pi_{[2]}+\Pi_{[1,1]}=\id$ in the other qubits and $S(\rho_q)=2(1-\Tr\rho_q^2)$ is the quadratic entanglement entropy of the bipartition $q$-rest. The latter is also denoted as the one-tangle \cite{coffman2000distributed} $\tau_q\equiv S(\rho_q)$. 
The one-tangle is therefore simply a marginal of the two-copy central-weight distribution, i.e. $\sum_{A:\,q\in A}\mathcal W_A^{(2)}=\tau_q/4$.\\

As an immediate consequence, other measures constructed from single-site linear entropies also become simple moments of this distribution. In particular, consider the concentratable entanglement introduced in Ref.~\cite{beckey2021computable}. For a set of parties $s\subseteq[n]$, concentratable entanglement is defined by
\begin{equation}
    \mathcal C_{\psi}(s)
    =
    1-\frac{1}{2^{|s|}}
    \sum_{S\subseteq s}\Tr\rho_S^2.
\end{equation}
From \eqref{two copy central weights}, we can prove that
\begin{equation}
    \Tr\rho_S^2
    =
    \sum_{A\subseteq[n]}
    (-1)^{|A\cap S|}
    \mathcal W_A^{(2)}\,.
\end{equation}
To derive this identity, recall that
$S_q=\Pi_{[2]}^{(q)}-\Pi_{[1,1]}^{(q)}$ and
$\mathbbm{1}=\Pi_{[2]}^{(q)}+\Pi_{[1,1]}^{(q)}$.
Expanding the tensor product gives
\begin{align}
S_S
&=\bigotimes_{q\in S}
(\Pi_{[2]}^{(q)}-\Pi_{[1,1]}^{(q)})
\otimes\bigotimes_{q\notin S}
(\Pi_{[2]}^{(q)}+\Pi_{[1,1]}^{(q)})=\sum_{b\in\{0,1\}^n}
(-1)^{\sum_{q\in S}b_q}
\bigotimes_{q=1}^n\Pi_{b_q}^{(q)}\\
&=\sum_{A\subseteq[n]}
(-1)^{|A\cap S|}\Pi_A,
\end{align}
where $\Pi_0^{(q)}=\Pi_{[2]}^{(q)}$ and
$\Pi_1^{(q)}=\Pi_{[1,1]}^{(q)}$.
In the second line, each binary string $b$ specifies
one of the $2^n$ terms in the expansion (for example $b=(0,1,0)$ means taking $\Pi_{[2]}^{(1)}\Pi_{[1,1]}^{(2)}\Pi_{[2]}^{(3)}$). Each $1$ value 
specifies an antisymmetric projector thus defining a set $A=\{q:b_q=1\}$. Only when an element of $A$  is also in $S$ a minus sign is added. 
Taking the expectation value in $\rho^{\otimes 2}$
and using the SWAP trick gives the desired result.

We thus obtain obtain
\begin{align}
    \frac{1}{2^{|s|}}\sum_{S\subseteq s}\Tr\rho_S^2
    &=
    \sum_A \mathcal W_A^{(2)}
    \frac{1}{2^{|s|}}
    \sum_{S\subseteq s}(-1)^{|A\cap S|} =
    \sum_{A:\,A\cap s=\varnothing}
    \mathcal W_A^{(2)}.
\end{align}
Normalization of the central weights, $
\sum_{A:A\cap s=\varnothing}\mathcal W_A^{(2)}
+
\sum_{A:A\cap s\neq\varnothing}\mathcal W_A^{(2)}=1$, therefore gives the final expression
\begin{equation}
    \mathcal C_{\psi}(s)
    =
    \sum_{A:\,A\cap s\neq\varnothing}
    \mathcal W_A^{(2)}\,.
\end{equation}
Thus, $\mathcal C_{\psi}(s)$ admits a simple probabilistic
interpretation in terms of central weights:
\emph{it is the probability that at least one party in $s$
occupies its antisymmetric two-copy sector}. This is a marginal of the full probability distribution $\mathcal W_A^{(2)}$.
In particular, for $s=\{q\}$, we recover
Eq.~\eqref{eq:quadraticentropy}. \\

Let us now explain the emergence of the concurrence from the framework. For two copies of a qubit, we can write the antisymmetric projector 
$\Pi_{[1,1]}=\frac{1}{2}\begin{pmatrix}
    0&0&0&0\\
    0&1&-1&0\\
     0&-1&1&0\\
       0&0&0&0
\end{pmatrix}$
as 
$\Pi_{[1,1]}
=
|\epsilon\rangle\langle\epsilon|$ for 
\begin{equation}\label{eq:epsstate}
|\epsilon\rangle
=
\frac{|01\rangle-|10\rangle}{\sqrt2}\,.
\end{equation}
 For any single-qubit operator,
$A\in GL(2,\mathbb C)$, acting identically on the two copies,
\begin{equation}
(A\otimes A)|\epsilon\rangle
=
\det(A)|\epsilon\rangle.
\end{equation}
Hence the antisymmetric subspace is preserved by arbitrary invertible local transformations, up to the scalar factor $\det(A)$, and it is strictly invariant for
$A\in SL(2,\mathbb C)$, for which $\det(A)=1$. For a pure two-qubit state one
can write $|\psi\rangle=\sum_{i,j}\Psi_{ij}|ij\rangle$ leading to $\langle \epsilon,  \epsilon|\psi\rangle^{\otimes 2}=\det(\Psi)$. 
One thus 
obtains
\begin{equation}
    \mathcal W_{[1,1],[1,1]}^{(2)}
    =
    \frac{C^2}{4},
\end{equation}
where C is Wootters-concurrence \cite{wootters2001entanglement} for the pure state $|\psi\rangle$. In this sense, the familiar spin-flip construction underlying concurrence is simply the projection of two copies onto the local singlet sectors, in agreement with Theorem 2.

\subsubsection*{t=3: the Kempe invariant}

We have just seen that the information contained in two copies depends only on subsystem purities. This means that they cannot resolve all forms of multipartite entanglement. The next independent information for three qubits appears at $t=3$. Let
\begin{equation}
    \mathcal W_{\mathrm{sym}}^{(3)}
    =
    \mathcal W_{[3],[3],[3]}^{(3)}
\end{equation}
denote the probability that all three local systems lie in the fully symmetric representation. Here $a,b,c$ are qubit labels. In addition to the one-tangles, this weight contains precisely the new degree-six local-unitary information represented by the Kempe invariant $\kappa$ \cite{kempe1999multiparticle}. Using the convention
\begin{equation}
    \kappa
    =
    3\Tr[(\rho_a\otimes\rho_b)\rho_{ab}]
    -\Tr\rho_a^3-\Tr\rho_b^3 ,
\end{equation}
which is permutation symmetric for a pure three-qubit state, one finds
\begin{equation}
    \mathcal W_{\mathrm{sym}}^{(3)}
    =
    -\frac{2}{9}
    +\frac13\sum_{q=a,b,c}\Tr\rho_q^2
    +\frac{2}{9}\kappa.
    \label{eq:Kempe_weight}
\end{equation}

 So central weights are directly related to the Kempe invariant, which is the genuinely new component of the three-copy profile after the lower-copy information contained in the one-tangles has been removed. 

\subsubsection*{$t=4$: the three-tangle}

For three qubits, genuine multipartite entanglement is quantified by the three-tangle $\tau_3$, which is proportional to the modulus of Cayley's degree-four hyperdeterminant~\cite{coffman2000distributed,miyake2003classification}. Because this hyperdeterminant is a quartic $SL(2,\mathbb{C})^{\times 3}$ invariant, it naturally emerges within our framework at four copies.

To understand its emergence from our framework, notice
that at four copies the local singlet sector is labeled
by $[2,2]$.  Its dimension is two, as follows immediately from the addition of four spin-\(1/2\) representations: \((0\oplus1)\otimes(0\oplus1)\) contains exactly two spin-zero representations. A basis for this sector is given by \(|u\rangle=|\epsilon_{12}\rangle|\epsilon_{34}\rangle\) and \(|v\rangle=|\epsilon_{13}\rangle|\epsilon_{24}\rangle\) where the indices label the copies. Both are singlets, and since \(\langle u|v\rangle=1/2\), they are linearly independent and therefore span the entire sector.
The states satisfy
$A^{\otimes 4}|u\rangle=\det(A)^2|u\rangle$,
 $A^{\otimes 4}|v\rangle=\det(A)^2|v\rangle$.

On the other hand, the original tensor expression
for the three-tangle \cite{coffman2000distributed} can
be straightfowardly written in our notation as
\begin{equation}
\tau_3(\psi)
=16\left|\langle u,u,v|\psi\rangle^{\otimes 4}\right|,
\end{equation}
where the three local singlet states act on the four
copies of the respective qubits.

To relate this contraction to our central weight,
we use the fact that $|\psi\rangle^{\otimes 4}$ is
invariant under permutations of the copies.
Although the global singlet sector has dimension
$2^3=8$, its intersection with the symmetric
subspace is one dimensional (one can see this by noting that the trivial irrep $[4]$ of $S_4$ appears only once when tensoring $[2,2]$).
As a consequence, the central
weight is determined entirely by the squared modulus
of the above contraction.
The only thing we need is the normalization factor. One can fix it directly by using a reference state such as the GHZ, for which $\mathcal W_{[2,2],[2,2],[2,2]}^{(4)}=1/48$ (see Table \ref{tab:fourcopy_ghz_w}). By using $\tau_3(|GHZ\rangle)=1$
we therefore obtain
\begin{equation}
\begin{aligned}
\mathcal W_{[2,2],[2,2],[2,2]}^{(4)}
=\frac{16}{3}
\left|\langle u,u,v|\psi\rangle^{\otimes 4}\right|^2
=\frac{\tau_3^2}{48}.
\end{aligned}
\end{equation}
Thus, just as concurrence arises from the projection
of two copies onto local singlets, the three-tangle
is recovered from the four-copy singlet sector,
in agreement with Theorem 2. See also the recent derivation in \cite{perez2026optimal}.

\newpage
\section{Non-Gaussianity (fermionic gaussian group)}
\label{sm:fermions}

\subsection{General theory}
Here we provide a self-contained discussion of the representation theory details associated with the fermionic gaussianity QRT. Consider a system of $n$ fermionic modes, described by Majorana operators
$\{c_\mu\}_{\mu=1}^{2n}$ satisfying
$\{c_\mu,c_\nu\}=2\delta_{\mu\nu}$. The corresponding Fock space
$\mathcal H_{\mathrm F}\simeq\mathbb C^{2^n}$ decomposes according to fermionic parity,
\begin{equation}
    \mathcal H_{\mathrm F}
    =
    \mathcal S_+\oplus\mathcal S_-,
    \qquad
    \Gamma=(-i)^n c_1\cdots c_{2n},
\end{equation}
where $\Gamma|\psi\rangle=\sigma|\psi\rangle$ for
$|\psi\rangle\in\mathcal S_\sigma$ and $\sigma=\pm1$. Active fermionic
Gaussian unitaries are generated by quadratic Majorana Hamiltonians and
therefore preserve parity. For the moment we take
$\mathcal H\equiv\mathcal H_{\mathrm F}$ and work with the full Fock space.
A small caution is that this representation is not irreducible:
$\mathcal S_+$ and $\mathcal S_-$ carry the two spinor irreps. Nevertheless,
keeping the full space makes the two-copy decomposition particularly
transparent, and we will fix the parity of the states only after developing
this decomposition.

\subsubsection{Two copies}
There is a rather convenient and explicit way to characterize the irreps at
two copies. Define fermions
\begin{equation}
    f_\mu=\frac{\widetilde c^{(1)}_\mu+i\widetilde c^{(2)}_\mu}{2},
\end{equation}
where we introduce the dressed Majoranas
$\widetilde c_\mu^{(1)}=c_\mu\otimes\mathbbm{1}$ and
$\widetilde c_\mu^{(2)}=\Gamma\otimes c_\mu$, which satisfy
$\{\widetilde c^{(a)}_\mu,\widetilde c^{(b)}_\nu\}
=2\delta_{ab}\delta_{\mu\nu}$, so that
$\{f_\mu,f^\dagger_\nu\}=\delta_{\mu\nu}$ for
$\mu,\nu=1,\ldots,2n$. Notice that these new fermions $f_\mu$ are related to
standard Dirac fermions acting in the two copies through a nontrivial
Bogoliubov transformation. Notably,
\begin{equation}
    (U^\dagger)^{\otimes 2}f_\mu U^{\otimes 2}
    =\sum_\nu Q_{\mu\nu}f_\nu,
\end{equation}
so that $U^{\otimes 2}|\Omega\rangle=|\Omega\rangle$ up to a phase for
$|\Omega\rangle$ the vacuum of $f_\mu$, as one can easily verify. Since
the $f_\mu$ form a set of $2n$ canonical fermionic modes, their
occupation-number states form a basis of $\mathcal H^{\otimes 2}$. Hence,
defining
\begin{equation}
    V_k=\operatorname{Span}\!\left\{
    f^\dagger_{\mu_1}\cdots f^\dagger_{\mu_k}|\Omega\rangle
    \; ;\; \mu_1<\mu_2<\cdots<\mu_k
    \right\},
\end{equation}
we first obtain the orthogonal decomposition
\begin{equation}
    \mathcal H^{\otimes 2}
    =
    \bigoplus_{k=0}^{2n}V_k,
    \qquad
    \dim V_k=\binom{2n}{k}.
\end{equation}
The creation operators transform in the defining vector representation of
$\mathrm{SO}(2n)$, and their anticommutation antisymmetrizes the tensor
indices. As a consequence,
\begin{equation}
    V_k\simeq\Lambda^k(\mathbb C^{2n}).
\end{equation}
These exterior-power representations are irreducible except at half filling
$k=n$, where $V_n$ splits into two irreducible halves.
Let
$
    \Gamma_1=\Gamma\otimes\mathbbm{1}$, $
    \Gamma_2=\mathbbm{1}\otimes\Gamma$.
Since every active Gaussian unitary commutes with parity, $\Gamma_1$
commutes with the diagonal action $U^{\otimes 2}$. Moreover, the definitions
above give
\begin{equation}
    \Gamma_1f_\mu\Gamma_1=-f_\mu^\dagger,
    \qquad
    \Gamma_1f_\mu^\dagger\Gamma_1=-f_\mu.
\end{equation}
Thus, $\Gamma_1|\Omega\rangle$ is proportional to the completely filled
$f$-fermion state and, more generally,
\begin{equation}
    \Gamma_1V_k=V_{2n-k}.
\end{equation}
Therefore, $\Gamma_1$ realizes the particle-hole transformation between
$\Lambda^k(\mathbb C^{2n})$ and $\Lambda^{2n-k}(\mathbb C^{2n})$. For
$k<n$, the spaces $V_k$ and $V_{2n-k}$ are consequently two equivalent
copies of the same irreducible representation, and
$V_k\oplus V_{2n-k}$ is the corresponding isotypic component. At half
filling, instead, $\Gamma_1$ maps $V_n$ to itself. Its two eigenspaces,
\begin{equation}
    \frac{\mathbbm{1}+\Gamma_1}{2}V_n,
    \qquad
    \frac{\mathbbm{1}-\Gamma_1}{2}V_n,
\end{equation}
are precisely the two irreducible halves of the middle exterior power.
Grouping equivalent summands into isotypic components therefore gives
\begin{equation}
    \mathcal H^{\otimes 2}
    =
    \bigoplus_{k=0}^{n-1}\left(V_k\oplus V_{2n-k}\right)
    \oplus \frac{\mathbbm{1}+\Gamma_1}{2}V_n
    \oplus \frac{\mathbbm{1}-\Gamma_1}{2}V_n.
\end{equation}

\subsubsection{Three and four copies: primitive central projectors}
The projectors constructed from the Casimirs of the copy algebra require a small refinement when we work on the full Fock space. Let
$\mathcal A_{t,n}=\operatorname{Alg}\langle L_{rs}:1\leq r<s\leq t\rangle$.
This algebra is contained in the commutant of the diagonal Gaussian action, but it is not the complete commutant: the parity $\Gamma_1$ of the first copy also commutes with every diagonal Gaussian unitary. In fact, as a vector space, the full commutant is \cite{braccia2026commutant}
\begin{equation}
\mathcal C_{t,n}
=
\mathcal A_{t,n}\oplus\Gamma_1\mathcal A_{t,n}.
\end{equation}
Therefore, a Casimir projector is central in $\mathcal C_{t,n}$ only if it also commutes with $\Gamma_1$. Moreover, even when it is central, it may be a sum of smaller central projectors. We call a central projector \emph{primitive} if it cannot be decomposed further in this way. These are the elementary projectors denoted by $\Pi$. \\

\emph{Three copies.} For $t=3$, the operators $(J_x,J_y,J_z)=(L_{23},L_{31},L_{12})$ generate $\so(3)\simeq\su(2)$. The eigenvalues of $J^2$ are $\ell(\ell+1)$, with $\ell=0,1,\ldots,n$, and we denote the corresponding spectral projectors by $P_\ell$, as in Eq.~(10) of the main text.
Parity acts on the three generators as $(J_x,J_y,J_z)\mapsto(J_x,-J_y,-J_z)$. It therefore leaves $J^2$ unchanged, and hence $[\Gamma_1,P_\ell]=0$. Since $P_\ell$ also commutes with all the $L_{rs}$, it is central in the full commutant. The subtlety is not that $P_\ell$ fails to be central; it is that it is not primitive.

Indeed, the total parity of the three copies, $\Gamma_{\mathrm{tot}}^{(3)}=\Gamma_1\Gamma_2\Gamma_3$, commutes with both the $L_{rs}$ and $\Gamma_1$. Its eigenvalue $\tau=\pm1$ therefore gives one further central label inside every spin-$\ell$ sector. The primitive central projectors are
\begin{equation}
\Pi_{\ell,\tau}
=
\frac{1}{2}
\bigl(\id+\tau\Gamma_{\mathrm{tot}}^{(3)}\bigr)P_\ell,
\qquad
\tau=\pm1,
\qquad
P_\ell=\Pi_{\ell,+}+\Pi_{\ell,-}.
\end{equation}
Thus $P_\ell$ is a coarser central projector obtained by adding the two primitive sectors. If $\rho$ has physical parity $\sigma$, then $\rho^{\otimes3}$ has total parity $\sigma$. As a consequence, only $\Pi_{\ell,\sigma}$ can contribute, which is why the weights of $P_\ell$ are sufficient for states of good parity.\\

\emph{Four copies.}
For $t=4$, the copy algebra splits as
$\so(4)\simeq\su(2)_+\oplus\su(2)_-$. Let
$P_{\ell_+,\ell_-}=P^+_{\ell_+}P^-_{\ell_-}$ be the joint spectral
projector of the two Casimirs $C_+$ and $C_-$, as in the main text.
The allowed $\ell_+$ and $\ell_-$ are both integers or both
half-integers and satisfy $\ell_++\ell_-\leq n$.

To understand the action of parity, recall that conjugation by the
first-copy parity $\Gamma_1$ changes the sign of every $L_{rs}$
involving copy $1$, while leaving the remaining generators unchanged.
Using the definitions of $J_{\pm,a}$, this gives
\begin{equation}
\Gamma_1J_{\pm,x}\Gamma_1=J_{\mp,x},
\qquad
\Gamma_1J_{\pm,y}\Gamma_1=-J_{\mp,y},
\qquad
\Gamma_1J_{\pm,z}\Gamma_1=-J_{\mp,z}.
\end{equation}
The minus signs in the $y$ and $z$ components disappear in the
quadratic Casimirs. Consequently,
$\Gamma_1C_+\Gamma_1=C_-$ and
$\Gamma_1C_-\Gamma_1=C_+$. Thus, parity maps the joint sector with
spins $(\ell_+,\ell_-)$ into the sector with the two spins exchanged:
\begin{equation}
\Gamma_1P_{\ell_+,\ell_-}\Gamma_1
=
P_{\ell_-,\ell_+}.
\end{equation}

When $\ell_+\neq\ell_-$, an ordered projector
$P_{\ell_+,\ell_-}$ does not commute with $\Gamma_1$ and is therefore
not central in the full commutant. The smallest central projector
containing it must also contain the sector to which parity sends it.
Hence the primitive central projector is
\begin{equation}
\Pi_{\ell_+,\ell_-}
=
P_{\ell_+,\ell_-}+P_{\ell_-,\ell_+},
\qquad
\ell_+\neq\ell_-.
\end{equation}
The labels $(\ell_+,\ell_-)$ and $(\ell_-,\ell_+)$ therefore describe
the same primitive central projector.

The diagonal case is different. When $\ell_+=\ell_-=\ell$, parity
maps $P_{\ell,\ell}$ to itself. Therefore $P_{\ell,\ell}$ is central,
just as $P_\ell$ was at three copies, but it is again not primitive.
Inside the diagonal block, the copy representation is
$V_\ell^{(+)}\otimes V_\ell^{(-)}$. Let $F_\ell$ denote the bare SWAP
of these two equal spin spaces,
\[
F_\ell
\left(
|\ell,m_+\rangle_+\otimes|\ell,m_-\rangle_-
\right)
=
|\ell,m_-\rangle_+\otimes|\ell,m_+\rangle_-.
\]
In the conventions used above, however, $\Gamma_1$ does not act as
this bare SWAP alone: it also produces a rotation by $\pi$ around the
$x$ axis in both spin factors. We must therefore define
\begin{equation}
S_\ell
=
e^{-i\pi(J_{+,x}+J_{-,x})}F_\ell
\end{equation}
on the diagonal block. This operator implements exactly the same
transformation of the two chiral algebras as $\Gamma_1$:
\begin{equation}
S_\ell J_{\pm,x}S_\ell=J_{\mp,x},
\qquad
S_\ell J_{\pm,y}S_\ell=-J_{\mp,y},
\qquad
S_\ell J_{\pm,z}S_\ell=-J_{\mp,z}.
\end{equation}
We extend $S_\ell$ by zero outside this block. It is Hermitian and
satisfies $S_\ell^2=P_{\ell,\ell}$; equivalently, its square is the
identity when restricted to the diagonal block.

Since $S_\ell$ and $\Gamma_1$ implement the same transformation of the
copy algebra, their product
$
K_\ell=\Gamma_1S_\ell
$
commutes with the copy algebra. Moreover, $S_\ell$ is invariant under
this transformation, so $K_\ell$ also commutes with $\Gamma_1$ and is
therefore central in the full commutant on this block. It satisfies
$K_\ell^2=P_{\ell,\ell}$ and consequently has eigenvalues $\pm1$
inside the block. The two primitive central projectors are therefore
\begin{equation}
\Pi_{\ell,\ell}^{\pm}
=
\frac{1}{2}
\bigl(P_{\ell,\ell}\pm\Gamma_1S_\ell\bigr)
=
\frac{1}{2}P_{\ell,\ell}
\bigl(\id\pm\Gamma_1S_\ell\bigr).
\end{equation}
The sign of $S_\ell$ only exchanges the names $+$ and $-$.

\subsection{Purity-Krawtchouk transform for fermions}
\label{sm:gfd:fermions}

Here we derive the transform between the weights at $t=2$
and the purities introduced in \cite{bermejo2025characterizing}.
We begin by considering the spectral weights associated with
$M=L_{12}$, and then obtain the central weights of the
main text.

Recall that the operator-space irreps are spanned by
products of $k$ distinct Majoranas. The full second-order
commutant is spanned by the operators
\cite{diaz2023showcasing}
\begin{align}\label{eq:Qt2}
Q_k^0 &=
\sum_{\mu_1<\cdots<\mu_k}
c_{\mu_1}\cdots c_{\mu_k}
\otimes c_{\mu_1}\cdots c_{\mu_k},
\nonumber\\
Q_k^1 &=
\sum_{\mu_1<\cdots<\mu_k}
\Gamma c_{\mu_1}\cdots c_{\mu_k}
\otimes c_{\mu_1}\cdots c_{\mu_k}.
\end{align}
In particular, the purities are
\begin{equation}
\mathcal P_k(\rho)=
\frac{(-1)^{\lfloor k/2\rfloor}}{d}
\operatorname{Tr}[\rho^{\otimes2}Q_k^0],
\end{equation}
where $d=2^n$.

On the other hand, the results of
\cite{braccia2026commutant} show that the subalgebra
generated by $M\equiv L_{1,2}$ is abelian, and that
the full commutant is obtained by adjoining the
first-copy parity $\Gamma_1$.
The Hermitian operator $M$ has eigenvalues
$\{-n,-n+1,\ldots,n\}$, so its spectral projectors are
\begin{equation}\label{eq:proj-M-t-2}
P_m=\prod_{\substack{s=-n\\s\neq m}}^n
\frac{M-s}{m-s}.
\end{equation}
An alternative basis of the full commutant is therefore
\begin{equation}
\mathcal C_{2,n}=
\operatorname{span}_{\mathbb C}
\{P_m,\Gamma_1P_m\mid m=-n,\ldots,n\},
\end{equation}
with dimension
\begin{equation}
\dim(\mathcal C_{2,n})=2(2n+1).
\end{equation}
This agrees with the basis of Eq.~\eqref{eq:Qt2}.

The change of basis between these operators was
developed in \cite{braccia2026commutant}. In our
conventions, define
\begin{equation}
E_{2k}=Q_{2k}^0,\qquad
E_{2k+1}=iQ_{2k+1}^1,
\end{equation}
as well as $\Gamma_1E_k$. We then obtain
\begin{equation}\label{eq:QfromP}
E_k=\sum_{m=-n}^n K_k(n-m;2n,2)P_m.
\end{equation}
Here we used the $q$-ary
Krawtchouk polynomials
\begin{equation}
K_a(x;N,q)=
\sum_{j=0}^a(-1)^j(q-1)^{a-j}
\binom{x}{j}\binom{N-x}{a-j}.
\end{equation}
Instead, in Ref.~\cite{braccia2026commutant},
the polynomials are defined as
\begin{equation}
K_a(x;N)=
\sum_{j=0}^a(-1)^j
\binom{x}{j}\binom{N-x}{a-j}.
\end{equation}
The two conventions are related simply by
$K_a(x;N)=K_a(x;N,2)$.
In particular,
$
K_k(n-m;2n)
=K_k(n-m;2n,2)$.
Thus Eq.~\eqref{eq:QfromP} is the result of
Ref.~\cite{braccia2026commutant} expressed in the
same $q$-ary convention used for the entanglement theory.

Using the orthogonality of the Krawtchouk
polynomials, we can now invert Eq.~\eqref{eq:QfromP}:
\begin{equation}
P_m=\frac{1}{d^2}\binom{2n}{n-m}
\sum_{k=0}^{2n}
\binom{2n}{k}^{-1}
K_k(n-m;2n,2)E_k.
\end{equation}
For a state of good parity, the odd-degree purities
vanish and we have
\begin{equation}
\operatorname{Tr}[\rho^{\otimes2}E_k]
=d(-1)^{\lfloor k/2\rfloor}\mathcal P_k(\rho).
\end{equation}
We therefore obtain the spectral weights
\begin{equation}
\begin{aligned}
\widetilde{\mathcal W}^{(2)}_m(\rho)
\equiv\operatorname{Tr}[\rho^{\otimes2}P_m]
=\frac{1}{d}\binom{2n}{n-m}
\sum_{k=0}^{2n}\binom{2n}{k}^{-1}
 K_k(n-m;2n,2)
(-1)^{\lfloor k/2\rfloor}\mathcal P_k(\rho).
\end{aligned}
\end{equation}

Finally, recall that parity exchanges $P_m$ and
$P_{-m}$. For states of good parity their expectation
values coincide, so the central weights of the main
text are
\begin{equation}
\mathcal W_m^{(2)}(\rho)=
(2-\delta_{m0})\widetilde{\mathcal W}_m^{(2)}(\rho),
\qquad 0\leq m\leq n.
\end{equation}
Hence the desired transform is
\begin{equation}
\mathcal W_m^{(2)}(\rho)
=\frac{2-\delta_{m0}}{d}\binom{2n}{n-m}
\sum_{k=0}^{2n}\binom{2n}{k}^{-1}
 K_k(n-m;2n,2)
(-1)^{\lfloor k/2\rfloor}\mathcal P_k(\rho).
\label{eq:weight_fermions_2_copies}
\end{equation}
This is the explicit transform between the
Majorana-degree purities and the two-copy central weights.

\subsubsection{Efficient MPO computation of the fermionic GFD purities}
\label{sec:fermionic-mpo}

In this section, we build an efficient tensor-network method for computing
the operator-space purities introduced in Ref.~\cite{bermejo2025characterizing}.
We denote by $n$ the number of fermionic modes in the system, equivalently the
number of qubits in the Jordan--Wigner representation. The index
$k=0,\ldots,2n$ labels the fermionic operator modules.

We recall that, under the adjoint action of $SO(2n)$, the operator space
decomposes as
\begin{equation}
    \mathcal L(\mathcal H)
    =
    \bigoplus_{k=0}^{2n}\mathcal L_k,
    \label{eq:majorana-operator-decomposition}
\end{equation}
where
\begin{equation}
    \mathcal L_k
    =
    \operatorname{span}
    \left\{
    c_{\mu_1}\cdots c_{\mu_k}:
    1\leq\mu_1<\cdots<\mu_k\leq2n
    \right\},
    \label{eq:majorana-operator-modules}
\end{equation}
with
\begin{equation}
    \dim\mathcal L_k=\binom{2n}{k}.
\end{equation}
Thus, $\mathcal L_k$ is the space spanned by products of exactly $k$
distinct Majorana operators. We will refer to $k$ as the \emph{weight} of the corresponding
operator sector. Notice that this should not be confused with the usual
Pauli weight.

In the Jordan--Wigner representation, the two Majorana operators associated
with site $j$ are
\begin{equation}
    c_{2j-1}
    =
    \left(\prod_{\ell=1}^{j-1}Z_\ell\right)X_j,
    \qquad
    c_{2j}
    =
    \left(\prod_{\ell=1}^{j-1}Z_\ell\right)Y_j,
    \qquad
    j=1,\ldots,n.
    \label{eq:majoranas-jordan-wigner-mpo}
\end{equation}

Having this in mind, it is useful now to understand how this weight $k$ appears
directly in the Pauli representation. At every site one can place two Majorana
operators, $c_{2j-1}$ and $c_{2j}$. Hence, we can choose neither of them, one of them, or both. If neither Majorana is chosen, the local operator is $I_j$. If one is chosen,
the local operator is $X_j$ or $Y_j$. Finally, if both are chosen, one obtains
\begin{equation}
    c_{2j-1}c_{2j}
    =
    Z_j,
\end{equation}
up to an irrelevant phase. Therefore, the local Pauli operators contribute to the total Majorana weight $k$ as
\begin{equation}
    I\longleftrightarrow 0,
    \qquad
    X,Y\longleftrightarrow 1,
    \qquad
    Z\longleftrightarrow 2
    \label{eq:local-fermionic-weight}
\end{equation}
.

The only additional effect comes from the Jordan--Wigner strings generated
by Majorana operators acting on sites to the right. Every such Majorana
contributes a factor $Z_j$ through the current site. If an even number of
Majoranas acts to the right, these factors cancel in pairs and the local rule
in Eq.~\eqref{eq:local-fermionic-weight} remains unchanged. If an odd number
acts to the right, one additional $Z_j$ remains. This exchanges the roles of $I$ and $Z$, while $X$ and $Y$ give the same contribution. Hence, each Pauli operator contributes as follows to the weight $k$:
\begin{equation}
\begin{array}{c|ccc}
 & I & X,Y & Z\\
\hline
\text{even parity to the right} & 0 & 1 & 2\\
\text{odd parity to the right}  & 2 & 1 & 0
\end{array}
\label{eq:local-pauli-weight-rule}
\end{equation}

We now use this rule to construct the projector onto $\mathcal L_k$ as an
MPO, which we denote
$\widehat\Pi_k$. With normalized Hilbert--Schmidt vectorization,
the corresponding GFD purity will be
\begin{equation}
    \mathcal P_k(\rho)
    =
    \langle\!\langle\rho|
    \widehat\Pi_k
    |\rho\rangle\!\rangle.
    \label{eq:majorana-purity-vectorized}
\end{equation}

At its core, applying this MPO amounts to computing the overlap of $|\rho\rangle\rangle$ with all Majorana operators having a fixed weight $k$. Introducing the local operator-space projectors
\begin{equation}
\begin{aligned}
    \pi_I&=|I\rangle\!\rangle\langle\!\langle I|,&
    \pi_X&=|X\rangle\!\rangle\langle\!\langle X|,\\
    \pi_Y&=|Y\rangle\!\rangle\langle\!\langle Y|,&
    \pi_Z&=|Z\rangle\!\rangle\langle\!\langle Z|,
\end{aligned}
\qquad
    \pi_{XY}=\pi_X+\pi_Y,
\label{eq:local-pauli-projectors}
\end{equation}
where $|I\rangle\!\rangle$, $|X\rangle\!\rangle$,
$|Y\rangle\!\rangle$, and $|Z\rangle\!\rangle$ are normalized local
Pauli vectors, we can now construct such MPO.

\begin{lemma}
For every $k\in\{0,\ldots,2n\}$, the module projector
$\widehat\Pi_k$ admits an exact MPO representation with maximum bond
dimension
\begin{equation}
    \chi_{\max}
    =
    \min(k,2n-k)+1.
    \label{eq:majorana-projector-max-bond}
\end{equation}
The same construction applies to both even and odd values of $k$.
Graphically, we write
\begin{equation}
    \widehat\Pi_k
    =
    \ingrp{1}{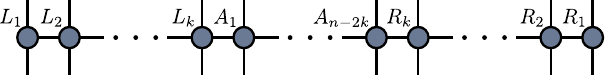}\, .
    \label{eq:majorana-projector-mpo}
\end{equation}
\end{lemma}

\begin{equation}
\begin{array}{cc}

\displaystyle
\ingrp{1}{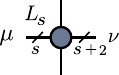}
=
\left[
\begin{matrix}
\pi_I    & \pi_{XY} & \pi_Z    &          &          \\
         & \pi_Z    & \pi_{XY} & \pi_I    &          \\
         &          & \ddots   & \ddots   & \ddots   \\
         &          &          & \pi_Z    & \pi_{XY} \\
         &          &          &          & \pi_I
\end{matrix}
\right]_{\mu,\nu}
&
\displaystyle
\ingrp{1}{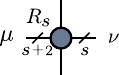}
=
\left[
\begin{matrix}
\pi_Z    &          &          &          \\
\pi_{XY} & \pi_I    &          &          \\
\pi_I    & \pi_{XY} & \pi_Z    &          \\
         & \ddots   & \ddots   & \ddots   \\
         &          & \pi_Z    & \pi_{XY} \\
         &          &          & \pi_I
\end{matrix}
\right]_{\mu,\nu}
\\[2em]
\multicolumn{2}{c}{
\displaystyle
\ingrp{1}{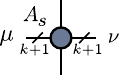}
=
\left[
\begin{matrix}
\pi_I    & \pi_{XY} & \pi_Z    &          &          \\
         & \pi_Z    & \pi_{XY} & \pi_I    &          \\
         &          & \ddots   & \ddots   & \ddots   \\
         &          &          & \pi_I    & \pi_{XY} \\
         &          &          &          & \pi_Z
\end{matrix}
\right]_{\mu,\nu}
}

\end{array}
\label{eq:explicit-even-majorana-tensors}
\end{equation}

\begin{proof}
The MPO can be understood as a counting procedure that reads the
Pauli string from right to left, i.e., from site $n$ down to site $1$. Its
virtual index keeps track of the Majorana weight accumulated by the sites
that have already been read.

Let $\mu$ denote the accumulated weight before a given site, i.e., the weight
carried by all sites to its right, and $\nu$ the weight after the site has
been read. Since at each site we may choose zero, one, or two Majoranas, the
weight can change as $\nu-\mu\in\{0,1,2\}$. By
Eq.~\eqref{eq:local-pauli-weight-rule}, the contribution of a site depends
only on the parity of the number of Majoranas acting to its right. Because
$X$ and $Y$ contribute one unit of weight while $I$ and $Z$ always contribute
an even amount, this parity is simply the parity of $\mu$. The local transition rule
reads
\begin{equation}
\begin{array}{c|ccc}
 & \nu=\mu & \nu=\mu+1 & \nu=\mu+2\\
\hline
\mu\ \mathrm{even}
    & \pi_I & \pi_{XY} & \pi_Z\\
\mu\ \mathrm{odd}
    & \pi_Z & \pi_{XY} & \pi_I
\end{array}
\label{eq:majorana-transition-table}
\end{equation}
Note that this rule is independent of $k$: the target weight only enters
through the boundary conditions. The MPO starts with weight $\mu=0$ at the right boundary and retains only
the paths that reach total weight $k$ at the left boundary. This is, every Pauli string defines a
unique path through the virtual space and it contributes only if it
corresponds to a product of exactly $k$ distinct Majoranas.  Since the local
Pauli sectors are mutually orthogonal, summing over all allowed paths gives
exactly the orthogonal projector $\widehat\Pi_k$.

The bond dimension of $\widehat\Pi_k$ follows directly from this counting
picture. Consider the bond between sites $j$ and $j+1$, after the $n-j$ sites
$j+1,\ldots,n$ have been read. On the one hand, each site contributes at most
two units of weight and the weight never decreases along a path, so the
accumulated weight satisfies $\mu\leq\min\bigl(k,2(n-j)\bigr)$. On the other hand, the
remaining $j$ sites can supply at most $2j$ units, so reaching the target
requires $\mu\geq k-2j$. Since every intermediate value is reachable in steps
of $0$, $1$, or $2$, all weights between these bounds are needed, and no
others. The allowed virtual weights at bond $j$ are thus
\begin{equation}
    \mathcal V_j^{(k)}
    =
    \left\{
       \mu\in\mathbb Z:
       \max\bigl(0,k-2j\bigr)
       \leq \mu\leq
       \min\bigl(k,2(n-j)\bigr)
    \right\},
    \label{eq:allowed-virtual-weights}
\end{equation}
with $\mathcal V_n^{(k)}=\{0\}$ and $\mathcal V_0^{(k)}=\{k\}$ fixing the
boundaries. The bond dimension at cut $j$ is
\begin{equation}
    \chi_j
    =
    \min\bigl(k,2(n-j)\bigr)-\max\bigl(0,k-2j\bigr)+1,
\end{equation}
which is maximal in the bulk of the chain and
equals $\chi_{\max}=\min(k,2n-k)+1$. 

The construction is symmetric under $k\mapsto\bar k=2n-k$. Multiplication by
the product of all $2n$ Majorana operators, which up to a phase is the
fermionic parity operator $Z^{\otimes n}$, maps each monomial in
$\mathcal L_{\bar k}$ to its complement in $\mathcal L_k$. Since this map acts
locally, and multiplication by $Z$ exchanges $I$ and $Z$ while mapping
$\{X,Y\}$ onto itself, the MPO for $\widehat\Pi_k$ is obtained from that of
$\widehat\Pi_{\bar k}$ through
\begin{equation}
    \pi_I\longleftrightarrow\pi_Z,
    \qquad
    \pi_{XY}\longrightarrow\pi_{XY},
    \label{eq:majorana-hodge-mpo}
\end{equation}
consistent with the symmetric bond dimension $\min(k,2n-k)+1$.
\end{proof}

Once $\widehat\Pi_k$ has been represented as an MPO,
$\mathcal P_k(\rho)$ follows from a standard MPS--MPO contraction, as in
Ref.~\cite{bermejo2025characterizing}. After computing the complete set
$\{\mathcal P_k(\rho)\}_{k=0}^{2n}$, we apply the Krawtchouk transformation
derived in Eq.~\eqref{eq:weight_fermions_2_copies} to obtain the
corresponding two-copy weights $\mathcal W_m^{(2)}(\rho)$.

\subsubsection{Additional weight profiles for representative many-body states}
\label{sec:known-state-majorana-profiles}

\begin{figure*}[t]
    \centering
    \includegraphics[width=\textwidth]{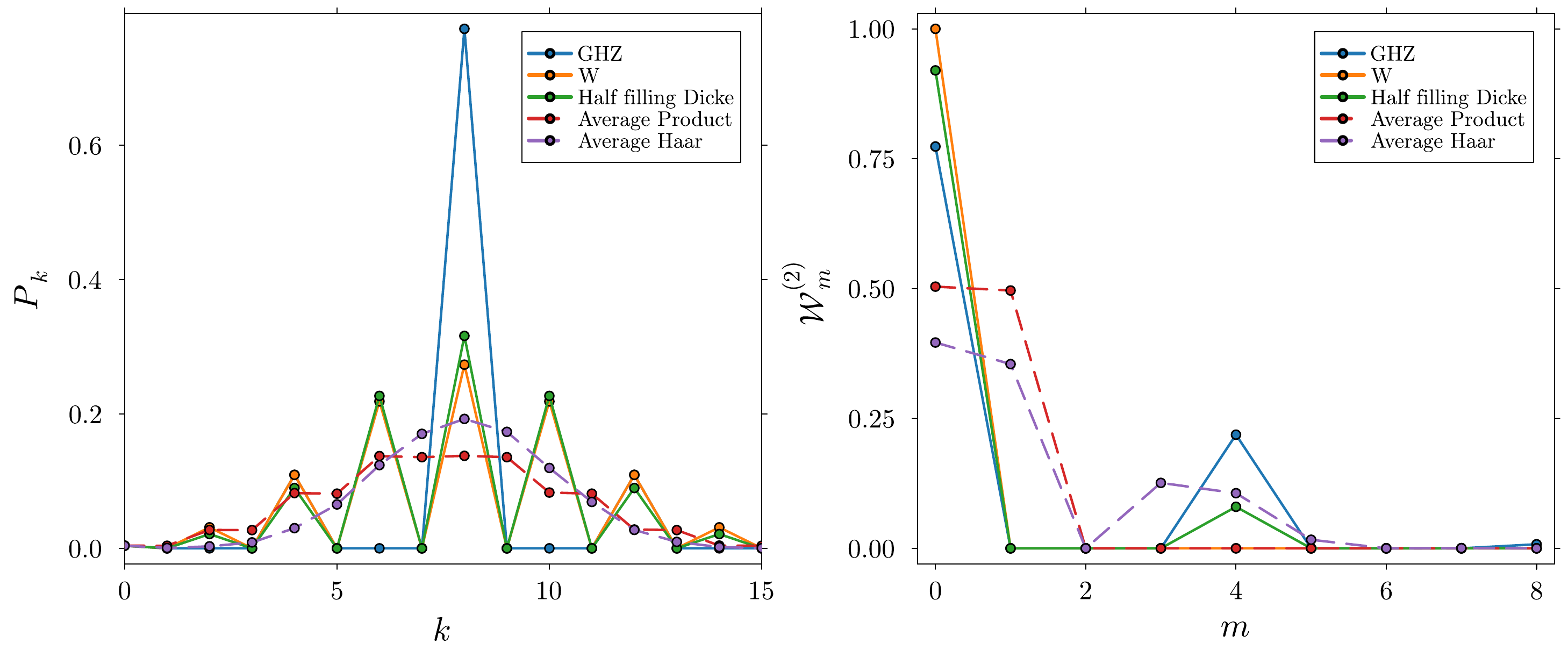}
    \caption{Purities \(\mathcal P_k\) and transformed two-copy
    weights \(\mathcal W_m^{(2)}\) for representative states of \(n=8\)
    fermionic modes. Solid curves correspond to
    \(|\mathrm{GHZ}\rangle\), \(|W\rangle=|D^8_1\rangle\), and the half-filled
    Dicke state \(|D^8_4\rangle\), while dashed curves show averages over
    single-qubit Haar product states and Haar-random pure states.}
    \label{fig:known-state-majorana-profiles}
\end{figure*}

We illustrate the two-copy weight profiles for several representative states of \(n=8\) fermionic modes. In Fig.~\ref{fig:known-state-majorana-profiles}, the Majorana-degree purities \(\mathcal P_k\) are obtained using the MPO projectors of Eq.~\eqref{eq:explicit-even-majorana-tensors}, and the corresponding central weights \(\mathcal W_m^{(2)}\) follow from the Krawtchouk transform in Eq.~\eqref{eq:weight_fermions_2_copies}. 

The figure highlights the different information carried by the two equivalent representations. First, we notice that a broad Majorana-degree profile \(\mathcal P_k\) does not by itself signal non-Gaussianity. The \(W\) state, for example, is a one-particle Slater determinant and therefore fermionic Gaussian, despite having support over several Majorana degrees. After the Krawtchouk transform, its weight is concentrated entirely in the free sector. The half-filled Dicke state is not a single Slater determinant and develops additional weight away from the free sector, although its profile remains strongly concentrated near it. The GHZ state shows a more pronounced redistribution into non-Gaussian sectors, including sectors farther from the free one, reflecting the coherence between configurations with distinct occupation levels.

The ensemble averages of product and Haar random states provide useful reference profiles. Generic qubit product states are not necessarily fermionic Gaussian in a fixed Jordan-Wigner encoding, illustrating that qubit separability and fermionic Gaussianity are distinct notions of resource. Haar-random states display a broader distribution over sectors, as expected for generic many-body states without a fixed fermionic parity.

Finally, the locations of the nonzero weights reflect the selection rules discussed above. One can notice that fixed-parity states such as GHZ and the Dicke states occupy a more restricted set of sectors, whereas ensembles without fixed parity can populate additional ones.

\subsection{Fermions at four copies and inequivalent states}

In this section we derive the results reported in the Appendix ``Fermions at four copies and inequivalent states''.

Namely, we prove that for six fermionic modes
\begin{equation}
\begin{split}
      \widetilde{\mathcal W}_{6,0}^{(4)}(|\text{W}_f\rangle)=0\,,\qquad  \widetilde{\mathcal W}_{6,0}^{(4)}(|\text{GHZ}_f\rangle)=\frac{3}{9856}\,.
\end{split}
\end{equation}
Here the weights are defined by the projectors 
\begin{equation}
 P_{\ell_+,\ell_-}=P^+_{\ell_+}P^-_{\ell_-}\,, \qquad P^\pm_\ell=\prod_{\substack{j\in\mathcal J_n\\j\ne\ell}}
 \frac{C_\pm-j(j+1)\id}{\ell(\ell+1)-j(j+1)}\,,
 \label{eq:projectors}
\end{equation}
for $C_\pm$ the Casimir of the $\mathfrak{su}(2)$ algebras. Notice that the central weight is $\mathcal W_{6,0}^{(4)}=2\widetilde{\mathcal W}_{6,0}^{(4)}$, with $ \Pi_{\ell_+,\ell_-}
=P_{\ell_+,\ell_-}+P_{\ell_-,\ell_+}$, with both terms contributing the same weight for states of good parity.

These $\mathfrak{su}(2)$ algebras are defined by \begin{equation}
 J_{\pm,x}=\frac{L_{23}\pm L_{14}}{2},\qquad
 J_{\pm,y}=\frac{L_{31}\pm L_{24}}{2},\qquad
 J_{\pm,z}=\frac{L_{12}\pm L_{34}}{2}\,,
 \label{eq:two-spins}
\end{equation}
with $[J_{\pm,a},J_{\pm,b}]=i\epsilon_{abc}J_{\pm,c}$ and $[J_{+,a},J_{-,b}]=0$. Hence $C_\pm=J_\pm^2$ commute and have eigenvalues $\ell_\pm(\ell_\pm+1)$ giving the above expression for the projectors. 
We also recall that 
\begin{equation}
      L_{rs}
    =
    -\frac{i}{2}
    \sum_{\alpha=1}^{2n}
    \widetilde c_\alpha^{(r)}
    \widetilde c_\alpha^{(s)}\,,
\end{equation}
where the supra-index in a dressed Majorana indicates the copy upon which it acts.

The essential idea of the calculation below is to compute
$\langle\psi|^{\otimes4}(C_-)^q|\psi\rangle^{\otimes4}$
for different values of $q$, employing the algebraic properties
of the operators and states involved. Unlike the three-qubit
entanglement example discussed above, a direct brute-force
calculation is not straightforward here, since the four-copy
fermionic Hilbert space has dimension $2^{24}$.
We therefore proceed analytically, developing the techniques
required to reduce the calculation to much smaller invariant
subspaces. \\

\subsubsection{Simplification via local spin-\(\tfrac12\)
representations and projections}
It will be necessary to develop a set of techniques to substantially simplify the computation.

We begin by introducing spin algebras for each physical Majorana index $\alpha$.  For each Majorana index $\alpha$, set
\begin{equation}
    \ell_{rs}^{(\alpha)}=-\tfrac i2\tc_\alpha^{(r)}\tc_\alpha^{(s)}\,,
\end{equation}
and define $s_{\alpha,\pm,a}$ by replacing every $L_{rs}$ in Eq.~\eqref{eq:two-spins} with $\ell_{rs}^{(\alpha)}$. Notice that $L_{rs}=\sum_\alpha  \ell_{rs}^{(\alpha)}$ so that $J_{\pm,a}=\sum_\alpha s_{\alpha,\pm,a}$. In words, we can think of the $\mathfrak{su}(2)$ algebras defined in \eqref{eq:two-spins} as arising from more elementary  $\mathfrak{su}(2)$ algebras, one for each physical mode, which as we show below are at most spin-$\tfrac{1}{2}$ representations.

Let's also introduce
\begin{equation}
\gamma_\alpha=\tc_\alpha^{(1)}\tc_\alpha^{(2)}\tc_\alpha^{(3)}\tc_\alpha^{(4)},
 \qquad
s_{\alpha,\pm}^{2}=\frac38(\id\mp\gamma_\alpha).
 \label{eq:local-chirality}
\end{equation}
Here $\gamma_\alpha$ is Hermitian and squares to the identity. The second equality follows from $(\ell_{23}^{(\alpha)})^2=(\ell_{14}^{(\alpha)})^2=\id/4$ and $\ell_{23}^{(\alpha)}\ell_{14}^{(\alpha)}=-\gamma_\alpha/4$. This gives $s_{\alpha,\pm,x}^2=(\id\mp\gamma_\alpha)/8$, with the same result for the other two components.
As a consequence, the four-dimensional space associated with these four Majoranas is a spin-$\tfrac12$ for one chiral algebra and a spin-zero space for the other. When $\gamma_\alpha=-1$ the active spin is $+$; when $\gamma_\alpha=+1$ it is $-$. Different $\alpha$ factors have commuting even algebras. Thus the copy representation is obtained by adding $2n$ local factors of type $(\tfrac12,0)\oplus(0,\tfrac12)$.

Consider now the singlet sector with projector $\Pi_{0,n}$. We will focus on $P_{0,n}$  since $P_{n,0}=\Gamma_1 P_{0,n} \Gamma_1$ which considering states of good parity gives the same weight.  Having a spin $n$ requires one to have $2n$ spin-$\tfrac{1}{2}$. This means that 
\begin{equation}\label{smeq:P0n}
    P_{0,n}=Q_+ \frac{1}{(2n)!}\prod_{j=0}^{n-1}[C_--j(j+1)\id]Q_+\,,
\end{equation}
where $Q_+=\prod_{\alpha=1}^{2n}\frac{\id + \gamma_\alpha}{2}$
is the projector onto local Casimirs values corresponding with spin-$\tfrac{1}{2}$. Namely, the projector $Q_+=\prod_\alpha Q_\alpha$ forces all
four-copies of local physical Majoranas to represent a spin-$\tfrac{1}{2}$. These projections
allow us to substantially simplify the calculation. 
In fact, our strategy will be to consider
the projected states and its moments
\begin{equation}
|v_\psi\rangle=Q_+|\psi\rangle^{\otimes4},\qquad
\mu_q(\psi)=\langle v_\psi|C_-^q|v_\psi\rangle\,,
\label{eq:moments}
\end{equation}
so that, using Eq.\ \eqref{smeq:P0n}
\begin{equation}
\widetilde{\mathcal W}_{0,6}^{(4)}(|\psi\rangle)
=\frac{\mu_6-70\mu_5+1708\mu_4-17544\mu_3
       +72000\mu_2-86400\mu_1}{12!}.
\label{eq:s24}
\end{equation}
The rest of the section develops the techniques required to compute these moments for the two inequivalent states. 
In order to proceed we need two results: the simplified action of $C_-$ inside the range of $Q_+$ and an explicit basis of the range so that we may expand the states in this basis. It is convenient to start with the second. \\

\emph{Basis of the range of $Q_+$}. Let us group the four copies of physical mode $j$ into the local ket
$|b_1b_2b_3b_4\rangle_j$. 
Write $Q_+=\prod_{j=1}^{6}Q_j$, where
$Q_j=(\mathbbm{1}+\gamma_{2j-1})(\mathbbm{1}+\gamma_{2j})/4\equiv \frac14(\id-YXYX)(\id-XYXY)$.
Their product gives the following action:
\begin{equation}
Q_j|b\rangle=
\begin{cases}
0,& |b|\text{ odd},\\[2pt]
\displaystyle\frac{|b\rangle+(-1)^{b_1+b_3}|\bar b\rangle}{2},
 & |b|\text{ even},
\end{cases}
\label{eq:local-projection}
\end{equation}
where $\bar b$ is the bitwise complement. From this we obtain the orthonormal eigenbasis (of eigenvalue $1)$
\begin{equation}
\begin{aligned}
|e\rangle&=\frac{|0000\rangle+|1111\rangle}{\sqrt2},&
|x\rangle&=\frac{|0011\rangle-|1100\rangle}{\sqrt2},\\
|y\rangle&=\frac{|0101\rangle+|1010\rangle}{\sqrt2},&
|z\rangle&=\frac{|0110\rangle-|1001\rangle}{\sqrt2}.
\end{aligned}
\label{eq:local-basis}
\end{equation}
We thus have $\operatorname{Ran}Q_+=
\operatorname{span}\{|e\rangle,|x\rangle,|y\rangle,|z\rangle\}^{\otimes6}$ and $\dim\operatorname{Ran}Q_+=4^6=4096$. 
\\

\emph{Action of $C_-$ in the range of $Q_+$}.
We first notice that the $+$ algebra acts trivially on $\operatorname{Ran}Q_+$. Hence, on that subspace,
$L_{14}=-L_{23}$, $L_{24}=-L_{31}$, and $L_{34}=-L_{12}$. Every $L_{rs}$ commutes with $Q_+$, so the same relations can be used for its powers. It follows that
\begin{equation}
C_-|v\rangle=H|v\rangle,\qquad
H=L_{12}^2+L_{13}^2+L_{23}^2,
\qquad |v\rangle\in\operatorname{Ran}Q_+.
\label{eq:restricted-casimir}
\end{equation}
In particular, $C_-^q|v_\psi\rangle=H^q|v_\psi\rangle$.

Let us now introduce dressed annihilation operators
$a_j^{(r)}=\Gamma^{\otimes(r-1)}\otimes d_j\otimes\mathbbm{1}^{\otimes(4-r)}$.
We can write
\begin{equation}
L_{rs}=\sum_{j=1}^{6}h_{j;rs},\qquad
h_{j;rs}=-i\bigl(a_j^{(r)\dagger}a_j^{(s)}
                   -a_j^{(s)\dagger}a_j^{(r)}\bigr).
\label{eq:hopping}
\end{equation}
Thus $L_{rs}$ transfers a fermion between copies $r$ and $s$ while preserving its physical-mode label. A single hopping term obeys
$h_{j;rs}^2=n_j^{(r)}+n_j^{(s)}-2n_j^{(r)}n_j^{(s)}$.
For distinct physical modes the hopping terms commute, since they are even operators on disjoint fermionic modes. Then,
\begin{equation}
L_{rs}^2=\sum_j h_{j;rs}^2+2\sum_{j<k}h_{j;rs}h_{k;rs}.
\label{eq:square}
\end{equation}
The Casimir therefore contains a diagonal return contribution and two-hop contributions. The next step makes use of the basis of the rank of $Q_+$ to further simplify these operations.

In the local basis~\eqref{eq:local-basis}, Eq.~\eqref{eq:hopping} becomes
\begin{equation}
\begin{aligned}
h_{12}=i\bigl(|z\rangle\langle y|-|y\rangle\langle z|\bigr)\,, \quad
h_{13}=i\bigl(|z\rangle\langle x|-|x\rangle\langle z|\bigr)\,, \quad
h_{23}=i\bigl(|x\rangle\langle y|-|y\rangle\langle x|\bigr)\,.
\end{aligned}
\label{eq:local-hopping}
\end{equation}
Here the physical-mode label has been suppressed. For example, $h_{12}|y\rangle=i|z\rangle$ and $h_{12}|z\rangle=-i|y\rangle$, which follows by applying the fermionic hop to the two occupation strings in each ket. All three operators annihilate $|e\rangle$, and
\begin{equation}
h_{12}^2+h_{13}^2+h_{23}^2
=2\bigl(|x\rangle\langle x|+|y\rangle\langle y|+|z\rangle\langle z|\bigr).
\label{eq:local-casimir}
\end{equation}
Thus the set of sites in state $e$ is conserved. These sites are spectators and can be fully ignored in computations. We denote the remaining sites as ``active''.
On a sector with $m$ active sites, Eqs.~\eqref{eq:restricted-casimir} and \eqref{eq:square} give
\begin{equation}
C^{(m)}_-=2m\,\mathbbm{1}+2\sum_{j<k}K_{jk},\qquad
K=h_{12}\otimes h_{12}+h_{13}\otimes h_{13}+h_{23}\otimes h_{23},
\label{eq:pair-casimir}
\end{equation}
where the sum runs only over active sites. The full two-site action is
\begin{equation}
K|ab\rangle=
\begin{cases}
|ba\rangle,&a\ne b,\\[2pt]
\displaystyle-\sum_{c\ne a}|cc\rangle,&a=b,
\end{cases}
\qquad a,b,c\in\{x,y,z\}.
\label{eq:pair-rule}
\end{equation}
For example, $K|xy\rangle=|yx\rangle$, whereas
$K|xx\rangle=-|yy\rangle-|zz\rangle$. These are the basic rules that we can directly apply to compute weights, as shown below. 
\\

\subsubsection{Computing the weights}
We are finally in a position to compute the weights. The first step is to write the states $|v_\psi\rangle$ in the nontrivial eigenbasis of $Q_+$. We then apply the rules developed above concerning the action of $C_-$ in this basis. \\

\emph{States in the $\{e,x,y,z\}$ basis}.
We now expand the projected states using Eq.~\eqref{eq:local-projection},
keeping the physical-mode order $(A0,A1,B0,B1,C0,C1)$.
Every surviving local occupation ket contributes
$\pm1/\sqrt2$ to one of the states in
Eq.~\eqref{eq:local-basis}. The six local projections therefore
give an overall factor $1/8$. Since each term in the original
four-copy expansion has amplitude $1/4$ for GHZ and $1/9$
for $W$, each surviving term contributes with magnitude
$1/32$ and $1/72$, respectively.

We must also take into account the fermionic signs associated with grouping: the local basis used for $Q_j$ groups the copies by physical mode,
whereas the original tensor product orders the dressed creation
operators by copy. Changing between these orderings introduces
fermionic signs. To give a simple example consider two modes in two copies, one has $$
a_1^{(1)\dagger}a_2^{(1)\dagger} a_1^{(2)\dagger}a_2^{(2)\dagger}
 |\mathrm{vac}\rangle=
-\underbrace{a_1^{(1)\dagger}a_1^{(2)\dagger}}_{\text{mode }1}
 \underbrace{a_2^{(1)\dagger}a_2^{(2)\dagger}}_{\text{mode }2}
 |\mathrm{vac}\rangle\,.$$ 
The minus sign arises from exchanging $a_2^{(1)\dagger}$ and
$a_1^{(2)\dagger}$, which anticommute. In general, the regrouping
sign is $(-1)^\chi$, where $\chi$ counts the occupied pairs whose
order is reversed. For four copies the idea is the same giving the following rule. If $b_j^{(r)}$ denotes the occupation
of mode $j$ in copy $r$, this sign is $(-1)^\chi$ for
\begin{equation}
\chi=\sum_{r<s}\sum_{j>k}b_j^{(r)}b_k^{(s)}\pmod2.
\end{equation}
Indeed, $r<s$ means that $a_j^{(r)\dagger}$ precedes
$a_k^{(s)\dagger}$ in the original copy ordering, while $j>k$
means that their order is reversed when grouping by physical mode.
The factor $b_j^{(r)}b_k^{(s)}$ counts this exchange only when
both modes are occupied.
The signs below include both this
reordering and the signs in the local basis.\\

Let us first consider the GHZ state. Its two occupation components,
$|X\rangle \equiv|101010\rangle$ and $|Y\rangle \equiv |010101\rangle$, are complementary.
A four-copy term survives only if each component occurs an
even number of times; otherwise every local occupation
string has odd weight and is annihilated by $Q_j$.
There are therefore two possibilities.

If all four copies contain the same component (i.e. terms $|XXXX\rangle, |YYYY\rangle$), every local
string is either $0000$ or $1111$. Both project onto
$|e\rangle/\sqrt2$, so the two such terms each contribute
$|eeeeee\rangle/32$.

If each component occurs twice, (such as in $|XXYY\rangle$) there are six arrangements
among the four copies. These give two contributions to each
of $|xxxxxx\rangle$, $|yyyyyy\rangle$, and $|zzzzzz\rangle$. For example, in $|XXYY\rangle$, the first physical mode gives
the local string $|1100\rangle$, while the second gives
$|0011\rangle$, with this pattern repeated across the six modes.
Among the states in Eq.~\eqref{eq:local-basis}, both strings
have nonzero overlap only with $|x\rangle$. More explicitly,
$Q_j|1100\rangle=-|x\rangle/\sqrt2$ and
$Q_j|0011\rangle=|x\rangle/\sqrt2$.
The three minus signs therefore give
$Q_+|XXYY\rangle=-|xxxxxx\rangle/8$ in the grouped basis,
since the fermionic reordering sign for this term is positive.
Including its amplitude $1/4$ in the original four-copy
expansion gives the contribution $-|xxxxxx\rangle/32$. Similarly, all terms where each component occurs twice has coefficient $-1/32$: the $x$ and $z$
terms acquire three minus signs from the local projections,
while the $y$ terms acquire their minus sign from the
fermionic reordering. Thus
\begin{equation}
|v_{\mathrm{GHZ}_f}\rangle
=\frac1{16}\bigl(
|eeeeee\rangle-|xxxxxx\rangle
-|yyyyyy\rangle-|zzzzzz\rangle
\bigr).
\label{eq:projected-ghz}
\end{equation}\\

For $W_f$, the three occupation components are
$|X\rangle=|101001\rangle$, $|Y\rangle=|100110\rangle$, and $|Z\rangle=|011010\rangle$.
Each has a distinct occupied mode among $A1,B1,C1$.
Consequently, requiring even occupation across the four
copies at these modes forces each component to occur an
even number of times. The surviving terms therefore contain
either four identical components or two copies of each
of two distinct components.

The three choices with all four components equal each
contribute $|eeeeee\rangle/72$, giving a total coefficient
$3/72=1/24$.

For two distinct components, consider first $|X\rangle$ and
$|Y\rangle$. Their occupations agree on $(A0,A1)$, where both
have $10$, and differ at the other four modes. In any arrangement
containing two copies of each component, the local strings
at $A0$ and $A1$ are therefore $1111$ and $0000$, respectively.
These project onto the two $e$ factors.

For example, in $|XXYY\rangle$, the local strings at the
remaining modes $(B0,B1,C0,C1)$ are $1100$, $0011$, $0011$,
and $1100$. All four project onto $|x\rangle$, and their two
minus signs cancel. Including the six local normalization
factors gives $Q_+|XXYY\rangle=|eexxxx\rangle/8$ in the
grouped basis. The other arrangements follow similarly:
\begin{equation}
\begin{aligned}
Q_+|XXYY\rangle=Q_+|YYXX\rangle&=\frac18|eexxxx\rangle,\\
Q_+|XYXY\rangle=Q_+|YXYX\rangle&=\frac18|eeyyyy\rangle,\\
Q_+|XYYX\rangle=Q_+|YXXY\rangle&=\frac18|eezzzz\rangle.
\end{aligned}
\end{equation}
The fermionic reordering sign is positive in all six cases.
Thus there are two contributions for each common letter
$a\in\{x,y,z\}$ on the four active sites.

The same reasoning applies to the other component pairs.
The components $X,Z$ agree on $(B0,B1)$ and therefore produce
$|aaeeaa\rangle$, while $Y,Z$ agree on $(C0,C1)$ and produce
$|aaaaee\rangle$. Each resulting ket again receives two
contributions, each with coefficient $1/8$ before including
the original four-copy amplitude $1/9$.
 Each contribution therefore has coefficient
$1/72$, giving $2/72=1/36$ for each resulting ket.
The three choices of the component pair place the two
$e$ factors at the beginning, middle, or end. Hence
\begin{equation}
|v_{W_f}\rangle=\frac1{24}|eeeeee\rangle
+\frac1{36}\sum_{a\in\{x,y,z\}}
\bigl(
|eeaaaa\rangle+|aaeeaa\rangle+|aaaaee\rangle
\bigr).
\label{eq:projected-w}
\end{equation}\\

\emph{Final computation}. 
Let us begin with $|v_{W_f}\rangle$.
Since the $e$ sites do not contribute to the Casimir, we focus on the
four active sites and the ket
\begin{equation}
|t_0\rangle=|xxxx\rangle+|yyyy\rangle+|zzzz\rangle.
\end{equation}
On these sites, $C_-^{(4)}=8\mathbbm{1}+2\sum_{i<j}K_{ij}$.
The first term gives $8|t_0\rangle$. By the pair rule
\eqref{eq:pair-rule}, each pair term acting on $|aaaa\rangle$
replaces the two selected letters by either of the other two letters,
with coefficient $-2$ for each replacement. For example,
$2K_{34}|xxxx\rangle=-2(|xxyy\rangle+|xxzz\rangle)$.
Summing over the six choices of the pair therefore generates all
arrangements containing two letters of each of two distinct types.
This leads us to define
\begin{equation}
\begin{aligned}
|t_1\rangle
=\sum_{(a,b)\in\{(x,y),(x,z),(y,z)\}}
\bigl(|aabb\rangle+|abab\rangle+|abba\rangle
     +|baab\rangle+|baba\rangle+|bbaa\rangle\bigr).
\end{aligned}
\end{equation}

Each ket in $|t_1\rangle$ is generated twice when the pair terms act
on $|t_0\rangle$. For example, $|xxyy\rangle$ receives one contribution
from $|xxxx\rangle$ and one from $|yyyy\rangle$, each with coefficient
$-2$. Its total coefficient is therefore $-4$. Applying the same
pair rule to $|t_1\rangle$ gives
\begin{equation}
\begin{aligned}
C_-^{(4)}|t_0\rangle&=8|t_0\rangle-4|t_1\rangle,\\
C_-^{(4)}|t_1\rangle&=-24|t_0\rangle+12|t_1\rangle.
\end{aligned}
\label{eq:w-action}
\end{equation}
To verify the second relation, notice that $|xxxx\rangle$ receives
contributions from the six arrangements containing two $x$'s and
two $y$'s, and the six containing two $x$'s and two $z$'s.
Each contributes $-2$, giving $-24$.
Instead, for a representative ket $|xxyy\rangle$ in $|t_1\rangle$, the
single-site term contributes $8$. The four unequal-letter exchanges
contribute $2$ each, while the incoming replacements from
$|zzyy\rangle$ and $|xxzz\rangle$ contribute $-2$ each.
Its net coefficient is therefore $8+8-4=12$.
By permutation symmetry, the same coefficients apply to all kets
within $|t_0\rangle$ and $|t_1\rangle$, respectively.

The previous result reduces our contribution to a $2\times 2$ problem. In fact, accounting for the three orthogonal $e$-sectors and the amplitude $1/36$ in each gives
\begin{equation}
\mu_q(W_f)=\langle v_{W_f}|C_-^q|v_{W_f}\rangle
=\frac3{36^2}\langle t_0|C_-^q|t_0\rangle
=\frac1{144}(R_4^q)_{11},\qquad q\ge1\,,
\label{eq:w-moments}
\end{equation}
where we have defined \begin{equation}
R_4=\begin{pmatrix}8&-24\\-4&12\end{pmatrix}\,,
\label{eq:r4}
\end{equation}
and used $\langle t_0|t_0\rangle=3$, $\langle t_0|t_1\rangle=0$. 
Thus standard matrix exponentiation gives the $W$ entries in Table \ref{smtable:weights}. The all-$e$ contribution is included separately for $q=0$.\\

Let us now consider $|v_{\mathrm{GHZ}_f}\rangle$.
Since $C_-$ annihilates $|eeeeee\rangle$, the starting point for
the nontrivial part of the calculation is
\begin{equation}
|u_0\rangle=|xxxxxx\rangle+|yyyyyy\rangle+|zzzzzz\rangle,
\end{equation}
so that
$|v_{\mathrm{GHZ}_f}\rangle=(|eeeeee\rangle-|u_0\rangle)/16$.
On the six active sites, we have
$C_-^{(6)}=12\mathbbm{1}+2\sum_{i<j}K_{ij}$.
As in the $W$ case, each pair term acting on an all-$a$ ket
replaces the two selected letters by either of the other letters,
with coefficient $-2$ for each replacement. We therefore introduce
\begin{equation}
|u_1\rangle=
\sum_{\substack{a,b\in\{x,y,z\}\\a\ne b}}
\sum_{\substack{I\subset\{1,\ldots,6\}\\|I|=2}}
|b_Ia_{I^c}\rangle.
\end{equation}
Here $|b_Ia_{I^c}\rangle$ denotes the six-site product ket with
$b$ at the two positions in $I$ and $a$ at all remaining positions.
For example, $a=x$, $b=y$, and $I=\{5,6\}$ give $|xxxxyy\rangle$.
Thus $|u_1\rangle$ contains all arrangements of four identical
letters and two identical letters of a different type, each once.
There are $3\cdot2\binom62=90$ such kets.

Each ket in $|u_1\rangle$ is generated from exactly one component
of $|u_0\rangle$: its four repeated letters identify the initial
all-equal ket, and its other two positions identify the pair
that was replaced. As a consequence,
\begin{equation}
C_-^{(6)}|u_0\rangle=12|u_0\rangle-2|u_1\rangle.
\end{equation}

Applying $C_-^{(6)}$ to $|u_1\rangle$ produces one additional type
of ket. For example, replacing two $x$'s in $|xxxxyy\rangle$
by two $z$'s gives a ket with two letters of each type.
We therefore define
\begin{equation}
|u_2\rangle=
\sum_{\substack{I\subset\{1,\ldots,6\}\\|I|=2}}
\sum_{\substack{J\subset I^c\\|J|=2}}
|x_Iy_Jz_{(I\cup J)^c}\rangle.
\end{equation}
The notation again specifies the occupied positions: the ket
has $x$ on $I$, $y$ on $J$, and $z$ on the remaining two sites.
Each arrangement appears once, giving
$\binom62\binom42=90$ kets.

The pair rule now yields
\begin{equation}
C_-^{(6)}|u_1\rangle
=-60|u_0\rangle+14|u_1\rangle-12|u_2\rangle.
\end{equation}
To verify these coefficients, consider one representative ket
in each sum. The ket $|xxxxxx\rangle$ receives contributions
from the $\binom62$ arrangements containing four $x$'s and two
$y$'s, and the $\binom62$ containing four $x$'s and two $z$'s.
Each contributes $-2$, giving $-60$.
For $|xxxxyy\rangle$, the single-site term contributes $12$,
and the $4\cdot2=8$ unequal-letter exchanges contribute $16$.
There are also seven incoming pair replacements from kets
in $|u_1\rangle$: six obtained by replacing two of its four
$x$'s by $y$'s, and one obtained by replacing its two $y$'s
by $z$'s. Replacing these pairs back contributes $-14$,
leaving $12+16-14=14$.
Finally, $|xxyyzz\rangle$ receives six contributions from
$|u_1\rangle$. The incoming kets are obtained by replacing
one of its three equal-letter pairs by either of the other
two letters. Each contributes $-2$, giving $-12$.

Applying the Casimir once more gives
\begin{equation}
C_-^{(6)}|u_2\rangle=-12|u_1\rangle+36|u_2\rangle.
\end{equation}
Indeed, a representative $|xxxxyy\rangle$ receives contributions
from the six kets obtained by replacing two of its four $x$'s
by $z$'s. These belong to $|u_2\rangle$ and each contributes
$-2$, giving $-12$. Within $|u_2\rangle$, a representative
$|xxyyzz\rangle$ receives the single-site contribution $12$
and twelve unequal-letter exchanges, giving
$12+2(4+4+4)=36$.

No further types of kets are generated. Pair exchanges preserve
the letter counts, while pair replacements change them by two.
Starting from $|u_0\rangle$, the only possible counts are
therefore permutations of $(6,0,0)$, $(4,2,0)$, and $(2,2,2)$.
Moreover, the pair rule is invariant under permutations of sites
and of the three letters, so the coefficients remain uniform
within each sum. Hence the span of
$|u_0\rangle,|u_1\rangle,|u_2\rangle$ is invariant.

The calculation thus reduces to the matrix
\begin{equation}
R_6=
\begin{pmatrix}
12 & -60 & 0\\
-2 & 14 & -12\\
0 & -12 & 36
\end{pmatrix},
\label{eq:ghz-matrix}
\end{equation}
where the columns give the images of the ordered basis
$(|u_0\rangle,|u_1\rangle,|u_2\rangle)$.
These vectors are mutually orthogonal but unnormalized,
with squared norms $3$, $90$, and $90$, respectively.
This explains why $R_6$ is not symmetric; Hermiticity instead
gives $G_6R_6=R_6^{\mathsf T}G_6$ for
$G_6=\operatorname{diag}(3,90,90)$.

For $q\ge1$, the all-$e$ component does not contribute, and
the moments follow directly:
\begin{equation}
\mu_q(\mathrm{GHZ}_f)
=\frac{1}{256}\langle u_0|(C_-^{(6)})^q|u_0\rangle
=\frac{3}{256}(R_6^q)_{11}.
\label{eq:ghz-moments}
\end{equation}
Here $(R_6^q)_{11}$ is the first diagonal entry.
For $q=0$, the separate all-$e$ contribution must also be
included, giving $\mu_0=(1+3)/256=1/64$.\\

Using the previous results we can summarize the seven moments generated by the two  matrices as follows. 
\begin{table}[htbp]
\centering
\renewcommand{\arraystretch}{1.28}
\begin{tabular}{ccc}
\toprule
$q$ & $\mu_q(W_f)$ & $\mu_q(\mathrm{GHZ}_f)$\\
\midrule
$0$ & $5/576$ & $1/64$\\
$1$ & $1/18$ & $9/64$\\
$2$ & $10/9$ & $99/32$\\
$3$ & $200/9$ & $1179/16$\\
$4$ & $4000/9$ & $15759/8$\\
$5$ & $80000/9$ & $240939/4$\\
$6$ & $1600000/9$ & $4159719/2$\\
\bottomrule
\end{tabular}
\caption{Exact Casimir moments $\mu_q$ for the fermionic
$W$ and GHZ states.}
\label{smtable:weights}
\end{table}
Inserting these numbers in Eq.\ \eqref{eq:s24} we obtain the desired result.

\newpage

\section{Magic (Clifford group)}

Here we describe the application of our framework to the theory of Clifford stabilizerness or magic. 
In the QRT of magic the free unitaries form the Clifford group $G=\mathrm{Cl}_n$ (the normalizer of the $n$-qubit Pauli group) and the free states are stabilizer states \cite{gottesman1998heisenbergrepresentation}. Pure states outside the Clifford orbit of $|0\rangle^{\otimes n}$
are said to contain magic, a quantity that can be characterized
e.g. via the stabilizer R\'enyi entropies associated with the
stabilizer $k$-purities
$\zeta_k=d^{-1}\sum_{P\in\mathbb P_n}
\langle\psi|P|\psi\rangle^{2k}$.

The Clifford commutant has been recently fully characterized \cite{gross2021schur, bittel2026complete}, allowing us to directly find the weights, without the need for a full irrep characterization. In particular, we are gonna follow \cite{bittel2026complete}, which provides a natural basis of Pauli monomials. 
We also focus on pure states, thus allowing us to further simplify the problem: 
since $|\psi\rangle^{\otimes t}$ is invariant under any permutation, the space we actually care about is $\mathcal{C}_t^{\mathrm{sym}}=\Pi_{\mathrm{sym}}\mathcal{C}_t\Pi_{\mathrm{sym}}$ for $\Pi_{\mathrm{sym}}$ the projector onto states in $\mathcal{H}^{\otimes t}$ that are symmetric under all permutations. In fact, the weights of pure states are unaffected by $\Pi_{\mathrm{sym}}$ since 
\begin{equation}
    \Pi_{\mathrm{sym}}|\psi\rangle^{\otimes t}=|\psi\rangle^{\otimes t}\,.
\end{equation}

Let us now recall how to characterize the commutant. We first recall that 
 at $t\le3$ copies the commutant is spanned by permutations, thus being equal to the commutant of the unitary group (the Clifford group is a unitary 3-design~\cite{zhu2017multiqubit,webb2016clifford,kueng2015qubit,zhu2016clifford}). To describe higher $t$, one introduces the operators \begin{equation}\label{eq:magic_monomial}
  \Omega_{2m}=\frac{1}{d}\sum_{P\in\mathbb{P}_n}P^{\otimes2m},\qquad
  \mathbb{P}_n=\{\mathbbm{1},X,Y,Z\}^{\otimes n}\,,
\end{equation}
where the Pauli string are padded with identities on the $t-2m$ unused copies.  At $t=4$ the commutant is generated as an algebra, meaning closed under all linear combinations and products, by all permutations and a new Pauli monomial $\Omega_4$. At $t=6$, it is generated by permutations, $\Omega_4$ and $\Omega_6$.  In general, the generators for the $t$-copy Clifford commutant are permutations, plus $\Omega_4$ when $t\ge4$, $\Omega_6$ when $t\ge6$, and $\Omega_t$ when $t\equiv0\pmod 4$.
This is all the information we need about the commutant to find the weights. In combination with the projection onto the symmetric sector, which simplifies the role of the permutation, a direct approach follows.

\subsection{Four copies}
At four copies we have to consider both permutations and $\Omega_4$. However, a remarkable simplification follows: $\Omega_4$ commutes with all permutations.  Using this fact and the projector $\Pi_{\mathrm{sym}}$ one can remove the permutations altogether. In particular, one finds that

\begin{equation}\label{eq:t4}
\mathcal{C}_4^{\mathrm{sym}}=\Span\{\Pi_{\mathrm{sym}},\Omega_4\}\,.
\end{equation}
On the other hand, 
\begin{equation}\label{eq:magic_Omega4sq}
  \Omega_4^2=\frac1{d^2}\sum_{P,Q\in\mathbb{P}_n}(PQ)^{\otimes4}
  =\frac1{d^2}\sum_{P,Q\in\mathbb{P}_n}\omega(P,Q)^4R_{PQ}^{\otimes4}
  =\sum_{R\in\mathbb{P}_n}R^{\otimes 4}
  =d\,\Omega_4 ,
\end{equation}
where $PQ=\omega(P,Q)R_{PQ}$ with $\omega(P,Q)\in\{\pm1,\pm i\}$, so that $\omega^4=1$, and each $R$ arises from $d^2$ pairs $(P,Q)$. 
From this simple algebraic property we can infer that both 
\begin{equation}\label{eq:t4-projectors}
 \Pi_{[4]^+}=\Pi_{\mathrm{sym}}\,\frac{\Omega_4 }{d}\,\Pi_{\mathrm{sym}}\,\qquad \Pi_{[4]^-}=\Pi_{\mathrm{sym}}-\Pi_{[4]^+}\,,
\end{equation}
are projectors (with $\Pi_{\mathrm{sym}}$ acting as the identity on pure states). The corresponding weights are $\mathcal{W}_{[4]^\pm}^{(4)}=\langle \psi|^{\otimes4}\Pi_{[4]^\pm}|\psi\rangle^{\otimes4}$ with 
\begin{equation}\label{eq:W4magic}
    \mathcal{W}_{[4]^+}^{(4)}=\frac{1}{d^2}\sum_{P\in\mathbb P_n}\langle\psi|P|\psi\rangle^4=\frac{\zeta_2}{d}\,.
\end{equation}
 Notice that
a stabilizer state has $\zeta_2=1$ and populates the sectors with weights
$1/d$ and $1-1/d$. 
This illustrates that the single-sector property of free states, established for highest-weight orbits, does not extend to arbitrary finite-group resource theories.

We also remark that the $\Pi_{[4]^\pm}$ are necessarily the central projectors. In fact, any element on $ \mathcal{C}_4^{\mathrm{sym}}$ is of the form $\alpha \Pi_{[4]^+} +\beta \Pi_{[4]^-}$ (since $\Pi_{[4]^+}\Pi_{[4]^-}=0$), meaning that these projectors commute with all elements in the commutant. Moreover, if we assume $Q=\alpha \Pi_{[4]^+} +\beta \Pi_{[4]^-}$ is a projector, i.e. $Q^2=Q$ we end up with the conditions $\alpha^2=\alpha$ and $\beta^2=\beta$ leading to either $\Pi_{[4]^\pm}$ or $\Pi_{\mathrm{sym}}$. This shows that $\Pi_{[4]^\pm}$ are primitive. This also implies that these sectors are irreducible: 
suppose that one of them contains
a smaller nontrivial invariant subspace.
The orthogonal projector onto this subspace
must commute with all Clifford unitaries,
and hence belong to $\mathcal{C}_4^{\mathrm{sym}}$.
This contradicts the fact that $\Pi_{[4]^\pm}$
admit no nontrivial subprojectors in the
commutant.
We see that the previous analysis fully characterize the theory of magic for invariants of order $4$. The only nontrivial reasource quantifier is thus given by Eq.\ \eqref{eq:W4magic}.

\subsection{Six copies}\label{app:magic_t6}

Considering that no other invariant besides the $2$-stabilizer-Renyi entropy is found at four copies, we now analyze the theory of six-order invariants. The commutant
$\mathcal{C}_6(\mathrm{Cl}_n)$ is generated by permutations, $\Omega_4$ and $\Omega_6$. The elements of $\Omega_6$ act on all six copies, so it commutes with every permutation and belongs to $\mathcal{C}_6^{\mathrm{sym}}$. 
However, the elements of $\Omega_4$ act on four of the six copies, thus allowing for nontrivial products which are 
still meaningful under the final symmetrization. For this reason, for $t\geq 6$ we get a much richer structure than the one we found at four copies.

To specify which four copies $\Omega_4$ acts upon, we consider the 15 subsets $S\in \binom{[6]}{4}$ and we write $\Omega_4^{(S)}$. Permutations exchange them as $P_\pi\Omega_4^{(S)}P_\pi^\dagger=\Omega_4^{(\pi(S))}$ so, unlike $\Omega_6$, they do not commute with permutations and must be symmetrized. We will first compute the products arising from $\Omega_6$ and $\Omega_4^{(S)}$, and the ensuing operators. The computations are cumbersome but they reveal a very simple picture, suitable for the symmetrized commutant: the products of these operators can only produce the same operators, and a new type of operator. While this new operator often appears multiplied by a SWAP operator and a scalar factor, these elements are irrelevant for the symmetric commutant. In the next subsection we explicitly compute all the products. The reader interested in the final picture can instead read directly from Subsection \ref{sec:symcommcliff}.

\subsubsection{Multiplication rules of the original generators}

The simplest product we can consider is just squaring $\Omega_6$. Doing so, we obtain
\begin{equation}
    \Omega_6^2
=
\frac{1}{d^2}\sum_{P,Q}(PQ)^{\otimes 6}
=
\frac{1}{d^2}\sum_{P,Q}\omega(P,Q)^6
R_{PQ}^{\otimes 6}
=
 \frac{1}{d^2}\sum_{R,P}(-1)^{[P,R]}
R^{\otimes 6}=\mathbbm{1}\,,
\label{eq:omega6_squared}
\end{equation}
where we used that $\omega(P,Q)^6=\omega(P,Q)^2$ is 1 when $P,Q$ commute ($w(P,Q)=\pm 1$), and $-1$ when they anticommute ($w(P,Q)=\pm i$). For a fixed $R$, one gets $\sum_P(-1)^{[P,R]}=d^2\delta_{R,\mathbbm{1}}$ because every $R\neq \mathbbm{1}$ anticommutes with half of the strings.\\

Next, we consider the products between $\Omega_4^{(S)}$ and $\Omega_6$. Using $\mathrm{SWAP}=\frac1d\sum_PP\otimes P$ we obtain
\begin{equation}
\Omega_6\,\Omega_4^{(S)}=\frac{1}{d^2}\sum_{P,Q}(PQ)^{\otimes4}\otimes P\otimes P
=\Big(\frac1d\sum_R R^{\otimes4}\Big)\otimes\Big(\frac1d\sum_P P\otimes P\Big)
=\Omega_4^{(S)}\mathrm{SWAP}^{(S^c)}\,,
\label{eq:omega6omega4}
\end{equation}
where $S^c$ is the complement of $S$ and indicates two copies among which the SWAP operator acts. \\

We now focus on the products between $\Omega_4^{(S)}$ and $\Omega_4^{(S')}$. Because both operators act on $4$ out of the $6$ available copies, the size of their overlap must be $|S\cap S'|\in \{2,3,4\}$. We examine the three cases separately.

\emph{Case $|S\cap S'|=4$}. The subsets are identical $S=S'$. As shown in Eq.~\eqref{eq:magic_Omega4sq}, $(\Omega_4^{(S)})^2=d\,\Omega_4^{(S)}$.

   \emph{Case $|S\cap S'|=3$}. The subsets share three copies. Considering, for example, $\Omega_{4}^{(1234)}$ and $\Omega_{4}^{(2345)}$ we obtain
   \small
\begin{equation}\label{eq:1overlap}
  \Omega_4^{(1234)}\,\Omega_4^{(2345)}
  =\frac{1}{d^2}\sum_{P,Q}P\otimes(PQ)^{\otimes3}\otimes Q
  =\frac{1}{d^2}\sum_{P,R}P\otimes R^{\otimes3}\otimes (PR)
  =\frac{1}{d}\sum_{R}\mathrm{SWAP}^{(15)}\,\bigl(\mathbbm{1}_1\otimes R^{\otimes4}\bigr)
  =\mathrm{SWAP}^{(15)}\,\Omega_4^{(2345)}
\end{equation}
\normalsize
where in the second equality we used that $Q=w(P,Q)PR$ and $w^4(P,Q)=1$. 
The general case follows analogously. For any two subsets $S_1,S_2$ sharing three copies, let $a$ and $b$ denote their respective nonshared elements, i.e., $a\in S_1- S_2$ and $b\in S_2- S_1$. Then, we obtain
\begin{equation}
\Omega_4^{S_1}\,\Omega_4^{S_2}=\operatorname{SWAP}^{(a,b)}\Omega_4^{S_2}\,.
\end{equation}

\emph{Case $|S\cap S'|=2$.}
The two subsets now share only two copies. This case requires some special care and a few new definitions. Notice first that since both sets contain four elements, we can divide the six copies into three disjoint pairs,
\[
A=S-S',\qquad B=S\cap S',\qquad C=S'-S.
\]
For example, taking $S=\{1,2,3,4\}$ and $S'=\{3,4,5,6\}$ gives the pairs $A=12$, $B=34$ and $C=56$. These define a perfect matching $m=12|34|56$ of the six copies. We will show that the product of the two $\Omega_4$ operators depends only on this matching.

To evaluate the product, it is convenient to first express $\Omega_4$ in the Bell basis. Recall that for two copies of a $d$-dimensional Hilbert space we can define the $d^2$ orthonormal Bell states
$
|\Phi_R\rangle=(R\otimes\mathbbm{1})|\Phi\rangle$, for $
|\Phi\rangle=\frac1{\sqrt d}\sum_{i=1}^d|ii\rangle$, 
where $R\in\mathbb P_n$ is a Pauli string. We denote the corresponding rank-one projectors by $\Phi_R=|\Phi_R\rangle\langle\Phi_R|$.
The useful property of this basis is that every operator $P\otimes P$ is diagonal in it. Indeed, using $(\mathbbm{1}\otimes P)|\Phi\rangle=(P^T\otimes\mathbbm{1})|\Phi\rangle$, we obtain
\[
(P\otimes P)|\Phi_R\rangle
=\lambda_R(P)|\Phi_R\rangle,
\qquad
\lambda_R(P)=\operatorname{sign}(P^T)(-1)^{[P,R]}\,,
\]
where $P^T=\operatorname{sign}(P^T)P$ and $(-1)^{[P,R]}$ is the commutation sign between $P$ and $R$.
Moreover, these eigenvalues satisfy the orthogonality relation
\begin{equation}
\sum_{P\in\mathbb P_n}\lambda_R(P)\lambda_{R'}(P)
=\sum_P(-1)^{[P,R]+[P,R']}
=d^2\delta_{RR'}.
\label{eq:bell_sign_orthogonality}
\end{equation}
This follows from the same Pauli commutation argument used in Eq.~\eqref{eq:omega6_squared}.
We can now use this identity to rewrite $\Omega_4$ acting on two pairs of copies. In particular,
\begin{equation}
\begin{aligned}
\Omega_4^{(A\cup B)}
&=\frac1d\sum_P(P\otimes P)_A\otimes(P\otimes P)_B
=\frac1d\sum_{P,R,R'}
\lambda_R(P)\lambda_{R'}(P)
\,\Phi_R^{(A)}\otimes\Phi_{R'}^{(B)}\\
&=d\sum_R\Phi_R^{(A)}\otimes\Phi_R^{(B)}.
\end{aligned}
\label{eq:omega4_bell}
\end{equation}
Here $\Phi_R^{(A)}$ denotes the Bell projector acting on the two copies belonging to pair $A$, and similarly for $B$.
Notice that one can write as well an expression in terms of different pairs within $S$. Nonetheless, it is natural to exploit this split for the product below. In fact, multiplying the two operators written in this form is now immediate. Since the Bell projectors are orthogonal, $\Phi_R\Phi_{R'}=\delta_{RR'}\Phi_R$, we obtain
\begin{equation}
\begin{aligned}
\Omega_4^{(S)}\Omega_4^{(S')}
&=\Omega_4^{(A\cup B)}\Omega_4^{(B\cup C)}
=d^2\sum_{R,R'}
\Phi_R^{(A)}\otimes
\bigl(\Phi_R\Phi_{R'}\bigr)^{(B)}
\otimes\Phi_{R'}^{(C)}=d^2\sum_{R\in\mathbb P_n}
\Phi_R^{(A)}\otimes\Phi_R^{(B)}
\otimes\Phi_R^{(C)}
\equiv\Omega_{4,4}^{(m)}.
\end{aligned}
\label{eq:magic_Omega44}
\end{equation}
Thus the product gives a new operator $\Omega_{4,4}^{(m)}$, depending only on the matching $m=A|B|C$. It is proportional to the projector onto the subspace in which all three pairs carry the same Bell state. In particular, $\Omega_{4,4}^{(m)}/d^2$ is an orthogonal projector of rank $d^2$.
There are $(6-1)!!=15$ possible perfect matchings of six copies, giving fifteen operators $\Omega_{4,4}^{(m)}$. These are new elements generated by products of two $\Omega_4$ operators with overlap two.\\

To complete the characterization of the algebra, we must now consider products involving the new matching operators $\Omega_{4,4}^{(m)}$.
First, recall that a matching $m=A|B|C$ defines three pairs of copies. From Eq.~\eqref{eq:magic_Omega44}, we can write the same matching operator as
\begin{equation}
\begin{aligned}
\Omega_{4,4}^{(m)}
=\Omega_4^{(A\cup B)}\Omega_4^{(B\cup C)}=\Omega_4^{(A\cup B)}\Omega_4^{(A\cup C)}=\Omega_4^{(A\cup C)}\Omega_4^{(B\cup C)}\,.
\end{aligned}
\end{equation}
All these factors commute, since their subsets overlap in exactly two copies. We can therefore choose the most convenient expression when needed.
Let us first multiply by $\Omega_6$. Taking the first expression and using Eq.~\eqref{eq:omega6omega4}, we obtain
\begin{equation}
\Omega_6\Omega_{4,4}^{(m)}
=\mathrm{SWAP}^{(C)}\Omega_{4,4}^{(m)},
\end{equation}
where $\mathrm{SWAP}^{(C)}$ exchanges the two copies belonging to pair $C$.

Next, consider $\Omega_4^{(T)}\Omega_{4,4}^{(m)}$. There are only two possibilities, depending on how the four copies in $T$ are distributed among the three pairs of $m$.
If $T$ is the union of two complete pairs, we can choose a factorization containing $\Omega_4^{(T)}$. Using $(\Omega_4^{(T)})^2=d\Omega_4^{(T)}$, we immediately obtain
\begin{equation}
\Omega_4^{(T)}\Omega_{4,4}^{(m)}
=d\,\Omega_{4,4}^{(m)}.
\end{equation}
Otherwise, $T$ contains one complete pair and one copy from each of the other two pairs. We can then choose a factorization $\Omega_{4,4}^{(m)}=\Omega_4^{(S)}\Omega_4^{(S')}$ such that $|T\cap S|=3$. Applying Eq.~\eqref{eq:1overlap}, we find
\begin{equation}
\Omega_4^{(T)}\Omega_{4,4}^{(m)}
=\mathrm{SWAP}^{(ij)}\Omega_{4,4}^{(m)},
\end{equation}
where $i\in T-S$ and $j\in S-T$ are the two nonshared copies. For example, with $m=12|34|56$ and $T=\{1,2,3,5\}$, we can take $S=\{1,2,3,4\}$ and obtain $\mathrm{SWAP}^{(45)}\Omega_{4,4}^{(m)}$.

Thus, multiplying the matching operators by the original generators produces only the same operators, possibly multiplied by a SWAP and a scalar factor. No additional types of operators are required.\\

\subsubsection{Generators of the symmetric commutant and new multiplication rules}\label{sec:symcommcliff}

The previous results show that multiplying the generators produces no additional types of operators. In fact, every element of the six-copy commutant can be expressed as a linear combination of the identity, $\Omega_6$, $\Omega_4^{(S)}$ and $\Omega_{4,4}^{(m)}$, possibly multiplied by copy permutations and numerical factors, as derived in the previous subsection.

Since we only care about the symmetrized commutant and since all placements of \(\Omega_4^{(S)}\) and \(\Omega_{4,4}^{(m)}\) are related by copy permutations,  we can introduce 
\begin{equation}\label{eq:magic_Omega4sym}
\Omega_4^{\mathrm{sym}}=\frac{1}{15}\sum_{S'}\Omega_4^{(S')},\qquad
\Omega_{4,4}^{\mathrm{sym}}=\frac{1}{15}\sum_{m'}\Omega_{4,4}^{(m')}\,,
\end{equation}
with $\Pi_{\mathrm{sym}}\Omega_4^{(S)}\Pi_{\mathrm{sym}}
=\Pi_{\mathrm{sym}}\Omega_4^{\mathrm{sym}}\Pi_{\mathrm{sym}}$ and $\Pi_{\mathrm{sym}}\Omega_{4,4}^{(m)}\Pi_{\mathrm{sym}}
=\Pi_{\mathrm{sym}}\Omega_{4,4}^{\mathrm{sym}}\Pi_{\mathrm{sym}}$. 
Instead, as we anticipated before, $\Omega_6$ is already invariant. 
We therefore conclude that the commutant restricted to the symmetric subspace is spanned by only four operators:
\begin{equation}\label{eq:magic_Csym6}
\mathcal C_6^{\mathrm{sym}}
=\mathrm{span}\bigl\{
\mathbbm{1},\,
\Omega_6,\,
\Omega_4^{\mathrm{sym}},\,
\Omega_{4,4}^{\mathrm{sym}}
\bigr\}\,,
\end{equation}
where the identity and $\Omega_6$ are also understood as restricted to the symmetric subspace. Thus, the different placements and permutations that were necessary in the full commutant collapse into just four generators.\\

Having identified the operators spanning the symmetric commutant,
we now want to construct its primitive central projectors.
To simplify the notation, let us write
\begin{equation}
    R=\Omega_6,\qquad
    A=\Omega_4^{\mathrm{sym}},\qquad
    B=\Omega_{4,4}^{\mathrm{sym}},
    \label{eq:magic6_short_notation}
\end{equation}
so that
$\mathcal C_6^{\mathrm{sym}}
=\operatorname{span}\{\mathbbm{1},R,A,B\}$.
Throughout this subsection, all operators are understood as
restricted to $\operatorname{Sym}^6\mathcal H$, and
$\mathbbm{1}$ denotes the identity on this subspace.
We consider $n\geq2$, for which these four operators are
linearly independent. The single-qubit exception is noted below.

Let us first explain the strategy. We must establish that
$R,A,B$ commute. Since they are Hermitian, this will allow us
to resolve the symmetric subspace into their common eigenspaces.
The corresponding projectors $\Pi_\mu$ then provide a basis
of the commutant in which every element takes the form
\begin{equation}
    K=\sum_\mu k_\mu\Pi_\mu,\qquad
    \Pi_\mu\Pi_\nu=\delta_{\mu\nu}\Pi_\mu,\qquad
    \sum_\mu\Pi_\mu=\mathbbm{1}.
    \label{eq:magic6_spectral_strategy}
\end{equation}
Our task is therefore to find these projectors and the
coefficients $k_\mu$ for each of the operators $R,A,B$.
The useful observation is that their multiplication rules
already contain the required spectral information:
on a common eigenspace, an operator identity becomes an
ordinary algebraic equation for the eigenvalues.
This is analogous to constructing projectors from the
Casimir spectra in the previous sections, except that
here we reconstruct the spectra from the products themselves.
We will first derive enough relations to prove commutativity,
then complete the multiplication table, and finally use it
to construct the PVM.

\medskip
\noindent\emph{Commutativity.}
The operators $R$ and $A$ are Hermitian because they are
sums of Hermitian Pauli monomials. The same holds for $B$,
as follows from its Bell-projector representation in
Eq.~\eqref{eq:magic_Omega44}.
Moreover, Eq.~\eqref{eq:omega6omega4} gives
$\Omega_6\Omega_4^{(S)}
=\Omega_4^{(S)}\operatorname{SWAP}^{(S^c)}$.
Since the SWAP acts as the identity on the symmetric subspace,
we obtain
\begin{equation}
    RA=A.
    \label{eq:magic6_RA}
\end{equation}
Taking the adjoint gives $AR=A$, and hence $[R,A]=0$.

To establish the remaining commutation relations, we will
show that $B$ is a polynomial in $A$.
For this purpose, consider $A^2$.
We can write the first factor as a permutation average
and the second as any fixed representative compressed
to the symmetric subspace.
Because the average commutes with $\Pi_{\mathrm{sym}}$,
the intermediate projector can be moved to the left:
\begin{equation}
\begin{aligned}
    A^2
    =
\left(\frac1{15}\sum_{S'}\Omega_4^{(S')}\right)
    \Pi_{\mathrm{sym}}\Omega_4^{(S)}\Pi_{\mathrm{sym}}
    =
    \frac1{15}\sum_{S'}
    \Pi_{\mathrm{sym}}
    \Omega_4^{(S')}\Omega_4^{(S)}
    \Pi_{\mathrm{sym}}\,.
\end{aligned}
\label{eq:magic_avg}
\end{equation}
Thus only one support needs to be averaged; the other
may be kept fixed.

The products inside this sum were obtained in the previous
subsection. Their contributions depend only on the number
of shared copies. Of the fifteen subsets $S'$, one equals
$S$, eight share three copies with it, and six share two.
After compression, these three cases give $dA$, $A$, and
$B$, respectively. In the second case the extra SWAP
disappears, while in the third all matching operators
have the same compression. As a consequence,
\begin{equation}
    A^2=\frac{d+8}{15}A+\frac25 B.
    \label{eq:magic6_A_squared}
\end{equation}
Solving for $B$ gives
\begin{equation}
    B=\frac{15A^2-(d+8)A}{6}.
    \label{eq:magic6_B_polynomial}
\end{equation}
It follows immediately that $[A,B]=0$.
Since $R$ commutes with $A$, it also commutes with every
polynomial in $A$, and hence $[R,B]=0$.
We have therefore proved that
$\mathcal C_6^{\mathrm{sym}}$ is commutative.

Notice that Eq.~\eqref{eq:magic6_B_polynomial} does not
contradict the linear independence of the four basis
operators: $A^2$ does not need to be a linear combination of
$\mathbbm{1},R,A$.
Rather, it shows that $R$ and $A$ suffice as
\emph{algebraic generators}, since products of $A$
also generate $B$.
The commutativity established here concerns the restricted
commutant, not the full six-copy commutant.

\medskip
\noindent\emph{Completing the multiplication table.}
Having established commutativity, we now determine the
remaining products. Only one additional counting argument
is required, namely the evaluation of $AB$.

As in Eq.~\eqref{eq:magic_avg}, we average the support of
$\Omega_4$ while keeping a fixed matching $m$ for the
second factor:
\begin{equation}
    AB=
    \frac1{15}\sum_S
    \Pi_{\mathrm{sym}}
    \Omega_4^{(S)}\Omega_{4,4}^{(m)}
    \Pi_{\mathrm{sym}}.
    \label{eq:magic6_AB_average}
\end{equation}
Write the matching as $m=p_1|p_2|p_3$, where each $p_j$
is a pair of copies.
There are three supports $S$ that consist of two complete
pairs. For each of them, the matching operator can be
factorized with $\Omega_4^{(S)}$ as one of its factors.
The identity $(\Omega_4^{(S)})^2=d\Omega_4^{(S)}$
then gives a contribution $dB$.
Each of the remaining twelve supports contains one
complete pair and one copy from each of the other two
pairs. There are $3\cdot2\cdot2=12$ such choices.
The three-copy-overlap rule of Eq.~\eqref{eq:1overlap}
reduces each product to a matching operator multiplied
by a SWAP. After compression, each term therefore contributes
$B$. We obtain
\begin{equation}
    AB=\frac{3d+12}{15}B=\frac{d+4}{5}B.
    \label{eq:magic6_AB}
\end{equation}

We do not need a separate calculation of $B^2$.
Indeed, multiplying Eq.~\eqref{eq:magic6_B_polynomial}
by $B$ and using Eq.~\eqref{eq:magic6_AB} gives
\begin{equation}
\begin{aligned}
    B^2
    =
    \frac16\left[15A^2B-(d+8)AB\right]
    =
    \frac16\left[
    15\left(\frac{d+4}{5}\right)^2
    -(d+8)\frac{d+4}{5}
    \right]B
    =
    \frac{(d+2)(d+4)}{15}B.
\end{aligned}
\label{eq:magic6_B_squared}
\end{equation}
Finally, $R^2=\mathbbm{1}$ follows from
Eq.~\eqref{eq:omega6_squared}, while $RB=B$ follows
from $RA=A$ and Eq.~\eqref{eq:magic6_B_polynomial}.

It is convenient to introduce the three numbers
\begin{equation}
    \alpha=\frac{d+8}{15},\qquad
    \beta=\frac{d+4}{5},\qquad
    \gamma=\frac{(d+2)(d+4)}{15}.
    \label{eq:magic6_spectral_constants}
\end{equation}
The complete multiplication table is then summarized by
\begin{equation}
\begin{gathered}
    R^2=\mathbbm{1},\qquad RA=A,\qquad RB=B,\\
    A^2=\alpha A+\frac25B,\qquad
    AB=\beta B,\qquad B^2=\gamma B.
\end{gathered}
\label{eq:magic_table6}
\end{equation}
Together with commutativity and multiplication by the
identity, these relations determine every product in
$\mathcal C_6^{\mathrm{sym}}$.

\medskip
\noindent\emph{Constructing the primitive projectors.}
We can now turn the operator relations into scalar
equations. On a common eigenspace, write
\begin{equation}
    R|v\rangle=r|v\rangle,\qquad
    A|v\rangle=a|v\rangle,\qquad
    B|v\rangle=b|v\rangle.
\end{equation}
Equation~\eqref{eq:magic_table6} implies
\begin{equation}
\begin{gathered}
    r^2=1,\qquad ra=a,\qquad rb=b,\\
    a^2=\alpha a+\frac25b,\qquad
    ab=\beta b,\qquad b^2=\gamma b.
\end{gathered}
\label{eq:magic6_eigenvalue_equations}
\end{equation}
This is the precise sense in which the multiplication
table determines the spectral information.

Let us solve these equations by first considering the
sign of $r$.
If $r=-1$, the relations $ra=a$ and $rb=b$ force
$a=b=0$. Thus the negative eigenspace of $R$ already
has a unique joint eigenvalue triple. We label this
sector $[6]^-$.

For $r=+1$, the last equation gives $b=0$ or $b=\gamma$.
When $b=\gamma$, the relation $ab=\beta b$ forces
$a=\beta$. We call this sector $B$.
When $b=0$, the equation for $a$ reduces to
$a^2=\alpha a$, so $a=\alpha$ or $a=0$.
These give the sectors $C$ and $[6]^+$, respectively.
The four possibilities are therefore
\begin{equation}
\begin{array}{c|ccc}
    \text{sector }\mu & r_\mu & a_\mu & b_\mu\\
    \hline
    B       & +1 & \beta  & \gamma\\
    C       & +1 & \alpha & 0\\
    {[6]^+} & +1 & 0      & 0\\
    {[6]^-} & -1 & 0      & 0
\end{array}
\label{eq:magic6_joint_spectrum}
\end{equation}
For $n\geq2$, all four triples occur: otherwise the
simultaneous spectral decomposition would express
the entire commutant in terms of at most three
projectors, contradicting its four-dimensionality.

Since the operators are commuting and Hermitian, the symmetric Hilbert space decomposes into their orthogonal common eigenspaces. Denoting by \(\Pi_\mu\) the projector onto the eigenspace characterized by the joint eigenvalues \((r_\mu,a_\mu,b_\mu)\), we necessarily have \(R=\sum_\mu r_\mu\Pi_\mu\), \(A=\sum_\mu a_\mu\Pi_\mu\), and \(B=\sum_\mu b_\mu\Pi_\mu\). The values obtained above therefore give the following spectral decompositions.
We have thus obtained the spectral decompositions
\begin{equation}
\begin{aligned}
    B&=\gamma\,\Pi_B,\\
    A&=\beta\Pi_B+\alpha\Pi_C,\\
    R&=\Pi_B+\Pi_C+\Pi_{[6]^+}-\Pi_{[6]^-},
\end{aligned}
\label{eq:magic_spectral6}
\end{equation}
together with
$\mathbbm{1}
=\Pi_B+\Pi_C+\Pi_{[6]^+}+\Pi_{[6]^-}$.
In particular, $B$ and $C$ distinguish two subspaces
within the positive eigenspace of $R$, whereas the
sign of $R$ distinguishes the remaining two sectors.

By inverting the previous relations we finally obtain
\begin{equation}
\begin{aligned}
    \Pi_B
    &=
    \frac{15}{(d+2)(d+4)}\,B,\\
    \Pi_C
    &=
    \frac{15}{d+8}\,A
    -\frac{45}{(d+2)(d+8)}\,B,\\
    \Pi_{[6]^-}
    &=
    \frac{\mathbbm{1}-R}{2},\\
    \Pi_{[6]^+}
    &=
    \frac{\mathbbm{1}+R}{2}
    -\frac{15}{d+8}\,A
    +\frac{30}{(d+4)(d+8)}\,B.
\end{aligned}
\label{eq:magic_proj6}
\end{equation}
By construction, each operator is one on its
corresponding joint eigenspace and zero on the others.
Thus
\begin{equation}
    \Pi_\mu^\dagger=\Pi_\mu,\qquad
    \Pi_\mu\Pi_\nu=\delta_{\mu\nu}\Pi_\mu,\qquad
    \sum_\mu\Pi_\mu=\mathbbm{1}.
\end{equation}
When regarded as operators on the full six-copy
Hilbert space, their sum is $\Pi_{\mathrm{sym}}$.

Let us finally verify that these projectors are
primitive, rather than sums of smaller central
projectors.
Equation~\eqref{eq:magic_spectral6} shows that they
span the entire restricted commutant.
Any projector $Q$ in this commutant must therefore
have the form
$Q=\sum_\mu q_\mu\Pi_\mu$.
Its idempotence implies
\begin{equation}
    0=Q^2-Q
    =\sum_\mu(q_\mu^2-q_\mu)\Pi_\mu,
\end{equation}
and hence $q_\mu\in\{0,1\}$.
Consequently, every projector in the commutant is
a sum of the $\Pi_\mu$, and none of them admits a
nontrivial further decomposition within the algebra.
Since the algebra is commutative, they are also central.

These projectors therefore identify four inequivalent
irreducible Clifford subspaces inside
$\operatorname{Sym}^6\mathcal H$.
Indeed, a smaller invariant subspace inside any one
of them would have an orthogonal projector belonging
to the same commutant, contradicting primitiveness.
For $n=1$, the four spanning operators are linearly
dependent and $\Pi_{[6]^+}=0$; the remaining three
projectors give the single-qubit PVM.

\subsubsection{Central weights and stabilizer invariants}
\label{app:magic_t6_weights}

Having constructed the PVM, we can now evaluate the
central weights and relate them to familiar magic
diagnostics. The main observation is that the operators
$R,A,B$ and the projectors $\Pi_\mu$ provide two bases
of the same commutant. Their expectation values therefore
contain the same information, but express it differently:
the first basis gives scalar invariants, while the second
gives probabilities of occupying the invariant subspaces.
The spectral decompositions obtained above provide the
explicit transformation between these descriptions.

Let $\rho=|\psi\rangle\langle\psi|$ be a pure state and,
for convenience, write expectation values as 
$\langle K\rangle_6=\mathrm{Tr}[K\rho^{\otimes6}]$.
Since $|\psi\rangle^{\otimes6}$ is invariant under
permutations, averaging the placements of an operator
does not change its expectation value. Then, the expectation values of 
$A$ and $B$ can be evaluated using any fixed
representative.
We obtain
\begin{equation}
\begin{aligned}
    \langle R\rangle_6
    &=
    \zeta_3
    =
    \frac1d\sum_{P\in\mathbb P_n}\langle P\rangle^6,
    \\
    \langle A\rangle_6
    &=
    \big\langle\Omega_4^{(1234)}\big\rangle_6
    =
    \zeta_2
    =
    \frac1d\sum_{P\in\mathbb P_n}\langle P\rangle^4,
    \\
    \langle B\rangle_6
    &=
    \big\langle\Omega_{4,4}^{(12|34|56)}\big\rangle_6
    =
    \nu.
\end{aligned}
\label{eq:magic_invariants6}
\end{equation}
Here $\zeta_2$ and $\zeta_3$ are the stabilizer
purities associated with the stabilizer R\'enyi
entropies~\cite{leone2022stabilizer},
\begin{equation}
    \zeta_2=2^{-M_2},\qquad
    \zeta_3=2^{-2M_3}.
\end{equation}
The additional invariant $\nu$ is associated with
the matching operator. Unlike $\zeta_2$ and $\zeta_3$,
it arises from the product of two overlapping
four-copy monomials rather than from a single Pauli
moment. It is an example of the generalized
stabilizer purities of Ref.~\cite{bittel2026complete}.

\medskip
\noindent\emph{From invariant expectations to sector weights.}
Let us write
\begin{equation}
    \mathcal W_\mu
    \equiv
    \mathcal W_\mu^{(6)}(|\psi\rangle)
    =
    \mathrm{Tr}[\Pi_\mu\rho^{\otimes6}]
    =
    \big\|\Pi_\mu|\psi\rangle^{\otimes6}\big\|^2.
\end{equation}
The spectral decompositions of
Eq.~\eqref{eq:magic_spectral6} tell us how each
invariant probes these populations. Taking their
expectation values gives
\begin{equation}
\begin{aligned}
    \nu
    &=
    \frac{(d+2)(d+4)}{15}\,\mathcal W_B,
    \\
    \zeta_2
    &=
    \frac{d+4}{5}\,\mathcal W_B
    +\frac{d+8}{15}\,\mathcal W_C,
    \\
    \zeta_3
    &=
    \mathcal W_B+\mathcal W_C
    +\mathcal W_{[6]^+}-\mathcal W_{[6]^-}
    =
    1-2\mathcal W_{[6]^-}.
\end{aligned}
\label{eq:magic_weights6}
\end{equation}
Thus $\nu$ is proportional to the population of a
single sector, while $\zeta_2$ combines the populations
of $B$ and $C$ with their respective eigenvalues of $A$.
Instead, $\zeta_3$ only distinguishes the positive and
negative eigenspaces of $R$: it does not resolve how
the weight within the positive eigenspace is distributed
among $B,C,[6]^+$.
Notice that it is the stabilizer purities, rather than
their logarithms $M_2$ and $M_3$, that enter these
linear relations.

Conversely, taking expectation values of the explicit
projectors in Eq.~\eqref{eq:magic_proj6} gives
\begin{equation}
\begin{aligned}
    \mathcal W_B
    &=
    \frac{15\,\nu}{(d+2)(d+4)},
    \\
    \mathcal W_C
    &=
    \frac{15}{d+8}
    \left(\zeta_2-\frac{3\nu}{d+2}\right),
    \\
    \mathcal W_{[6]^-}
    &=
    \frac{1-\zeta_3}{2},
    \\
    \mathcal W_{[6]^+}
    &=
    \frac{1+\zeta_3}{2}
    -\frac{15\,\zeta_2}{d+8}
    +\frac{30\,\nu}{(d+4)(d+8)}.
\end{aligned}
\label{eq:magic_inversion}
\end{equation}
These expressions fully determine the six-copy profile
from the three invariant expectations.

The advantage of the weights is not that
they contain more information than
$(\zeta_2,\zeta_3,\nu)$, but that they organize this
information as a probability distribution over
irreducible sectors.
In particular, the combinations appearing in
Eq.~\eqref{eq:magic_inversion} are not arbitrary
choices of invariants. Their coefficients are fixed
by the spectra of the commutant operators, and their
positivity follows from the corresponding projectors.
For example, $\mathcal W_C\geq0$ implies
$\zeta_2\geq3\nu/(d+2)$.

\medskip
\noindent\emph{The free-state profile.}
We next determine the distribution associated with
stabilizer states. Since all pure stabilizer states
belong to the Clifford orbit of $|0\rangle^{\otimes n}$,
and all three quantities are Clifford invariant,
it suffices to evaluate this reference state.
Its only nonzero Pauli expectations are those of the
$d$ strings containing only identities and $Z$ operators.
The defining sums then give
\begin{equation}
    \zeta_2=\zeta_3=\nu=1.
\end{equation}
Substituting into Eq.~\eqref{eq:magic_inversion}
yields the common free profile
\begin{equation}
\begin{aligned}
    \big(
    \mathcal W_B,\,
    \mathcal W_C,\,
    \mathcal W_{[6]^+},\,
    \mathcal W_{[6]^-}
    \big)_{\mathrm{stab}}
    =
    \left(
    \frac{15}{(d+2)(d+4)},\,
    \frac{15(d-1)}{(d+2)(d+8)},\,
    \frac{(d-1)(d-2)}{(d+4)(d+8)},\,
    0
    \right).
\end{aligned}
\label{eq:magic_stab6}
\end{equation}

Unlike the Lie-group examples discussed above,
free states do not concentrate all their weight
in a single sector. For $n\geq2$, they populate
$B,C,[6]^+$ with the fixed probabilities in
Eq.~\eqref{eq:magic_stab6}.
Occupying several sectors is not
by itself a signature of magic. However, the sector $[6]^-$ is
characterized by having zero population for every
pure stabilizer state and is thus a direct magic witness. In fact, $\mathcal{W}_{[6]^-}=(1-\zeta_3)/2$ is the rejection probability of the six-copy stabilizer test of Ref.~\cite{gross2021schur}.

\newpage
\section{General considerations on qudits}

\subsection{SLOCC invariants for qudits}
\label{sec:SM_qutrit_concurrence}

For a qutrit space $V\simeq\mathbb{C}^3$, Schur--Weyl duality decomposes
$V^{\otimes t}$ into sectors labeled by Young diagrams with at most
three rows. A sector is trivial under $SU(3)$ when its three row lengths
are equal. Hence there is no singlet at $t=2$, whereas at $t=3$ the
diagram $[1,1,1]$ gives the one-dimensional fully antisymmetric sector.

Its normalized vector is
\begin{equation}
    \ket{\epsilon_3}
    =
    \frac{1}{\sqrt{3!}}
    \sum_{i_1,i_2,i_3}
    \epsilon_{i_1i_2i_3}
    \ket{i_1i_2i_3},
\end{equation}
and satisfies
$A^{\otimes 3}\ket{\epsilon_3}=\det(A)\ket{\epsilon_3}$.
It is therefore invariant under $SL(3,\mathbb{C})$.

For two qutrits, the three-copy Hilbert space may be regrouped as
$V_A^{\otimes 3}\otimes V_B^{\otimes 3}$. The product of the two local
antisymmetric states is then a singlet of
$SL(3,\mathbb{C})_A\times SL(3,\mathbb{C})_B$, with projector
\begin{equation}
    \Pi_{S_3}
    =
    (|\epsilon_3\rangle
    \langle\epsilon_3|)^{\otimes 2}\,.
\end{equation}
For a pure state
$\ket{\psi}=\sum_{i,j}\Psi_{ij}\ket{i}_A\ket{j}_B$, contraction with
this singlet gives
\begin{equation}
    \bra{\epsilon_3}^{\otimes 2}\ket{\psi}^{\otimes 3}
    =
    \frac{1}{3!}
    \epsilon_{i_1i_2i_3}
    \epsilon_{j_1j_2j_3}
    \Psi_{i_1j_1}\Psi_{i_2j_2}\Psi_{i_3j_3}
    =
    \det\Psi.
\end{equation}
We thus obtain,
\begin{equation}
    \mathcal W_{S_3}^{(3)}(|\psi\rangle)
    =
    \Tr\!\left[
        (\ket{\psi}\!\bra{\psi})^{\otimes 3}\Pi_{S_3}
    \right]
    =
    |\det\Psi|^2.
\end{equation}
This quantity is invariant under
$\Psi\mapsto A\Psi B^T$ with
$A,B\in SL(3,\mathbb{C})$, and it is nonzero precisely for states of
full Schmidt rank. A normalized concurrence-like quantity may be chosen
as $C_3(\psi)=3|\det\Psi|^{2/3}$.

The construction also clarifies why the product of local epsilon tensors
defines a nonzero pure-state invariant only for an even number of
parties. Each epsilon tensor changes sign under an exchange of two
copies, while $\ket{\psi}^{\otimes d}$ is copy-symmetric. The total sign
is therefore $(-1)^n$ for $n$ parties, so the contraction vanishes
identically when $n$ is odd.

More generally, the first singlet of the fundamental representation of
$SU(d)$ appears at copy order $t=d$. Indeed, Schur-Weyl duality labels
the sectors of $(\mathbb{C}^{d})^{\otimes t}$ by Young diagrams
$\lambda=(\lambda_1,\ldots,\lambda_d)$, and the corresponding
$SU(d)$ representation is trivial precisely when all row lengths are
equal. Singlets therefore occur only when $t=kd$, in the rectangular
sector
\begin{equation}
    \lambda=(k^d)
    =
    (\underbrace{k,\ldots,k}_{d\ {\rm rows}}).
\end{equation}
For $k=1$, this is the one-column diagram $[1^d]$ and the singlet is the
fully antisymmetric Levi-Civita tensor. For $k>1$, the relevant diagram
has $d$ rows and $k$ columns: it is antisymmetric within each column but
is not fully antisymmetric over all $kd$ copies. In particular, no
singlet exists when $t$ is not divisible by $d$, while the higher
orders $t=2d,3d,\ldots$ generally contain singlet spaces with
nontrivial multiplicity.

\subsection{Singlet invariants for spin coherence}
\label{sec:SM_spin_coherence}

Consider a qudit of dimension $d=2j+1$ carrying the spin-$j$
irreducible representation of $SU(2)$. This defines a different QRT
from that associated with the fundamental representation of $SU(d)$,
even though the underlying Hilbert-space dimension is the same. The
free pure states are the spin-coherent states, namely the orbit of the
highest-weight state $\ket{j,j}$ under the spin-$j$ representation of
$SU(2)$.

At copy order $t$, standard angular-momentum addition gives a
decomposition of the form
\begin{equation}
    \mathcal{H}_j^{\otimes t}
    \simeq
    \bigoplus_J
    V_J\otimes\mathbb{C}^{m_J},
\end{equation}
where $V_J$ is the total-spin-$J$ irreducible representation. The physical singlet
sectors are precisely those with total spin $J=0$. Their projectors
therefore define invariants not only under $SU(2)$, but also under its
complexification, since every generator of the complexified algebra
annihilates a total-spin-zero state.

We now fully develop the case of a qutrit for two copies as an illustrative example. In
the standard basis
$\{\ket{1,1},\ket{1,0},\ket{1,-1}\}$, the addition of two spins gives
\begin{equation}
    V_1\otimes V_1
    =
    V_2\oplus V_1\oplus V_0.
\end{equation}
Thus, a unique singlet already appears at $t=2$. To construct it
directly, first impose zero total magnetic number. The most general
state satisfying $J_z^{\mathrm{tot}}\ket{\omega}=0$, with
$J_z^{\mathrm{tot}}=J_z\otimes I+I\otimes J_z$, is
\begin{equation}
    \ket{\omega}
    =
    \alpha\ket{1,1}\ket{1,-1}
    +
    \beta\ket{1,0}\ket{1,0}
    +
    \gamma\ket{1,-1}\ket{1,1}.
\end{equation}
A total-spin-zero state must also be annihilated by
$J_+^{\mathrm{tot}}=J_+\otimes I+I\otimes J_+$. Using
$J_+\ket{1,-1}=\sqrt{2}\ket{1,0}$ and
$J_+\ket{1,0}=\sqrt{2}\ket{1,1}$, the condition
$J_+^{\mathrm{tot}}\ket{\omega}=0$ gives
$\alpha+\beta=0$ and $\beta+\gamma=0$. Hence
$\alpha=\gamma=-\beta$, and normalization yields
\begin{equation}
    \ket{\omega_1}
    =
    \frac{1}{\sqrt{3}}
    \left(
        \ket{1,1}\ket{1,-1}
        -
        \ket{1,0}\ket{1,0}
        +
        \ket{1,-1}\ket{1,1}
    \right).
\end{equation}
One may verify that all three total-spin generators annihilate this
state, so that
$R(A)^{\otimes 2}\ket{\omega_1}=\ket{\omega_1}$ for the
spin-$1$ representation of every $A\in SL(2,\mathbb{C})$. In particular, 
    $\Pi_0
    =
    \ket{\omega_1}\!\bra{\omega_1}$
is a CFO-singlet projector.
For a general pure spin-$1$ state
\begin{equation}
    \ket{\psi}
    =
    a\ket{1,1}
    +
    b\ket{1,0}
    +
    c\ket{1,-1},
\end{equation}
its overlap with the two-copy singlet is
\begin{equation}
    \langle\omega_1|\psi\rangle^{\otimes 2}
    =
    \frac{2ac-b^2}{\sqrt{3}}\,.
\end{equation}
The corresponding singlet weight is therefore
\begin{equation}
    \mathcal W_0^{(2)}(|\psi\rangle)
    =
    \Tr\!\left[
        (\ket{\psi}\!\bra{\psi})^{\otimes 2}\Pi_0
    \right]
    =
    \frac{1}{3}\left|2ac-b^2\right|^2.
\end{equation}
This suggests the normalized concurrence-like quantity
\begin{equation}
    C_{\mathrm{spin}}(\psi)
    =
    \sqrt{3\mathcal W_0^{(2)}(|\psi\rangle)}
    =
    \left|2ac-b^2\right|.
\end{equation}

The invariant vanishes on every spin-coherent state. Indeed, using the
realization $V_1\simeq\operatorname{Sym}^2(\mathbb{C}^2)$, a coherent
state can be written as
$(\alpha\ket{\uparrow}+\beta\ket{\downarrow})^{\otimes 2}$, for which
$a=\alpha^2$, $b=\sqrt{2}\alpha\beta$, and $c=\beta^2$. It follows
immediately that $2ac-b^2=0$. Conversely, the condition
$2ac-b^2=0$ means that the associated binary quadratic has a repeated
root and is therefore the square of a linear form. Hence, for pure
spin-$1$ states,
\begin{equation}
    C_{\mathrm{spin}}(\psi)=0
    \quad\Longleftrightarrow\quad
    \ket{\psi}\ \text{is a spin coherent state}.
\end{equation}

It is also useful to note that the singlet $\ket{\omega_1}$ is symmetric
under exchange of the two copies. It can therefore have a nonzero
overlap with the repeated state $\ket{\psi}^{\otimes 2}$, which is
itself copy-symmetric. This contrasts with half-integer spin, for which
the two-copy singlet is antisymmetric and its overlap with any repeated
pure state vanishes.

\newpage

 \section{Central-weight width and $\mathfrak g$-purity}

Here we prove the relation between the width of the distribution $\mathcal{W}^{(2)}_\mu$ and the $\mathfrak{g}$-purity reported in the Appendix ``Relation with group Fourier decompositions''. Let us restate the relationship here:
\begin{equation}\label{supeq:width}
    W(\rho)=\sum_\mu d_\mu^2 \mathcal{W}_\mu^{(2)}(\rho)=1-\mathcal{P}_\mathfrak{g}(\rho)\,,
\end{equation}
for  \begin{equation}
    d_\mu^2=\frac{k_{2\Lambda}-k_\mu}{k_{2\Lambda}-2k_\Lambda}\,,
\end{equation}
 and where the $k_\mu$ are the eigenvalues of the quadratic Casimir in two copies $C^{(2)}=\sum_i (g_i \otimes \mathbbm{1}+\mathbbm{1}\otimes g_i)^2$. Here the generators \(\{g_i\}\) are chosen to form an orthonormal Hermitian basis of \(\mathfrak g\) with respect to an invariant inner product so that the Casimir takes this form.

\begin{proof}
We first notice that
\begin{equation}
    \mathcal{P}_{\mathfrak{g}}(\rho)=\frac{1}{\mathcal{N}}\sum_i {\rm tr}[\rho^{\otimes 2}g_i\otimes g_i]
\end{equation}
for $g_i\in \mathfrak{g}$ and $\mathcal{N}$ chosen so that $\mathcal{P}_{\mathfrak{g}}(\rho_{\text{free}})=1$ for free pure states. Consider now the quadratic Casimir.  We can write
\begin{equation}
    C^{(2)}=2 k_\Lambda \mathbbm{1}+2\sum_i g_i \otimes g_i 
\end{equation}
where $k_\Lambda$ is the value of the Casimir in single copies (notice that the Casimir value  does not distinguish states in $\mathcal{H}$, which is irreducible; the notation is useful below). 
This allows us to write
\begin{equation}
       \mathcal{P}_{\mathfrak{g}}(\rho)=\frac{1}{2\mathcal{N}}\left({\rm tr}[\rho^{\otimes 2}C^{(2)}]-2k_\Lambda\right)\,.
\end{equation}
Notice now that  this relation together with our main Theorem I implies $\mathcal{P}_\mathfrak{g}(\rho_{\text{free}})=(k_{2\Lambda}-2k_\Lambda)/2\mathcal{N}$ leading to
$
    \mathcal{N}=\frac{k_{2\Lambda}-2k_\Lambda}{2}$. 
On the other hand, we can write 
\begin{equation}
   C^{(2)}=\sum_\mu k_\mu \Pi_\mu\,,
\end{equation}
which holds since the Casimir acts as an identity within each irrep. We thus conclude that
\begin{equation}
    1-  \mathcal{P}_{\mathfrak{g}}(\rho)=\sum_\mu d_\mu^2{\rm tr}[\rho^{\otimes 2}\Pi_\mu]\,,
\end{equation}
where we used that the projectors span the identity and 
combined the different eigenvalues in the definition of $d_\mu^2$. Notice that $d_\mu^2\geq 0$, since $k_{2\Lambda}\geq k_\mu$. This follows from the fact that the quadratic Casimir eigenvalue is fixed by the highest weight labeling the irrep, and $2\Lambda$ is the maximal highest weight appearing in two copies. 
By reintroducing the definition of width and weights we thus obtain Eq.\ \eqref{supeq:width}.
\end{proof}

\begin{figure}[t!]
    \centering
    \includegraphics[width=\linewidth]{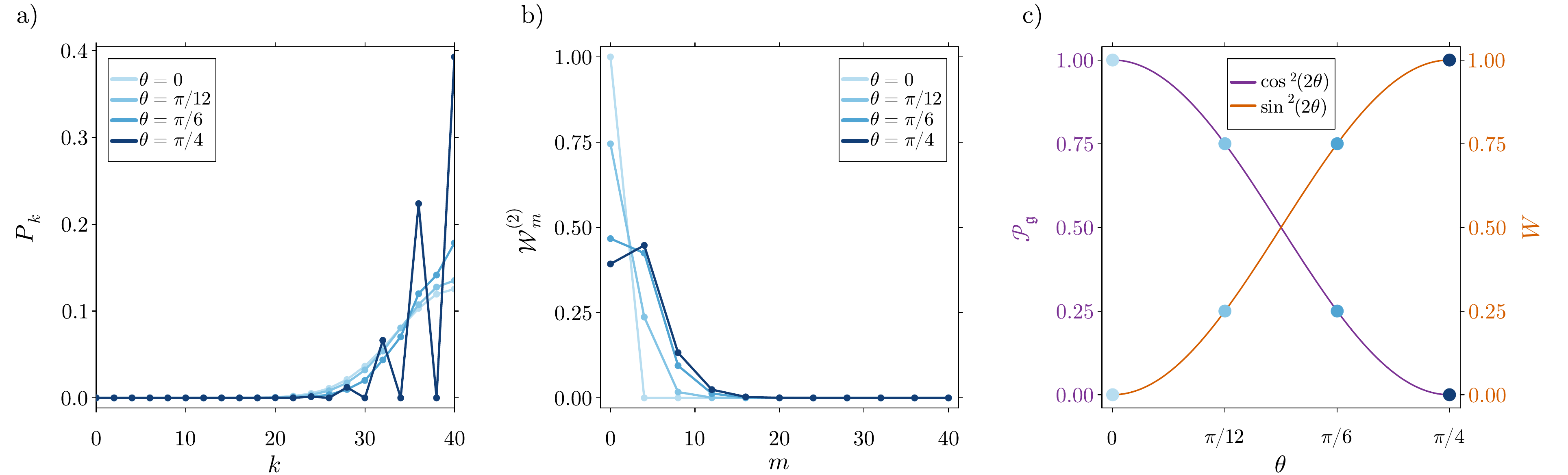}
    \caption{Purities \(\mathcal P_k\) (panel a), transformed two-copy
    weights \(\mathcal W_m^{(2)}\) (panel b) and Lie-algebra purity $\mathcal{P}_{\mathfrak{g}}$ and width $W$ (panel c) for the extent state defined in \eqref{eq:extent_state}.}
    \label{fig:extent_state_width}
\end{figure}

Let us illustrate the previous result with a concrete example. Consider the parameterized family of states
\begin{equation}\label{eq:extent_state}
|\psi_\theta\rangle=[\cos\theta\,|0000\rangle+\sin\theta\,|1111\rangle]^{\otimes n/4}\,,
\end{equation}
with $|\psi_0\rangle$ gaussian and $|\psi_{\theta/4}\rangle$ having maximal fermionic extent for this family (the extend is monotonic with $\theta\in [0,\pi/4]$) \cite{diaz2023showcasing}. At $\theta=\pi/4$ this state has been employed to prove classical hardness of matchgate sampling \cite{oszmaniec2022fermion}. 
The purity is easily computed analytically \cite{diaz2023showcasing} and has value $\mathcal{P}_{\mathfrak{g}}(\rho_\theta)=\cos^2(2\theta)$. Then the previous result implies 
\begin{equation}\label{eq:lie_algebra_purity_extent}
\mathcal{P}_{\mathfrak{g}}(\rho_\theta)=\cos^2(2\theta),\qquad W(\rho_\theta)=\sin^2(2\theta),\qquad W(\rho_\theta)+\mathcal{P}_{\mathfrak{g}}(\rho_\theta)=1.
\end{equation}
Fig.~\ref{fig:extent_state_width} 
provides the purity profile for \(\mathcal P_k\) (panel a) and the transformed two-copy
weights \(\mathcal W_m^{(2)}\) (panel b) for the extent state  \eqref{eq:extent_state}. Panel c shows the Lie algebra purity $\mathcal{P}_{\mathfrak{g}}$ and width $W$ for the same state computed numerically (blue markers), following the procedure from \ref{sec:fermionic-mpo}, and analytically (provided in \ref{eq:lie_algebra_purity_extent}).
One can visually observe how the more resourceful the state, the larger the width of the distribution $\{\mathcal{W}^{(2)}\}$.

\onecolumngrid

\end{document}